\PassOptionsToPackage{desactivate}{linenoaa}
\documentclass[twocolumn]{aa}

\usepackage{amsmath,amssymb}
\usepackage{graphicx}
\usepackage{booktabs}
\usepackage{tabularx}

\usepackage{hyperref}
\hypersetup{
    colorlinks=true,
    linkcolor=[rgb]{0.07,0.29,0.47},
    citecolor=[rgb]{0.07,0.29,0.47},
    urlcolor=blue
}


\newcommand{\ns}{N_{\rm side}}

\newcommand{\er}{E_{\rm raw}}
\newcommand{\ec}{E_{\rm cal}}
\newcommand{\mk}{\mathrm{mag\,kpc^{-1}}}

\title{Three-dimensional dust density map of the Milky Way from Gaia DR4 XP reddenings}
\titlerunning{Dust density distribution of the Milky Way}
\author{Bingqiu Chen\inst{1} \and Haibo Yuan\inst{2} \and Jian Gao\inst{2} }
\authorrunning{B. Chen et al.}
\institute{
Capital Institute of Astronomy, Beijing Normal University,
Beijing 100009, China\\ 
\email{bchen@pku.edu.cn}
\and
School of Physics and Astronomy, Beijing Normal University,
Beijing 100875, China\\ 
\email{yuanhb@bnu.edu.cn, jiangao@bnu.edu.cn} 
}
\date{}
\begin{document}
\abstract
{The three-dimensional (3D) distribution of interstellar dust is fundamental to studies of star formation, Galactic structure, and the correction of stellar extinction.}
{We use Gaia DR4 parallaxes and XP reddenings to construct a 3D dust density map and study dust structures within 5\,kpc of the Sun.}
{We calibrate the Gaia DR4 XP reddenings against LAMOST star-pair measurements, accounting for systematic variations with stellar parameters and apparent magnitude. Using the calibrated reddenings and parallaxes of about 504 million stars, we reconstruct the 3D dust density distribution on a grid extending to 12\,kpc from the Sun. We use a multiscale Bayesian model that accounts for uncertainties in both stellar distances and reddenings.}
{Our all-sky maps of dust density and cumulative reddening use a $3.44'$ angular grid and 512 radial shells centered on the Sun. The first shell spans 0--50\,pc, and the remaining 511 are logarithmically spaced from 50\,pc to 12\,kpc. The repository for the maps and query tool is \url{https://nadc.china-vo.org/res/r101967/}. Within 5\,kpc, dense clouds trace kiloparsec-scale lanes separated by low-density cavities. Our dust density map clearly resolves filamentary structures in nearby molecular clouds. For the 3.05 million stars in the final test sample, stellar reddenings exceed map predictions by a median of only $0.94$\,mmag. For 2.80 million stars within 1.25\,kpc, our map shows the closest agreement with spectroscopic star-pair reddenings among the five maps compared, with a normalized median absolute deviation of only $24$\,mmag.}
{The all-sky 3D maps, conditional uncertainties, and query interface presented here provide a uniform resource for extinction correction, studies of Galactic dust lanes and spiral arms, and tests of stellar feedback.}
\maketitle

\section{Introduction}
\label{sec:intro}

Interstellar dust is an important component of the Milky Way. Dust grains absorb and scatter starlight, heat the interstellar gas via photoelectric emission, and provide reaction surfaces for the formation of molecular hydrogen. The shielding of ultraviolet radiation by dust also helps molecules survive in dense clouds \citep{Draine2003,Galliano2018}. Because dust is widespread in both atomic and molecular gas, its spatial distribution provides key information on the structure of the cold interstellar medium in the Galaxy \citep{Heyer2015}. When observed from within the Galaxy, clouds at different distances are often projected onto the same region of the sky and may even merge into a continuous dust lane. Mapping the 3D dust density reveals how molecular clouds are arranged in the Galactic disk and how they are spatially related to spiral arms and star-forming regions. It also determines the foreground extinction of stars at different distances and thereby improves measurements of the Galactic stellar distribution \citep{Marshall2006,Chen2014,Green2015,Gontcharov2025,GSED2026}.

Along a given sightline, a steep rise of stellar reddening with distance indicates that the sightline crosses a dust cloud. The accuracy of the cloud position depends on the distance precision and the sampling density of the stars in front of and behind the cloud. Gaia DR2 and EDR3 provided parallaxes for about 1.3 and 1.5 billion sources, respectively \citep{Gaia2018,Gaia2021}, and greatly increased the number of stars available to constrain dust distances. Early Gaia parallaxes already made it possible to trace the dust distribution in the Local Arm \citep{Lallement2018}. The combination of parallaxes with wide-area optical and infrared photometry further extends this approach to several kiloparsecs. \citet{Chen2019} map the 3D reddening in three colors along the entire Galactic plane, while \citet{Green2019} and \citet{Guo2021} use Pan-STARRS1 and SkyMapper photometry, respectively, to trace the variation of reddening or extinction with distance to higher Galactic latitudes.

Recovering the 3D shape of clouds from the cumulative extinction along individual sightlines relies on the joint constraints that neighboring sightlines place on the same dust. Hierarchical inversion gradually reduces the smoothing scale according to the spatial sampling density of the stars, so that nearby cloud complexes and more distant disk structures appear in the same map \citep{Lallement2019,Lallement2022,Vergely2022}. Another class of methods describes the spatial correlation of the dust density with Gaussian processes. These methods resolve parsec-scale cloud structures near the Sun \citep{Leike2019,Leike2020,Dharmawardena2022} and extend density reconstructions to several kiloparsecs \citep{Leike2022,Dharmawardena2024}. \citet{Chen2024} instead use V-net, a 3D convolutional neural network, to reconstruct the dust density field from cumulative extinction maps. In mock experiments for two regions toward the Galactic anticenter, this method recovers density variations inside clouds and reduces the unphysical elongation of cloud structures along the line of sight. Detailed 3D dust density maps make it possible to measure accurate distances to Galactic molecular clouds \citep{Zucker2019,Zucker2020,Chen2020,WangClouds2025} and to reveal kiloparsec-scale molecular cloud complexes \citep{Alves2020,LiChen2022} as well as the spatial structure of interstellar cavities and shells \citep{Bialy2021,Zucker2022,ONeill2024,Chen2025,Wang2026}.

Gaia DR3 provides low-resolution spectra from the blue and red photometers (BP and RP), hereafter XP spectra. Combining XP spectra with Gaia $G$ magnitudes and parallaxes allows us to infer intrinsic stellar spectra and interstellar extinction jointly for large samples. \citet{Zhang2023} estimate atmospheric parameters and extinctions for about 220 million stars. \citet{Edenhofer2024} use about 54 million nearby stars from this sample to trace parsec-scale dust structures out to 1.25\,kpc from the Sun. The XP spectra of main-sequence stars also constrain reddening and metallicity simultaneously \citep{An2024}. Alternatively, atmospheric parameters estimated independently from Gaia high-resolution spectra can be used to predict intrinsic stellar colors and thus to measure reddening \citep{Barbillon2026}. Taking the reddenings measured with the star-pair method from the Large Sky Area Multi-Object Fiber Spectroscopic Telescope (LAMOST) as a reference, \citet{Wang2025} select about 150 million stars with reliable LAMOST and XP reddenings and fit the contributions of diffuse dust and multiple cloud layers over the whole sky. Toward high-extinction directions, deep optical and infrared photometry detects more distant background stars and is therefore particularly suited to tracing fine dust structures in the Galactic plane \citep{Babusiaux2020,Hottier2020,Zucker2025,Marshall2025,Zhang2026,Deforet2026}.

Gaia DR4, released in December 2026, expands the sample of XP stellar parameters to nearly one billion sources. Its \texttt{ap\_xp} table provides effective temperatures, surface gravities, metallicities, and interstellar reddenings estimated by the General Stellar Parametrizer from Photometry (GSP-Phot) \citep{Creevey2026}. A comparison with asteroseismic measurements shows that the errors of the GSP-Phot surface gravities are about half of those in DR3, with differences smaller than 0.1\,dex for main-sequence stars \citep{Heiter2026}. We cross-match the Gaia DR4 XP sample with the LAMOST star-pair reddening catalog of \citet{Wang2025}. Requiring that the reddening uncertainty reported by \citet{Wang2025} be below $0.05$\,mag leaves $4\,434\,783$ stars. The difference in $E(B-V)$ between the original GSP-Phot estimate and the star-pair measurement (GSP-Phot minus star pair) has a median of $+17.4$\,mmag and a normalized median absolute deviation (NMAD) of $30.1$\,mmag. The Gaia DR4 XP sample is particularly well suited to 3D dust mapping because it provides precise estimates of both distance and reddening for a large number of stars. In this paper, we use the parallaxes and XP reddenings of about 500 million Gaia DR4 stars to study the dust distribution within 5\,kpc of the Sun, with the reddening increment per unit distance as a tracer of dust density. 

\section{Data}
\label{sec:data}

\subsection{Gaia DR4 and XP stellar parameters}

Gaia DR4 is based on the first 66 months of mission observations and contains astrometry, photometry, and spectroscopy for about 2.8 billion sources, of which about 2 billion are included in the main table \texttt{gaia\_source} \citep{Gaia2026}. BP and RP record low-resolution spectra during each scan. After the calibration and combination of observations at different epochs, DR4 provides mean XP spectra for about 1.8 billion sources \citep{DeAngeli2026}. We use the positions, parallaxes, and broadband apparent magnitudes from the main table, together with the stellar parameters and interstellar reddenings given in the \texttt{ap\_xp} table by the Astrophysical parameters inference system (Apsis) \citep{Creevey2026}.

The \texttt{ap\_xp} table contains astrophysical parameters for nearly one billion sources. We use the effective temperature $T_{\rm eff}$, the surface gravity $\log g$, the metallicity $\mathrm{[M/H]}$, and the reddening $E(B-V)$. The GSP-Phot module of Apsis estimates these parameters by jointly fitting the mean XP spectrum, the $G$ magnitude, and the parallax under the single-star assumption \citep{Andrae2023,Creevey2026}. The fit uses PARSEC isochrones \citep{Bressan2012} to link the atmospheric parameters to the intrinsic luminosity and combines the parallax and apparent magnitude to constrain the extinction, which weakens the degeneracy between stellar temperature and extinction in the spectral fit. GSP-Phot uses three libraries of synthetic stellar spectra, namely MARCS, LLmodels, and TLUSTY/SYNSPEC \citep{Korn2026}. The model spectra are reddened with the extinction curve of \citet{Gordon2023} and the monochromatic extinction $A_0$. The spectra with and without extinction are then integrated over the $B$ and $V$ bands to obtain the extinctions $A_B$ and $A_V$, which yield $E(B-V)=A_B-A_V$. For solutions that pass the quality checks, the \texttt{ap\_xp} table reports the parameter estimates from the library with the highest mean log-posterior. We adopt the posterior mean given by \texttt{ebminv\_gspphot} in the \texttt{ap\_xp} table as the original reddening $\er$, and we take half of the difference between the 16th and 84th percentiles as the lower limit of the reddening error of each star.

\citet{Heiter2026} validate the GSP-Phot atmospheric parameters of stars with $G<18$ against ground-based spectroscopic surveys. Relative to GALAH DR4 \citep{Buder2025}, the dispersions of the differences in $T_{\rm eff}$, $\log g$, and $\mathrm{[M/H]}$ are 289\,K, 0.13\,dex, and 0.23\,dex, respectively. Relative to SDSS-V Milky Way Mapper DR19 \citep{Meszaros2025}, they are 466\,K, 0.22\,dex, and 0.27\,dex.

GSP-Phot processes sources that have parallax measurements and $G<20$ \citep{Creevey2026}. We select sources with finite values of $G$, $T_{\rm eff}$, $\log g$, $\mathrm{[M/H]}$, and $\er$. Among them, 41\,781\,977 sources have negative $\er$, because the lower limit of the GSP-Phot extinction prior is $A_0=-0.1$\,mag. We retain these measurements to avoid a one-sided truncation of downward reddening fluctuations in low-extinction regions. The zero point of the Gaia DR4 trigonometric parallaxes varies with magnitude, color, and sky position. \citet{Lindegren2026} provide a preliminary model of these large-scale variations. Following \citet{Hernandez2026} and Gaia DR4 documentation\footnote{\url{https://gea.esac.esa.int/archive/documentation/GDR4/}}, we subtract \texttt{tentative\_parallax\_bias} in the \texttt{gaia\_source} table from the catalog parallax of each star to obtain the corrected parallax $\varpi$.

We further require that $\varpi$ and the catalog standard error $\sigma_{\varpi,0}$ are finite, with $\sigma_{\varpi,0}>0$ and $\varpi/\sigma_{\varpi,0}\geq 2$. After this selection, we divide the stars into four groups according to the DR4 renormalized unit weight error (RUWE) \citep{Hernandez2026}. The groups cover $(0,1.4)$, $[1.4,2)$, $[2,\infty)$, and stars without a valid value. We multiply $\sigma_{\varpi,0}$ by 1, 1.5, 2.5, and 3 in these groups, respectively, to obtain the parallax standard error $\sigma_\varpi$ used in the inversion. We do not impose a hard threshold on the reddening error. In the selected sample, 266\,704\,491 stars have reddening errors of 0.15\,mag or larger, and their constraints on the density field are weakened through the error term in the likelihood.

\subsection{Calibration against LAMOST star-pair reddenings}
\label{sec:calibration}

We adopt the individual stellar $E(B-V)$ values in Table~1 of \citet{Wang2025} as the calibration reference. That work applies the standard star-pair method \citep[see][]{Yuan2013}. Based on atmospheric parameters measured from LAMOST DR11 spectra, it selects reference stars with similar atmospheric parameters and very low reddening for each target star and estimates the intrinsic color $(B-V)_0$ of the target. The star-pair reddening from \citet{Wang2025} $E_{\rm W}$ is obtained by subtracting the intrinsic color from the observed color synthesized from Gaia DR3 XP spectra. The catalog contains about 4.6 million stars with a median $E(B-V)$ error of 0.014\,mag \citep{Wang2025}. Such a precise and homogeneous reddening catalog allows us to examine the biases introduced by the joint fitting of GSP-Phot. We cross-match this catalog with the \texttt{ap\_xp} sample selected in the previous section. We require that both reddenings are valid and that the reddening uncertainty reported by \citet{Wang2025} is positive and below $0.05$\,mag, which yields 4\,434\,783 calibration stars.

\begin{figure*}[t]
\centering
\includegraphics[width=.98\textwidth]{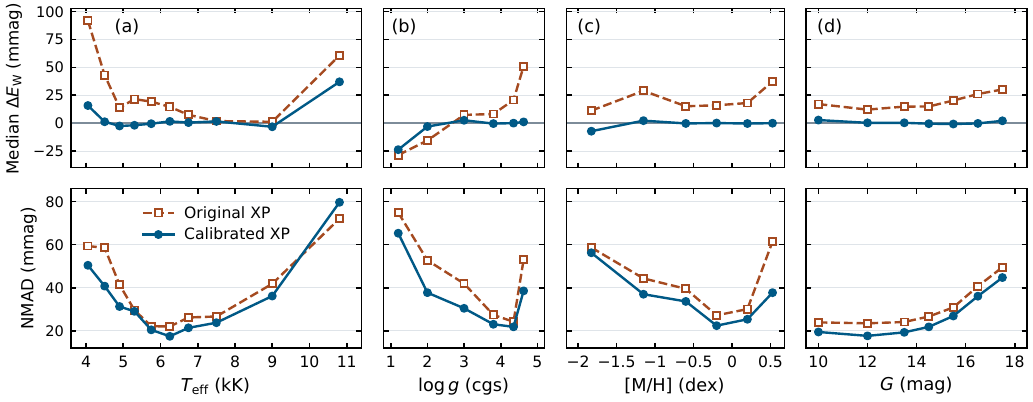}
\caption{Reddening residuals for stars in the sky regions held out for calibration validation. Orange open squares show the original XP residuals and blue filled circles the calibrated residuals. The residual $\Delta E_{\rm W}$ is the XP reddening minus the star-pair reddening of \citet{Wang2025}. The four columns are binned by effective temperature, surface gravity, global metallicity, and $G$ magnitude, respectively. The upper row shows the median residual and the lower row shows the robust scatter NMAD, both in mmag. Each column is binned independently, and only bins with at least 1000 stars are shown. The abscissa of each point is the bin center, except for bins open on one side, where the median stellar parameter in the bin is used.}
\label{fig:xpcal}
\end{figure*}

Figure~\ref{fig:xpcal} shows that the offset of the original reddening $\er$ from the star-pair reddening $E_{\rm W}$ varies with stellar atmospheric parameters and apparent brightness. For example, stars with $3800\leq T_{\rm eff}<4300$\,K have overestimated reddenings on average, with a median difference of $+91.8$\,mmag, whereas the median difference is only $+1.9$\,mmag for $7000\leq T_{\rm eff}<8000$\,K. A single zero-point correction cannot remove these differences simultaneously. \citet{Vergely2022} compare and correct the extinction scales of different catalogs in multi-color photometric space. Here we use the stars common to the two catalogs and perform the calibration in the space of atmospheric parameters and apparent magnitude. With $\er$ as the independent variable and $E_{\rm W}$ as the fitting target, we establish the following relation within the range covered by the reference stars,
\begin{equation}
E_{\rm fit}=A(\boldsymbol{\theta})+B(\boldsymbol{\theta})\er
       +C(\boldsymbol{\theta})\er^2,
\label{eq:cal}
\end{equation}
where $A$, $B$, and $C$ are the zero-point correction, the linear coefficient, and the quadratic coefficient, respectively, and $\boldsymbol{\theta}=(\log_{10}(T_{\rm eff}/{\rm K}),\log g,\mathrm{[M/H]},G)$ is the vector of stellar parameters. In each fit, we describe the variation of the coefficients with $\boldsymbol{\theta}$ by four-dimensional Chebyshev polynomials. The maximum total degree is three for $A$ and $B$, while $C$ retains only the constant and first-order terms. We then divide the four-dimensional stellar parameter space into grid cells. Within each cell, we fit the residuals of the global polynomial model, defined as the difference between the star-pair reddenings and the global model predictions, as a linear function of $\er$. The resulting intercept and slope provide local corrections to $A$ and $B$, respectively. To limit the influence of outliers, we adopt the robust weighting scheme of \citet{Huber1964}, which downweights stars with large residuals. Where reference stars are sparse, the local corrections shrink toward zero. The global fit and local corrections alternate for eight rounds within each sample. When we apply the calibration, we interpolate the local corrections to the parameters of the target star and restrict the slopes at both ends of the local reddening interval to 0.3--2. For stars outside the local reddening range, the slope of the calibration curve approaches unity smoothly, which prevents the quadratic term from growing rapidly in the extrapolation.

To control the amplitude of the correction where reference stars are sparse, we quantify the distance of each star from the calibration sample in $\boldsymbol{\theta}$ space. We place $24,12,7,27$ equally spaced nodes along the four coordinates over $[3.45,4.30]$, $[0,5.2]$, $[-2.5,0.6]$, and $[8,21]$, respectively, and denote the step in each dimension by $\Delta_j$. We assign the reference stars to their nearest nodes and regard nodes with at least 30 reference stars as well supported. In units of the step in each dimension, we compute the Euclidean distance from each node to the nearest supported node. Four-dimensional linear interpolation within the grid then gives $D_{\rm grid}$, and stars outside the grid take the interpolated value at the boundary. To reduce the influence of the global polynomials at the edges of the sample, we also take the 0.5th and 99.5th percentiles of each parameter of the calibration training stars, $\theta_{j,\min}$ and $\theta_{j,\max}$, as bounds and define
\begin{equation}
D=D_{\rm grid}+\max_j
\frac{\max(\theta_{j,\min}-\theta_j,\,\theta_j-\theta_{j,\max},\,0)}{\Delta_j}.
\end{equation}
A larger $D$ means that the stellar parameters lie farther from the region covered by the calibration stars. To reduce the correction of such stars continuously with $D$, we define the weight
\begin{equation}
w=(1+D^2)^{-1}.
\end{equation}
The reddening finally used in the inversion is a weighted interpolation between the original reddening and the calibration prediction,
\begin{equation}
\ec=\er+w(E_{\rm fit}-\er).
\end{equation}
For $D=1$ and 2, the weights are $1/2$ and $1/5$, so that $50\%$ and $20\%$ of the full correction are retained, respectively.

HEALPix divides the celestial sphere into $12\ns^2$ pixels of equal area, where $\ns$ is the resolution parameter of the angular grid \citep{Gorski2005}. We randomly divide the 3072 pixels at $\ns=16$ into five groups. We first fit the calibration relation using the stars in the first three groups as the calibration training sample and use the residuals in the fourth group to calibrate the reddening error $\sigma_E$ of individual stars. We then merge the calibration stars in the first four groups for a second fit and use the fifth group as the calibration validation sample to compare calibration schemes and test the performance. Figure~\ref{fig:xpcal} presents the test of the second fit on this validation sample and compares the median and NMAD of the reddening residuals before and after calibration as functions of effective temperature, surface gravity, metallicity, and $G$ magnitude. The residuals before and after calibration are defined as $\Delta E_{\rm W}=\er-E_{\rm W}$ and $\Delta E_{\rm W}=\ec-E_{\rm W}$, respectively.

After calibration, the median residual of the calibration validation sample decreases from $+17.46$ to $-0.03$\,mmag, and the NMAD decreases from 30.18 to 24.80\,mmag. Both the median and the scatter of the residuals improve over most of the parameter space. For example, for stars with $4300\leq T_{\rm eff}<4700$\,K, the median residual decreases from $+43.0$ to $+1.2$\,mmag and the NMAD from 58.5 to 40.8\,mmag. For stars with $T_{\rm eff}\geq10\,000$\,K, however, the median residual decreases from $+60.6$ to $+37.0$\,mmag, but the NMAD increases from 72.0 to 79.6\,mmag.

Finally, we perform a third fit with all calibration stars and apply the resulting calibration relation to the parent sample of 509\,463\,131 stars over the whole sky that pass the parallax selection. We hold out about $1\%$ of the stars for model selection and testing, leaving the remaining $99\%$ as the inversion training sample.

\subsubsection{Reddening tests for stars outside the reference coverage}
\label{sec:outside}

In the final parent sample, 317\,390\,953 stars, or $62.30\%$, have $D\ge0.5$ and are flagged as lying outside the parameter coverage of the calibration stars. We do not remove these stars. Instead, their reddenings move continuously from the original values toward $E_{\rm fit}$ according to the weight $w$ defined above. For these stars, we add $[D(0.03\,{\rm mag}+0.045|\er|)]^2$ and $[(1-w)(E_{\rm fit}-\er)]^2$ to the empirical variance to account for the insufficient parameter coverage and for the part of the correction that is suppressed, respectively. After calibrating the errors in bins of original reddening, we also set an additional error floor for stars cooler than 3800\,K based on the residuals $\ec-E_{\rm W}$. Stars outside the coverage therefore enter the dust density inversion with larger errors and smaller individual weights.

To test whether this shrinkage toward the original values preserves useful reddening information, we take the star-pair reddenings of \citet{Sun2026} as a reference. Starting from the Gaia DR4 XP sample in Sect.~\ref{sec:data}, which already satisfies $\varpi/\sigma_{\varpi,0}\geq2$, we require a match within $0.35''$ of a star in \citet{Sun2026}. We retain star-pair reddenings between $-0.2$ and $4$\,mag with positive uncertainties below $0.1$\,mag. Of these $7\,858\,933$ matches, we exclude all $3\,598\,485$ stars with reference values from \citet{Wang2025} to avoid testing the calibration on its own reference catalog. This leaves $4\,260\,448$ stars. For the $3\,624\,064$ stars inside the reference parameter coverage, with $D<0.5$, the calibration reduces the mean absolute difference from 42.06 to 32.93\,mmag. For the $636\,384$ stars outside the coverage, with $D\ge0.5$, the median residual decreases from $+16.15$ to $+5.88$\,mmag, the NMAD from 67.69 to 62.74\,mmag, and the mean absolute difference from 82.85 to 77.45\,mmag.

We also use the reddening $E_{\rm Z}$ derived by \citet{ZhangGreen2025} from Gaia DR3 XP spectra and other data to test the DR4 reddenings of the same stars before and after calibration. We cross-match the two catalogs and additionally require a parallax signal-to-noise ratio of at least 5, a RUWE no larger than 1.4, and a positive GSP-Phot distance. The reference stars of \citet{ZhangGreen2025} must satisfy $\mathtt{quality\_flags}=0$, a temperature confidence larger than 0.2, $0\le E_{\rm Z}\le4$\,mag, and a positive reddening uncertainty below $0.1$\,mag. We keep one-to-one matches with angular separations smaller than $0.35''$, require DR4 BP and RP signal-to-noise ratios larger than 5 and 7, respectively, and remove candidate members of the Magellanic Clouds based on position and proper motion.

To compare the reddening scales of \citet{ZhangGreen2025} and \citet{Wang2025}, we group the $3\,425\,731$ stars common to both catalogs into bins of width $0.05$\,mag in $E_{\rm Z}$. Following \citet{Wang2025}, we fit a straight line through the origin to the median $E_{\rm W}$ as a function of the median $E_{\rm Z}$, giving equal weight to each of the 25 bins containing at least 100 stars. The fitted slope of 1.00040 indicates that the two catalogs have essentially the same overall reddening scale. We therefore use the original reddenings of \citet{ZhangGreen2025} without rescaling. In the two bins with $E_{\rm Z}<0.1$\,mag, however, the median $E_{\rm Z}$ exceeds the median $E_{\rm W}$ by 12--15\,mmag. We exclude all stars in common with \citet{Wang2025}. For the remaining $113\,087\,914$ stars, we define the residual as the Gaia DR4 reddening minus $E_{\rm Z}$.

For the $1\,441\,012$ stars outside the calibration parameter coverage, the calibration reduces the NMAD from 58.66 to 52.80\,mmag. The median residual, however, shifts from $+5.34$ to $-23.66$\,mmag. This negative offset is more pronounced than in the test against \citet{Sun2026}. A comparison of about 2.89 million stars with all three reddening measurements shows that the offset of \citet{ZhangGreen2025} relative to \citet{Wang2025} increases gradually toward fainter magnitudes and reaches $+41.7$\,mmag at $G\simeq17.66$, whereas the corresponding offset of \citet{Sun2026} is only $+5.3$\,mmag. The negative residuals of faint stars relative to \citet{ZhangGreen2025} may therefore arise partly from systematic differences between the reference catalogs. \citet{ZhangGreen2025} use $\ln E_{\rm Z}$ as the fitting variable and thus require $E_{\rm Z}>0$. This constraint may bias the reddening estimates of low-reddening stars with low signal-to-noise ratios toward higher values, which partly explains the negative residuals of faint stars and the 12--15\,mmag offset in the two low-reddening bins mentioned above.

Overall, the calibration improves the reddenings both inside and outside the reference coverage. Moreover, even without calibration, the original XP reddenings of stars outside the parameter coverage have median residuals smaller than 0.02\,mag in absolute value and NMADs smaller than 0.07\,mag relative to both reference catalogs, which indicates that they still have good statistical precision. The farther a star lies outside the calibration range in parameter space, the more we rely on its original XP reddening. This reduces the risk of systematic errors from extrapolation. It also allows us to use more stars to trace the dust distribution. We keep these stars in the inversion and reduce their constraints on the density field through their errors and weights.

\section{3D dust density inversion}
\label{sec:method}

\subsection{From stellar reddening to dust density}

Consider two stars at different distances in similar directions. If the foreground dust distribution is the same along both sightlines, the difference between their reddenings gives the contribution of the dust between them. In practice, stars rarely lie exactly on the same sightline, and both their distances and reddenings have errors. 3D dust density inversion exploits the spatial correlation between neighboring sightlines and uses the cumulative reddenings of many stars to jointly constrain the local dust density \citep{Lallement2019,Leike2020,Edenhofer2024}. Two questions are central to this inversion, namely at which distances each star constrains the dust and over what angular range neighboring sightlines share information.

In the following, $E$ denotes the cumulative reddening $E(B-V)$, and the reddening increment per unit distance $\rho\equiv{\rm d}E/{\rm d}s$, in units of $\mk$, traces the dust density. Let $\ell_i$, $b_i$, and $s$ be the Galactic longitude, Galactic latitude, and heliocentric distance of the $i$th star, respectively. The cumulative reddening predicted by the model is
\begin{equation}
 E_i(s)=\int_0^s \rho(\ell_i,b_i,r)\,{\rm d}r
       =\sum_j \rho_{p(i)j}\,L_j(s).
 \label{eq:rho}
\end{equation}
Here $r$ is the heliocentric distance along the sightline, $p(i)$ is the index of the finest angular pixel that contains the star, $j$ is the index of the radial shell, and $\rho_{pj}$ is the density of pixel $p$ in shell $j$. With $r_j$ and $r_{j+1}$ as the inner and outer boundaries of the $j$th shell, the path length within this shell is
\begin{equation}
 L_j(s)=\max\{0,\min(s,r_{j+1})-r_j\}.
 \label{eq:path}
\end{equation}
Shells in front of the star contribute their full thickness, the shell that contains the star contributes only the part up to the star, and shells behind the star make no contribution. We require $\rho$ to be positive, so the model cumulative reddening increases monotonically with distance, while the observed values of individual stars may fluctuate because of measurement errors.

We adopt heliocentric Galactic Cartesian coordinates, in which the $X$ axis points toward the Galactic center, the $Y$ axis toward $\ell=90^\circ$, and the $Z$ axis toward the north Galactic pole. The height $Z=s\sin b$ is measured from the $b=0^\circ$ plane through the Sun. The sky is divided according to the NESTED scheme of HEALPix. In the radial direction, the first shell covers 0--50\,pc, and the boundaries of the remaining 511 shells are equally spaced in logarithmic distance from 50\,pc to 12\,kpc. Within each voxel, $\rho$ is constant and the cumulative reddening varies piecewise linearly with distance. The value of 12\,kpc is the upper limit of the integration, and the distance range constrained by stars varies with direction.

\subsection{Treatment of stellar distance errors}
\label{sec:distance}

If the distance error of a star is large enough to span a dust cloud, the star may lie either in front of or behind the cloud. Placing it directly at the inverse-parallax distance applies the entire constraint to one side of the cloud. \citet{Green2014} retain the joint probability distribution of the distance and reddening of each star when they reconstruct line-of-sight reddening profiles. \citet{Edenhofer2024} include the effect of distance uncertainty on the predicted extinction in the extinction variance of their 3D density inversion. Here we first use the parallax to determine the weight of each star at a set of candidate distances and then compute the likelihood of the observed reddening at each of these distances.

In the following, distances are in kpc and parallaxes in mas. We denote the zero-point-corrected parallax by $\varpi_i$ and its RUWE-adjusted standard error by $\sigma_{\varpi,i}$. With a Gaussian parallax likelihood and a prior in which the space density decreases exponentially with distance \citep{BailerJones2015,Astraatmadja2016}, the posterior probability density of the distance of the $i$th star given its parallax $\varpi_i$ is
\begin{equation}
 p_i(s\mid\varpi_i)\propto s^2 \exp\!\left[
 -\frac{s}{L}-\frac{(\varpi_i-1/s)^2}{2\sigma_{\varpi,i}^2}\right],
 \label{eq:dist}
\end{equation}
where $L=1.35\,{\rm kpc}$ is the radial scale length of the prior \citep{Astraatmadja2016}. The distance posterior is normalized over $0<s\leq12$\,kpc. We use the same $L$ over the whole sky and do not fit the stellar number density or the survey selection function for individual sightlines.

For a given distance $s$ of the $i$th star, the cumulative reddening predicted by the model is $E_i(s)$. We define the difference between the calibrated observed reddening and the model prediction as $\epsilon_i(s)=E_{{\rm cal},i}-E_i(s)$. To reduce the influence of outliers on the inversion, we describe this residual with a Student $t$ distribution that has a location parameter of zero and 4 degrees of freedom \citep[see][]{Martin2025}. Its scale parameter $q_i(s)$ satisfies
\begin{equation}
 q_i^2(s)=\sigma_{E,i}^2+(0.006\,{\rm mag})^2
                  +[0.07E_i(s)]^2.
 \label{eq:scale}
\end{equation}
Here $\sigma_{E,i}$ is the reddening error of the star estimated after calibration. Since $q_i$ is the scale parameter of the distribution, the corresponding conditional variance is $2q_i^2$. The second term sets a noise floor independent of reddening, and the third term allows additional scatter that grows in proportion to the cumulative reddening.

Let $t_4(\epsilon;q)$ be the probability density of this distribution with scale parameter $q$ at residual $\epsilon$. To account for the distance uncertainty, we integrate the reddening likelihood weighted by the distance posterior and obtain the marginal likelihood $\mathcal{L}_i$ of the $i$th star,
\begin{align}
 \mathcal L_i&=\int_0^{12\,{\rm kpc}} p_i(s\mid\varpi_i)\,
 t_4\!\left(\epsilon_i(s)\,;\,q_i(s)\right){\rm d}s \nonumber\\
 &\simeq\sum_k w_{ik}\,
 t_4\!\left(\epsilon_i(s_{ik})\,;\,q_i(s_{ik})\right).
 \label{eq:marginal}
\end{align}
In practice, we approximate the integral by a discrete weighted sum. Here $s_{ik}$ is the $k$th candidate distance of the $i$th star, and $w_{ik}$ is the integration weight determined by the distance posterior $p_i(s\mid\varpi_i)$ and the sampling scheme, with $\sum_k w_{ik}=1$.

When the parallax signal-to-noise ratio is high, the distance probability is confined to a narrow interval. For stars with $\varpi_i/\sigma_{\varpi,i}\geq6$ and $\varpi_i\geq1/12$\,mas, we take equally spaced parallax nodes within $\pm3\sigma_{\varpi,i}$ of the corrected parallax and discard nodes that correspond to distances beyond 12\,kpc. For the other stars, we use $\varpi_i\pm4\sigma_{\varpi,i}$ to define the distance interval and sample it uniformly in logarithmic distance. If the lower parallax limit is smaller than $1/12$\,mas, the upper distance limit is set to 12\,kpc. After the change of variables, the weights of the two sampling schemes are proportional to $p_i(s\mid\varpi_i)s^2$ and $p_i(s\mid\varpi_i)s$, respectively. For example, if the probabilities that a star lies in front of and behind a cloud are both one half, Eq.~\eqref{eq:marginal} corresponds to an equal-weight mixture of two reddening distributions. As long as the reddening jump caused by the cloud is clearly larger than the measurement error, an observed value close to either component is more likely than one at the midpoint. This distinction is lost if the cumulative reddening is averaged before the likelihood is computed.

\subsection{Joint inversion of the multiscale dust density field}
\label{sec:multiscale}

Even if the distance and reddening of each star are accurate, the stars within one small angular pixel can hardly determine the distance of the dust in directions where stars are sparse. A larger sampling area provides more constraints, but the use of the same large angular window over the whole sky would erase the differences between neighboring clouds in regions rich in stars. \citet{Lallement2019} and \citet{Lallement2022} adapt to the uneven stellar sampling through hierarchical inversion with progressively smaller smoothing scales, while \citet{Leike2022} and \citet{Edenhofer2024} iteratively refine the logarithmic dust density field on spherical grids. In this work, we decompose the fluctuations of the logarithmic density into components at multiple angular scales and fit these components jointly within each sky region. For a dust cloud that spans many sightlines, the stars in front of and behind the cloud jointly constrain the distance and total reddening of the whole cloud. Where the stars are dense enough in some directions, they further determine the density differences between positions within the cloud. The joint fit allows these stars to constrain local structures and at the same time to correct the cloud distance and reddening given by the large-scale components.

We represent these angular scales with nine levels of HEALPix grids. The value of $\ns$ at each level is denoted by $n$, which starts at 4 and doubles at each level up to 1024. To allow neighboring radial shells to share stellar constraints as well, we describe the radial variation of the density in each angular pixel with a set of overlapping Gaussian basis functions. We denote by $c_{n u m}$ the amplitude of the $m$th radial basis function in the $u$th pixel of the angular grid with $\ns=n$. These coefficients are the free parameters to be solved in the dust density inversion. With $\Phi_{nm}(j)$ as the value of the $m$th radial basis function of this level in the $j$th radial shell, the component of the logarithmic density fluctuation of this pixel in the shell is
\begin{equation}
 g_{nuj}=\sum_m c_{n u m}\Phi_{nm}(j).
 \label{eq:gnuj}
\end{equation}
Let $g_n$ be the field composed of all $g_{nuj}$ at this level. We map the component of each level onto the finest angular grid with the level-by-level spherical interpolation operator $\mathcal P_{n\to1024}$. Let $b_p$ be the central Galactic latitude of the finest pixel $p$, and let $\bar r_j=(r_j+r_{j+1})/2$ be the central distance of the shell. We take $\rho_\ast=1\,\mk$ as the unit of density, $\mu$ as the natural logarithm of the ratio of the background density to $\rho_\ast$, and $a$ as a dimensionless factor that modulates the amplitude. The logarithmic density $x_{pj}$ before limiting is
\begin{equation}
 x_{pj}=\mu(\bar r_j,b_p)+a(\bar r_j)\sum_n
 \left[\mathcal P_{n\to1024}g_n\right]_{pj}.
 \label{eq:coarse}
\end{equation}
The subscript $pj$ of the square brackets denotes the interpolated value of pixel $p$ in shell $j$. The finest level requires no interpolation. The calculation starts from the coarsest angular grid. In each radial shell, the values of four neighboring pixels at the previous level are interpolated to the pixel centers of the next level, and the fluctuation component of that level is then added.

The width of the basis functions determines how rapidly the density can vary in the radial direction. We use broader basis functions on coarse angular grids to describe smooth variations and narrower ones on fine angular grids to capture local density peaks. From coarse to fine, the nine angular grids use 12, 16, 32, 48, 80, 128, 192, 384, and 512 Gaussian basis functions, respectively. The centers of the basis functions at each level are equally spaced in radial shell index, and their standard deviation is 0.7 times the spacing between adjacent centers. Because the shells beyond 50\,pc are spaced logarithmically in distance, the physical width of the basis functions at a given level increases with distance.

Where stellar constraints are lacking, we aim to limit small-scale fluctuations while preventing their amplitude from varying with the degree of overlap between basis functions. We therefore adopt independent standard normal priors for $c_{n u m}$ and apply a common scaling to all basis functions of the same level in each radial shell, so that $\sum_m \Phi_{nm}^2(j)$ equals the prior variance of that level. The prior standard deviation of $g_{nuj}$ is then the same in all shells of a given level and takes the values 1, 0.95, 0.85, 0.70, 0.55, 0.42, 0.30, 0.20, and 0.15 from coarse to fine.

Foreground stars are scarce near the Sun, and the cumulative reddenings of distant stars alone tend to assign more distant dust to the solar vicinity. We adopt a weak exponential-disk prior set empirically in our earlier inversion tests, with a midplane density of $0.18\,\mk$, a vertical scale height of 130\,pc, and an exponential decline truncated at 7 scale heights. These values are not fitted to the data in this paper, and the vertical scale of the exponential disk is only of the same order as measurements in the literature such as that of \citet{Guo2025}. To suppress spurious dust overdensities in nearby shells, we reduce both the background density and the fluctuation amplitude within about 100\,pc. With $T(r)=1-\exp[-(r/100\,{\rm pc})^4]$, we set
\begin{align}
 \mu(r,b)&=\ln[0.18(0.05+0.95T)]-\min\!\left(\frac{|r\sin b|}{130\,{\rm pc}},7\right),\nonumber\\
 a(r)&=0.12+0.88T .
 \label{eq:priorhr}
\end{align}
The factors $0.05+0.95T$ and $0.12+0.88T$ restore the background density and the fluctuation amplitude from 5\% and 12\% at the near end to their full values at large distances. The scale of 100\,pc and the above coefficients are empirical regularization choices and not a measurement of the Local Bubble. Earlier control tests show that this near-distance factor clearly lowers the cumulative reddening of the first shell. To ensure a positive density and limit extreme values, we take $\rho_{pj}=\rho_\ast\exp[S(x_{pj})]$, where $S(x)=6-\frac{1}{2}\ln[1+\exp(2(6-x))]$ smoothly limits the logarithmic density to values below 6.

The integral of the density along the sightline gives the predicted reddening of a star through Eq.~\eqref{eq:rho}. Combining the marginal likelihood $\mathcal L_i$ of each star in Eq.~\eqref{eq:marginal} with the coefficient priors, the negative log-posterior in each sky region is, up to an additive constant,
\begin{equation}
 \mathcal J=-\sum_i\ln\mathcal L_i+
 \frac{1}{2}\sum_{n,u,m}c_{n u m}^2 .
 \label{eq:objective}
\end{equation}
Here $\mathcal J$ is the objective function to be minimized. The first term sums over all inversion training stars in the fitted region. The second term sums over the coefficients of all angular scales, pixels, and radial basis functions and suppresses fluctuations that lack observational support. We initialize the coefficients of all levels to zero and update the nine levels simultaneously with the adaptive moment estimation (Adam) algorithm \citep{Kingma2014} to minimize $\mathcal J$. The resulting coefficients are the posterior mode of the region, from which we compute its density field. After the regional results are merged into an all-sky map as described in the following sections, we make a local Gaussian approximation for the model coefficients around this point estimate. We then draw samples from this conditional posterior and use the scatter of the realizations to estimate the conditional uncertainties of the density and cumulative reddening.

\subsection{Model selection}
\label{sec:refine}

Before applying the inversion to the whole sky, we need to determine how fine a grid improves the prediction of stellar reddenings and how to reduce the discontinuities at region boundaries caused by independent solutions. We define core regions with the 192 equal-area pixels at $\ns=4$. We first select the model in ten representative regions and then use the selected model to fit and merge the all-sky density field.

A finer grid allows the model to describe richer structures, but stars that do not take part in the inversion are needed to test whether these structures are supported by the observations. We divide the stars held out of the inversion in each region into three groups. The first group of 1\,018\,060 stars, or 20\%, is used to test the initial coarse-grid solution. The model-selection sample of 1\,018\,024 stars, also 20\%, is used to select the model and monitor the fit. The final test sample of 3\,053\,829 stars, or 60\%, is used to evaluate the final map. Model selection uses only the 106\,678 stars of the model-selection sample that lie in the ten representative regions. These regions cover nearby molecular clouds, the Galactic center, the anticenter, and high northern and southern Galactic latitudes.

We examine how the finest angular grid, the radial shell scheme, and the number of distance integration nodes affect the predictions. The finest angular grid has $\ns=512$ or 1024, and each star uses 24 or 48 distance integration nodes in the fit. In addition to logarithmic grids with 512 and 1024 shells, we test a piecewise grid with 558 shells, which has a step of 2\,pc between 50 and 800\,pc to enhance the radial sampling of nearby clouds. These settings allow 12 combinations, of which we compare eight. All evaluations use 64 distance integration nodes.

A direct average over all stars would let regions with high stellar density dominate the score. To balance different regions, we compute $-\ln\mathcal L_i$ for each star in the model-selection sample within these ten regions and average it in two ways. One gives each star the same weight, and the other first averages within each region and then gives the ten regions equal weights. The total score is the arithmetic mean of the two results. A lower score indicates a better prediction of the held-out reddenings. With 512 radial shells and 48 integration nodes fixed, refining the finest angular grid from $\ns=512$ to 1024 lowers the mean negative log-likelihood in nine of the ten regions. By contrast, increasing the number of integration nodes from 24 to 48 has little effect on the total score. We adopt the combination with the lowest total score, which has $\ns=1024$, 512 radial shells, and 48 distance integration nodes. We also try to initialize the first six levels of coefficients with a pre-fitted all-sky coarse-grid solution before jointly optimizing all nine levels, but this does not lower the score further.

\subsection{Merging of sky regions}
If each region used only the stars within it, a dust cloud that crosses a boundary could have different distances and densities on the two sides. To let the stars on both sides jointly constrain structures at the edges, we extend each core region outward by one ring of adjacent $\ns=32$ pixels and perform independent inversions in these overlapping regions \citep[see][]{Dharmawardena2024}. The weight of each region is unity inside its core and decreases outside as a cosine function of the angular distance to the core. For each overlapping pixel, we normalize the weights of the regions and take the weighted mean of the density separately in each radial shell.

To test whether the merging reduces the jumps at boundaries, we compare pairs of adjacent pixels that straddle the boundaries with pairs inside the regions. At 5\,kpc, the median absolute difference in cumulative reddening between adjacent pixels across boundaries decreases from 1.24 to 0.99\,mmag, while the corresponding value for adjacent pixels inside the regions is about 0.89\,mmag both before and after merging.

\begin{figure*}
\centering
\includegraphics[width=.99\textwidth]{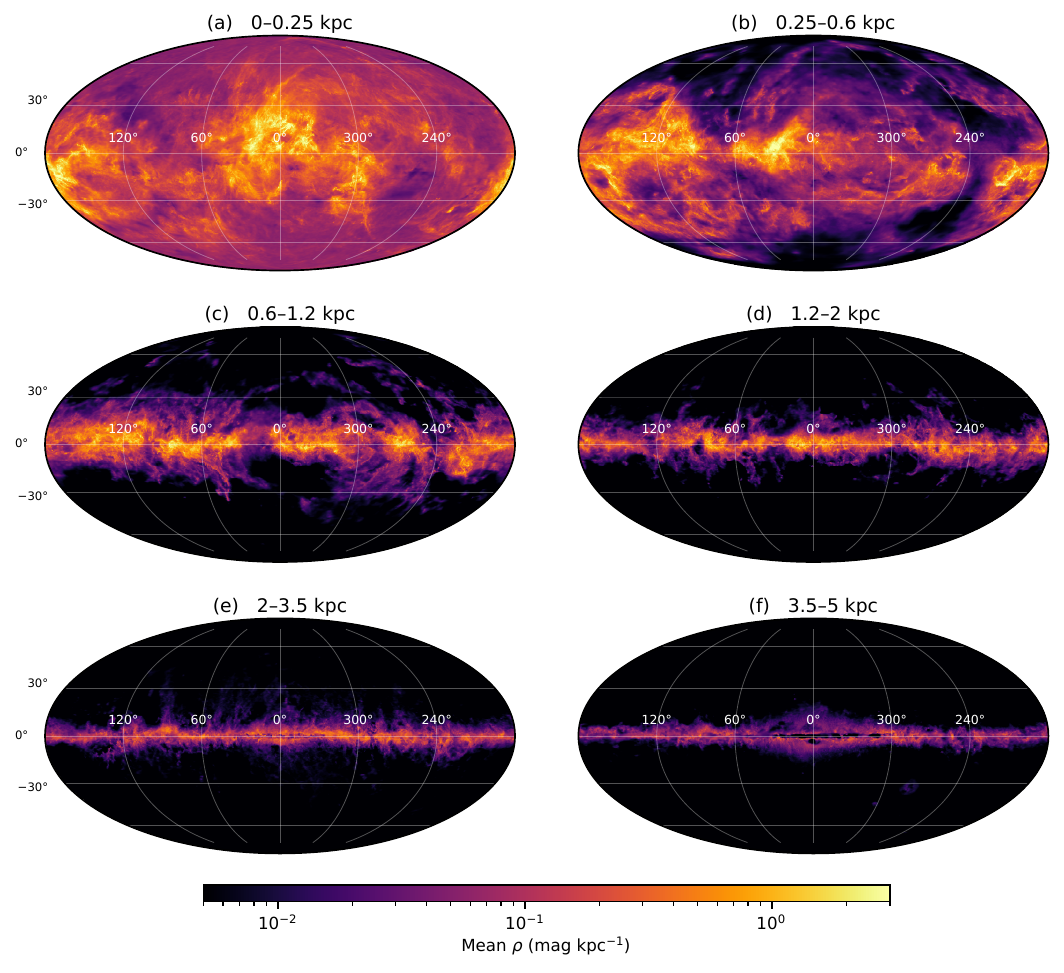}
\caption{All-sky dust density in six consecutive distance intervals from the Sun to 5\,kpc, shown in Mollweide projection. The mean differential reddening $\rho$ in each direction is the difference between the cumulative reddenings at the two ends of the interval divided by the path length. The six panels share the same logarithmic color scale.}
\label{fig:sky}
\end{figure*}

\section{Results}
\label{sec:results}
We reconstruct the 3D dust density field from the Gaia DR4 parallaxes and calibrated XP reddenings of about 504 million stars. The computational grid extends to a heliocentric distance of 12\,kpc. However, owing to the magnitude limit of the XP sample, the number of background stars decreases rapidly with increasing distance and extinction. The effective depth of the map therefore varies considerably across the sky (Sect.~\ref{sec:width}). We restrict our quantitative analysis of Galactic dust structures to within 5\,kpc of the Sun.

We provide two all-sky maps, one of the dust density and one of the cumulative reddening. The repository for both maps and the query tool is hosted by the National Astronomical Data Center (NADC)\footnote{\url{https://nadc.china-vo.org/res/r101967/}}. Table~\ref{tab:mapfields} describes the contents of the two HDF5 tables. Both maps share the same spatial grid, with $12\,582\,912$ sightlines and 512 radial shells extending to a heliocentric distance of 12\,kpc. The dust density map gives the mean differential reddening within each shell, whereas the cumulative reddening map gives $E(B-V)$ integrated from the Sun to the outer edge of each shell. Both maps include the corresponding conditional standard deviations (Sect.~\ref{sec:map_uncertainties}) and quality flags (Sect.~\ref{sec:map_support}).

We also provide two Python scripts, \texttt{query.py} and \texttt{query\_batch.py}, for data access. \texttt{query.py} returns the dust density, cumulative reddening, and their conditional uncertainties for a specified Galactic longitude, latitude, and heliocentric distance, and reports the support depth at $\ns=256$, the angular scale supported by background stars, and the associated quality warnings along that sightline. \texttt{query\_batch.py} reads a CSV catalog of Galactic coordinates and heliocentric distances, appends these quantities, their conditional uncertainties, and the corresponding quality flags and warnings to each row, and preserves the input columns and row order. An interactive 3D visualization of the dust distribution within 5\,kpc of the Sun is available online\footnote{\url{https://bingqiuchen.github.io/GDR4_XP3D/}}. The interactive map also marks the approximate positions of 43 molecular clouds and associated star-forming regions. Each marker lies near a local peak in the reconstructed dust density.

\begin{table*}[!t]
\caption{Description of the 3D dust density and cumulative reddening maps.}
\label{tab:mapfields}
\centering\small
\begin{tabularx}{\textwidth}{@{}>{\raggedright\arraybackslash}p{2.8cm}>{\raggedright\arraybackslash}p{1.1cm}>{\raggedright\arraybackslash}p{1.6cm}>{\raggedright\arraybackslash}X@{}}
\toprule
Field & Index & Unit & Description\\
\midrule
\multicolumn{4}{l}{Fields common to both tables}\\
\texttt{pixel} & $[p]$ & \ldots & HEALPix NESTED pixel index in Galactic coordinates at $\ns=1024$\\
\texttt{l\_deg} & $[p]$ & deg & Galactic longitude of the pixel center\\
\texttt{b\_deg} & $[p]$ & deg & Galactic latitude of the pixel center\\
\texttt{nfit} & $[p]$ & \ldots & Total number of stars in the pixel used in the inversion\\
\texttt{edges\_kpc} & $[j]$ & kpc & 513 boundaries of the heliocentric distance shells, including 0 and 12\,kpc\\
\texttt{window\_nside} & $[q,j]$ & \ldots & $\ns$ of the angular window supported by background stars\\
\texttt{suspect} & $[q,j]$ & \ldots & Flag for possibly underestimated dust density, 1 for cautious use and 0 for no warning\\
\midrule
\multicolumn{4}{l}{\texttt{GDR4\_XP3D\_density.h5}}\\
\texttt{distance\_kpc} & $[j]$ & kpc & Central distance $\bar r_j$ of the $j$th shell\\
\texttt{rho} & $[p,j]$ & $\mk$ & Mean differential reddening $\rho_{pj}$ in the shell\\
\texttt{rho\_sd} & $[p,j]$ & $\mk$ & Conditional standard deviation $\sigma_{\rho,pj}$ of the differential reddening\\
\midrule
\multicolumn{4}{l}{\texttt{GDR4\_XP3D\_reddening.h5}}\\
\texttt{distance\_kpc} & $[j]$ & kpc & Outer edge distance $r_{j+1}$ of the $j$th shell\\
\texttt{E} & $[p,j]$ & mag & Cumulative reddening $E(B-V)$ from the Sun to the outer edge of the shell\\
\texttt{E\_sd} & $[p,j]$ & mag & Conditional standard deviation $\sigma_{E,\rm map}(p,r_{j+1})$ of the cumulative reddening at the outer shell boundary\\
\bottomrule
\end{tabularx}
\par\smallskip
\begin{minipage}{\textwidth}\footnotesize
All indices start from 0. Here $p$ indexes pixels at $\ns=1024$ and $j$ is the radial shell index. The inner and outer boundaries of shell $j$ are elements $j$ and $j+1$ of \texttt{edges\_kpc}, respectively. The two quality fields are read with the $\ns=256$ pixel index $q=\lfloor p/16\rfloor$, and each of these pixels contains 16 pixels at $\ns=1024$. 
\end{minipage}
\end{table*}

\begin{figure*}
\centering
\includegraphics[width=.98\textwidth]{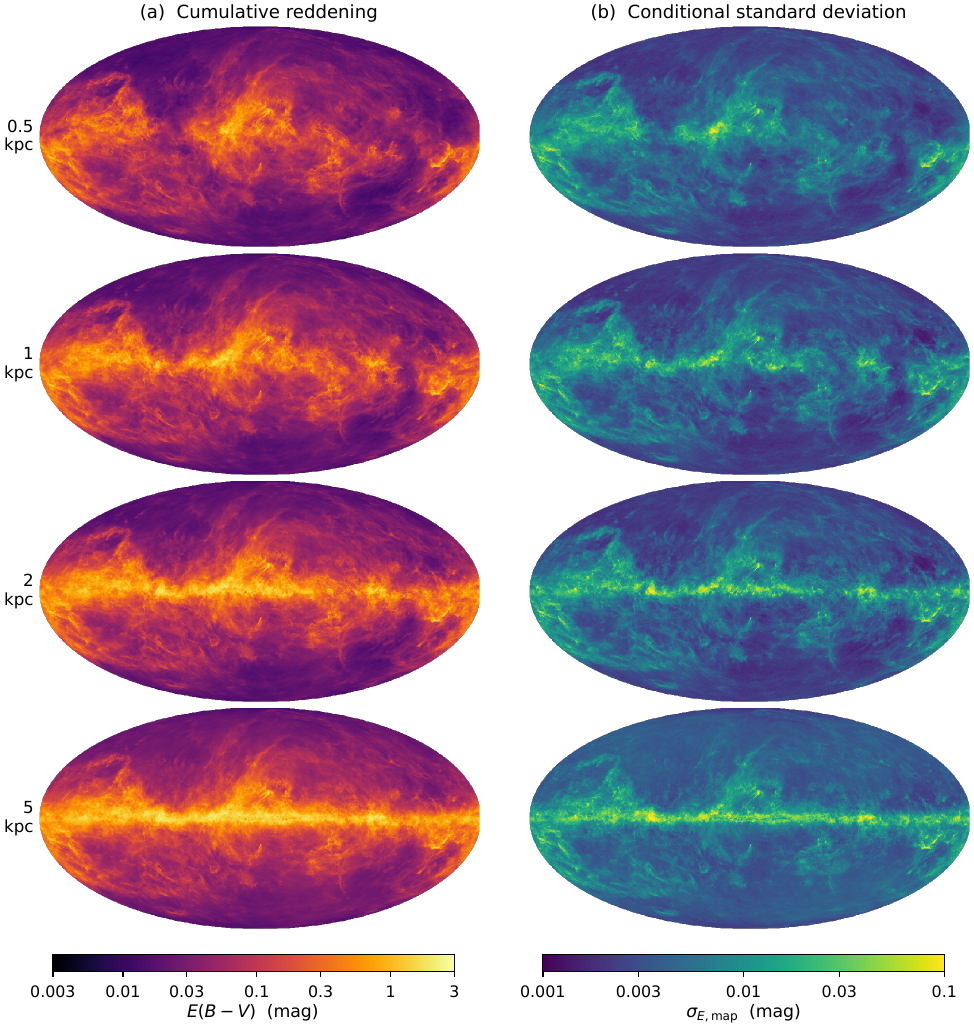}
\caption{All-sky cumulative reddening $E(B-V)$ integrated along the sightline from the Sun to different heliocentric distances, shown in the left column, and its conditional standard deviation $\sigma_{E,\rm map}$, shown in the right column, both in mag. The upper limit of the integration distance is given at the left of each row and corresponds to the outer edge of the shell. The panels in each column share the same logarithmic color scale. The Mollweide projection is the same as in Fig.~\ref{fig:sky}.}
\label{fig:support}
\end{figure*}

\begin{figure*}
\centering
\includegraphics[width=.95\textwidth]{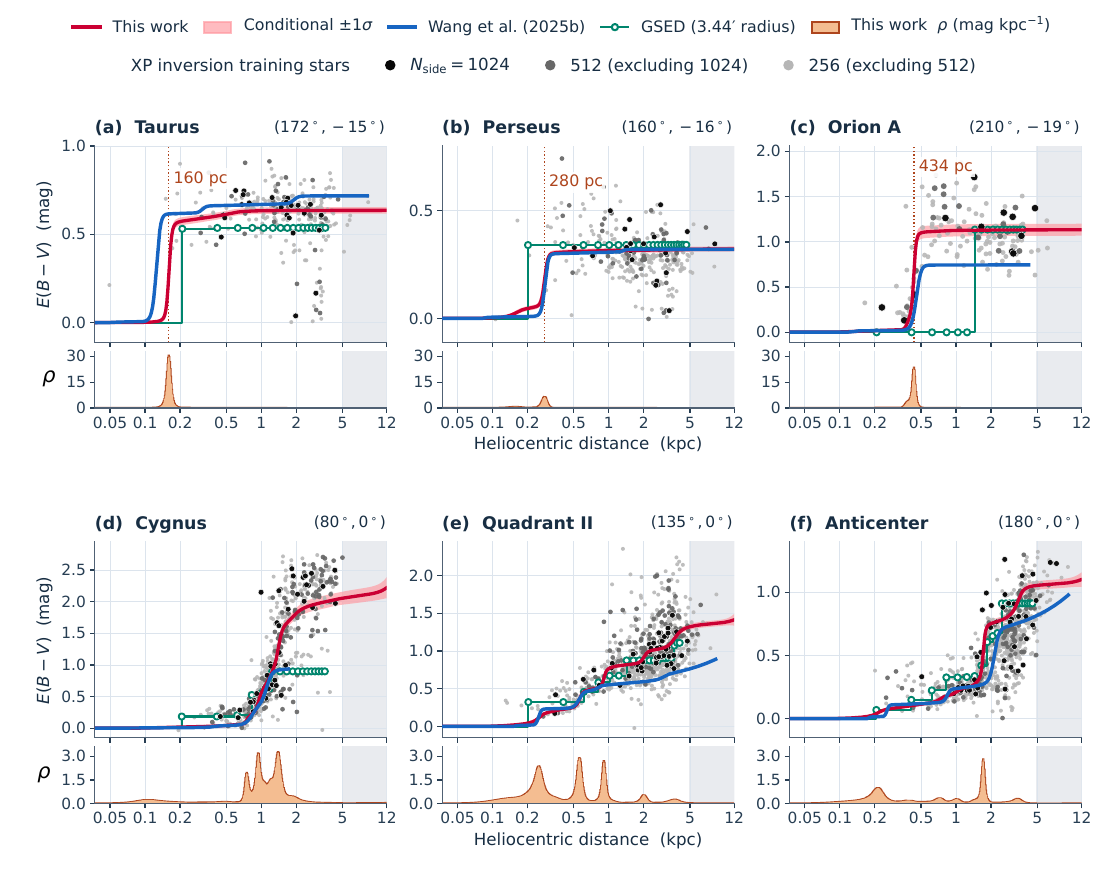}
\caption{Reddening as a function of heliocentric distance along six sightlines in Galactic coordinates $(\ell,b)$. The red curves and light red shading show our cumulative reddening and its conditional standard deviation in the $\ns=1024$ pixel containing the sightline. The orange profiles below each panel show the corresponding differential reddening. Dotted vertical lines in panels (a)--(c) mark the centers of the densest shells. Solid blue curves show the profiles of \citet{Wang2025} for the pixel containing each sightline, up to the maximum valid distance in that pixel. Open green circles and green steps mark the sampled values and curves of the fitted profiles from the GSED \citep{GSED2026} for a search radius of $3.44'$. Filled circles show the calibrated XP reddenings of the inversion training stars in the six $\ns=256$ pixels, plotted at their posterior mean distances. Black, dark gray, and light gray mark stars in the central $\ns=1024$ pixel, the rest of its $\ns=512$ parent, and the remainder of the $\ns=256$ pixel, respectively. The logarithmic distance axis extends to the model boundary at 12\,kpc. Gray shading marks distances beyond the 5\,kpc range analyzed here.}
\label{fig:xp_sightlines}
\end{figure*}

\begin{figure*}
\centering
\includegraphics[width=0.90\textwidth]{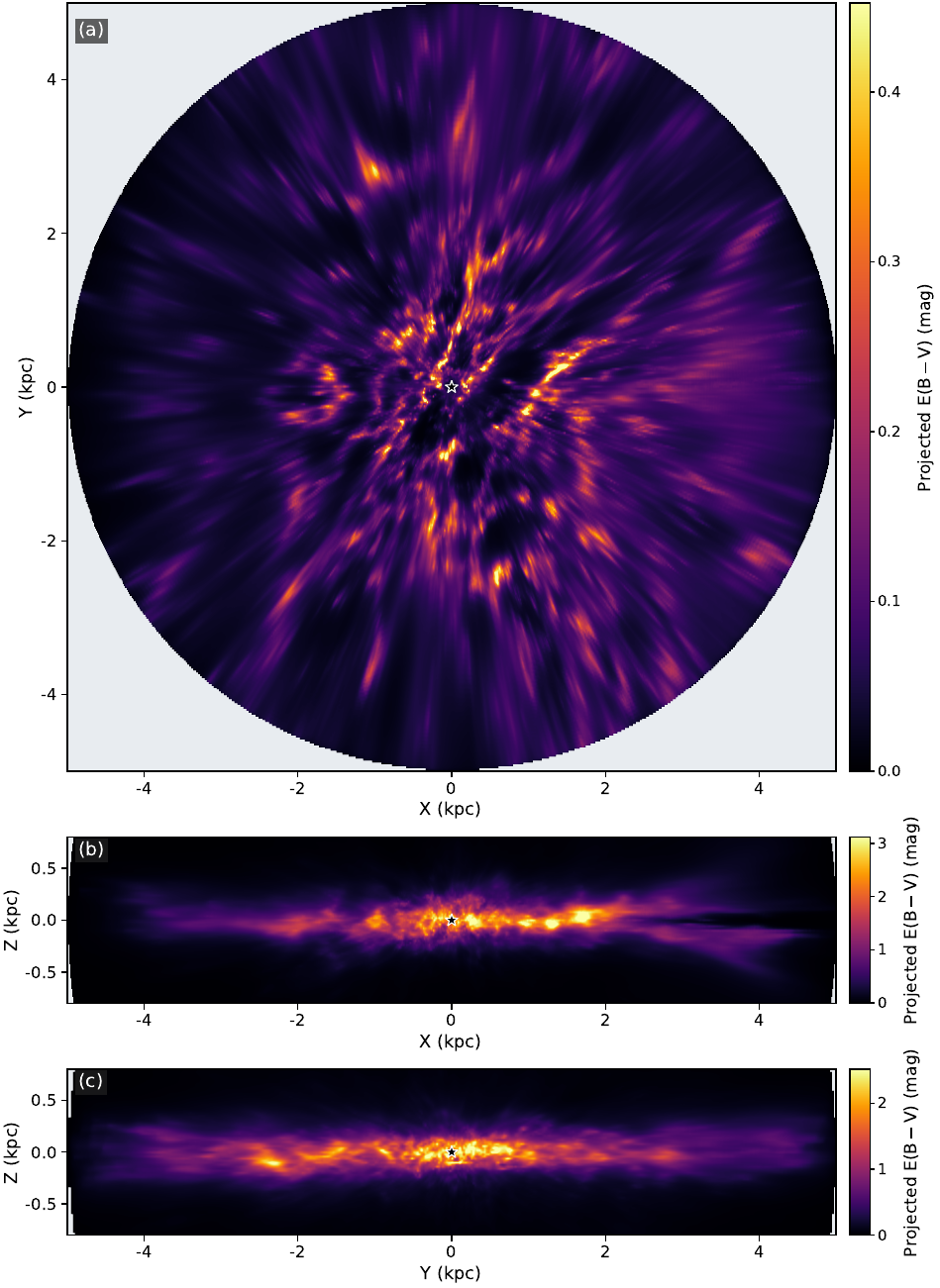}
\caption{Orthographic projections of the dust around the Sun. The differential reddening within $0.05\leq s\leq5$\,kpc and $|Z|\leq1.6$\,kpc is integrated along $Z$ in panel (a), $Y$ in panel (b), and $X$ in panel (c). Colors show the integrated reddening along each projection axis, and the upper limit of the color scale in each panel is the 99.9th percentile of the valid values. The edge-on views are enlarged around the Galactic plane. The star symbol marks the position of the Sun.}
\label{fig:ortho_proj}
\end{figure*}

\begin{figure*}
\centering
\includegraphics[width=.95\textwidth]{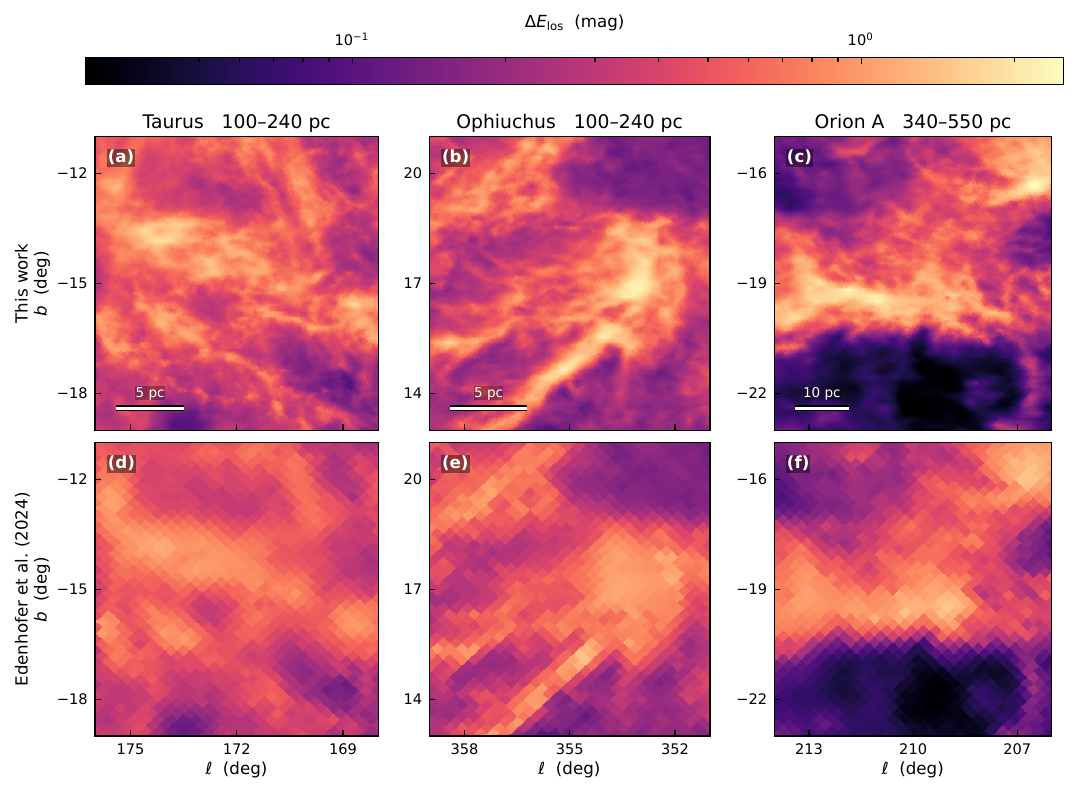}
\caption{Local structures of Taurus, Ophiuchus, and Orion~A. The three columns show three fields of $8^\circ\times8^\circ$. The first and second rows show the reddening increment $\Delta E_{\rm los}$ within the labeled distance intervals from this work and from \citet{Edenhofer2024}, respectively. Both rows use our reddening scale (Sect.~\ref{sec:sun26catalogs}). The white line segments in the first row are physical scale bars.}
\label{fig:clouds}
\end{figure*}

\begin{figure}
\centering
\includegraphics[width=\columnwidth]{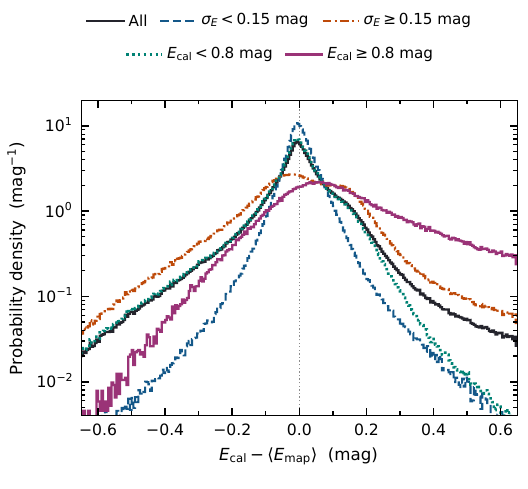}
\caption{Distribution of the reddening residuals for the all-sky final test sample. The residual $\delta_i$ is the calibrated stellar reddening minus the map prediction averaged over the stellar distance posterior. The black solid line shows all test stars, and the gray vertical dotted line marks zero residual. The same stars are grouped by the individual reddening error $\sigma_E$, shown as blue dashed and orange dash-dotted lines, and by the calibrated observed reddening $E_{\rm cal}$, shown as green dotted and purple solid lines. Each curve is normalized by the total number of stars in the group and the bin width of 0.005\,mag.}
\label{fig:test}
\end{figure}

Figure~\ref{fig:sky} shows the dust distribution within 5\,kpc of the Sun in six adjacent distance intervals. For each sightline, we compute the reddening increment within the interval and divide it by the path length. This allows slices of different thickness to be compared, although the peak values of narrow clouds decrease as the integration interval widens. In the nearest slice, the density enhancements toward Ophiuchus and Taurus lie near $(353^\circ,+17^\circ)$ and $(174^\circ,-14^\circ)$, respectively. At 250--600\,pc, the Orion molecular cloud complex, including Orion~A and Orion~B, extends to $b\simeq-20^\circ$. Closer to the Galactic plane, the enhancement near $(29^\circ,+4^\circ)$ coincides with the W40--Serpens South region of the Aquila Rift. At 0.6--1.2\,kpc, two prominent dust concentrations lie near the plane on nearly opposite sides of the sky. The feature at $\ell\simeq85^\circ$ traces the Cygnus Rift toward the North America and Pelican nebulae, while that at $\ell\simeq265^\circ$ coincides with Vela~C in the Vela Molecular Ridge.

At larger distances, most of the dust is concentrated near the Galactic plane. Part of this concentration toward low latitudes is a projection effect, because clouds at the same height subtend smaller latitudes at larger distances. In the interval of 3.5--5\,kpc, the median reddening increments within $3^\circ$ of the Large and Small Magellanic Clouds, centered at $(280.5^\circ,-32.9^\circ)$ and $(302.8^\circ,-44.3^\circ)$, are 24.7 and 15.6\,mmag, respectively, compared with 11.7 and 8.5\,mmag in the surrounding annuli of $5^\circ$--$8^\circ$. Within 0--2\,kpc, the excesses of the two central regions relative to the annuli are only $-0.1$ and $+3.2$\,mmag. If member stars of the Magellanic Clouds are placed inside the Milky Way because of parallax errors, their internal reddening is assigned to foreground dust. The Galactic foreground itself may also vary between the central regions and the annuli, so the difference between them cannot be subtracted directly as contamination. For extinction corrections in these directions, the variation of reddening with distance should be checked with Galactic stars of secure membership.

The left column of Fig.~\ref{fig:support} shows the cumulative reddening of our 3D map at 0.5, 1, 2, and 5\,kpc. The right column shows the corresponding conditional standard deviations estimated in Sect.~\ref{sec:map_uncertainties}. The growth of cumulative reddening with distance occurs mainly near the Galactic plane. For directions with $|b|<5^\circ$, the median cumulative reddening increases from 0.136\,mag at 0.5\,kpc to 0.557\,mag at 2\,kpc and reaches 0.837\,mag at 5\,kpc. By contrast, the medians for $|b|>30^\circ$ at these three distances are 0.026, 0.031, and 0.038\,mag. High-latitude sightlines soon leave the dust layer, whereas low-latitude sightlines may cross multiple dust clouds over several kiloparsecs.

The integrated maps in Fig.~\ref{fig:support} do not show how the reddening accumulates along individual sightlines. Figure~\ref{fig:xp_sightlines} therefore compares our cumulative reddening profiles with the calibrated XP reddenings of the inversion training stars along six representative sightlines, three toward nearby molecular clouds and three in the Galactic plane. We also show the map of \citet{Wang2025} and the profiles fitted by the Galactic Stellar Extinction Database \citep[GSED,][]{GSED2026}\footnote{\url{https://nadc.china-vo.org/data/gsed/}}. All profiles retain their original reddening scales.

Our profiles follow the overall trend of the stellar reddenings with distance. Toward Taurus, Perseus, and Orion~A, foreground stars are few but mostly have low reddenings, while the stars behind the clouds are clearly reddened. The model describes this transition with a single steep rise and a nearly flat profile behind the cloud. In the Galactic plane, the reddening instead grows through several successive steps, which indicates that these sightlines cross multiple dust layers. The stars scatter considerably around the profiles, especially behind dense clouds and at large distances. Reddening errors and distance uncertainties contribute to this scatter, as do real variations in dust column between neighboring pixels, because the stars shown cover a larger area than the $\ns=1024$ pixel for which the profile is drawn. Toward Cygnus, many distant stars in and around this pixel lie above our profile, which suggests that the map may underestimate the reddening behind the densest dust in this direction. This discrepancy may arise from the limited sampling of distant stars behind dense clouds. High extinction preferentially removes background stars from the magnitude-limited Gaia sample, while the large distance uncertainties of the remaining stars weaken the constraints on the location of the dust. Under these conditions, spatial regularization may smooth out dense structures and lead to an underestimate of the cumulative reddening.

The profiles toward the nearby clouds illustrate how agreement in cumulative reddening can differ from agreement in cloud distance. Toward Perseus, our map and that of \citet{Wang2025} agree closely in both the location and amplitude of the main rise. Toward Taurus, the rise occurs closer to the Sun in the map of \citet{Wang2025}, but the two profiles reach similar reddenings behind the cloud. The GSED profiles toward both clouds show a substantial rise by the first nonzero distance sample, at about 0.2\,kpc. The vertical steps in the GSED curves in Fig.~\ref{fig:xp_sightlines} mark the sampling distances, so the location of a rise within a sampling interval remains uncertain.

Toward Orion~A, both our map and that of \citet{Wang2025} show a steep rise near 0.4\,kpc, whereas the main rise in GSED falls between the samples at 1.24 and 1.45\,kpc. Despite this difference in the location of the rise, our map and GSED give nearly identical cumulative reddenings at 1.66\,kpc (1.13 and 1.14\,mag, respectively), compared with 0.74\,mag for \citet{Wang2025}.

Sparse sampling immediately behind Orion~A likely contributes to the delayed rise in the GSED profile. High extinction dims background stars and can push them below the survey magnitude limits. The GSED query within $3.44'$ of this sightline returns only 52 stellar reddening measurements, just three of which have estimated distances between 0.4 and 0.6\,kpc. Both our inversion and that of \citet{Wang2025} draw on stars along neighboring sightlines to constrain the cloud distance. Our multiscale model shares information across pixels, while the adaptive grid of \citet{Wang2025} groups stars over a larger angular area in this direction.

In the Galactic plane, our profile in the second quadrant follows GSED more closely than the map of \citet{Wang2025}, which gives lower reddenings beyond the nearest clouds. Toward the Galactic anticenter, the main rise in our map lies closer to the Sun than that of \citet{Wang2025}, but the difference in cumulative reddening decreases behind the cloud complex. Toward Cygnus, the profiles diverge beyond 1\,kpc. At 1.66\,kpc, our map gives 1.66\,mag, compared with 0.94\,mag for \citet{Wang2025} and 0.90\,mag for GSED.

Sampling a wider area can also affect the inferred reddening amplitude. In a structured cloud, the same angular window can include both a dense ridge and more transparent sightlines. The maps also differ in how they distribute dust along the line of sight. \citet{Wang2025} fit a diffuse component and a set of cloud layers, whereas our model allows the density to vary over multiple radial scales. Finally, magnitude limits preferentially remove stars behind dense clouds. Differences in the available background stars can therefore affect the inferred reddening even when the maps locate the same cloud.

\subsection{Dust structures on different spatial scales}
\label{sec:clouds}
Along the Galactic plane, the cumulative reddening keeps growing over several kiloparsecs, whereas high-latitude sightlines soon exit the dust layer. To reduce the effect of projection geometry, we turn to heliocentric Cartesian coordinates. Figure~\ref{fig:ortho_proj} shows three orthographic projections of the dust distribution within 5\,kpc of the Sun.

In the face-on view along the $Z$ axis, clouds with high reddening are arranged along kiloparsec-scale dust lanes, and low-reddening cavities of various sizes lie between the lanes. This pattern is also seen in existing 3D dust maps \citep{Chen2019,Vergely2022,Edenhofer2024}. The elongated structures near the Sun include the Radcliffe Wave, the Split, and the Sagittarius--Carina Spur \citep{Alves2020,Chen2020,Lallement2022}. Compression by spiral arms, shear from the differential rotation of the Galaxy, gas self-gravity, and stellar feedback may all affect the morphology of these dust lanes. Beyond about 3\,kpc from the Sun, narrow apparent radial streaks are also visible. Distance uncertainties elongate clouds along the line of sight, so the lengths of these streaks cannot be directly
interpreted as the physical sizes of the clouds.

The two edge-on views in Fig.~\ref{fig:ortho_proj}b,c show how the thickness and position of the dust layer vary across the disk. Most of the dust is concentrated near the Galactic plane, but the center of the high-reddening band moves up and down with position. In the $X$--$Z$ projection, the integrated reddening on the side toward the Galactic center, at $0\lesssim X\lesssim2$\,kpc, is higher than that on the opposite side at $X<0$, consistent with the increase of dust density toward the inner disk. Farther toward the inner disk, at $X\gtrsim2.5$\,kpc, the integrated reddening near $Z\simeq0$ instead weakens, and two faint bands of enhanced reddening appear at $Z\simeq\pm0.15$\,kpc. This does not indicate a lack of dust in the midplane of the inner disk. Optical surveys miss a large fraction of the background stars along low-latitude sightlines with very high extinction, so the distant midplane lacks effective stellar constraints and the inferred density falls back to low values.

In the $Y$--$Z$ and $X$--$Z$ edge-on views, the thin dust disk is not a smooth and symmetric plane but shows clear undulations in the $Z$ direction and arc-like outlines along the Galactic plane. In the physical picture of the interstellar medium recently derived from 3D dust maps \citep{Wang2026}, stellar winds from massive stars, supernova explosions, and other stellar feedback processes continuously shape the interstellar medium and form many superbubbles that break out of the disk. The vertical wiggles and wave-like undulations within several kiloparsecs of the Sun then mainly reflect the superposition, in orthographic projection, of dense bubble walls with different orientations and sizes. This picture is also consistent with the network of low-density cavities and dense shell walls that is widespread around the Sun in the face-on view.

Near the Sun, a low-reddening region with a size of about 150--250\,pc corresponds to the Local Bubble, and several high-reddening clouds can be identified along its edge. In the kiloparsec-scale face-on view, the nearby molecular clouds appear only as a few bright spots close to the Sun. To resolve the internal structure of these spots and test the performance of our map on small scales, we analyze three well-studied nearby molecular clouds, namely Taurus, Ophiuchus, and Orion~A. Figure~\ref{fig:clouds} shows the reddening increment $\Delta E_{\rm los}$ within 100--240\,pc for Taurus and Ophiuchus and within 340--550\,pc for Orion~A, and compares it with the results of \citet{Edenhofer2024} in the same fields and distance intervals.

The positions of the main ridges in the three cloud regions agree between the two rows, while the internal structures of the ridges differ from cloud to cloud. The main ridge of Taurus extends along Galactic longitude, and several nearly parallel filaments can be resolved in our map. The filaments of Ophiuchus converge from different directions onto an arc-shaped main ridge, and one of them extends obliquely from low latitudes to the high-reddening region near $b\simeq16^\circ$. The ridge of Orion~A has a sharp boundary on the side of $b\simeq-20.5^\circ$ and several branches on the side toward the Galactic plane.

The differences between the two maps are most evident on the high-reddening ridges. We convert the reddening increments of \citet{Edenhofer2024} to our scale, as described in Sect.~\ref{sec:sun26catalogs} and Table~\ref{tab:sun26compare}, and compare the distributions of $\Delta E_{\rm los}$ at the same $240\times240$ sampling points in each field. Across the three fields, the median reddening increments in our map are 0.010--0.031\,mag lower than those of \citet{Edenhofer2024}, yet the 99th percentiles are 0.380--0.658\,mag higher. In Ophiuchus, for example, the medians are 0.380 and 0.411\,mag, respectively, whereas the 99th percentiles are 1.765 and 1.107\,mag. The excess at the peaks therefore reflects stronger contrast within the fields rather than a uniform increase in the reddening assigned to the clouds. The angular sampling interval of our map is about $3.44'$, compared with about $13.8'$ for the map of \citet{Edenhofer2024}. Finer sampling may help preserve narrow peaks, although the different spatial priors and stellar samples also affect the ridge contrast.

\subsection{Error analysis}
\label{sec:errors}

\subsubsection{Reddening residuals in the final test sample}

We use the $3\,053\,829$ stars reserved for the final test in Sect.~\ref{sec:refine} to evaluate how accurately the all-sky map predicts the reddenings of individual stars. For each star, we compute the cumulative reddening $E_i(s)$ at different distances along its sightline and average it over the distance posterior of the star to obtain the reddening predicted by the map,
\begin{equation}
 \langle E_{{\rm map},i}\rangle=\sum_k w_{ik}E_i(s_{ik}).
 \label{eq:ei_predict}
\end{equation}
The difference between the calibrated reddening of the star and this prediction is
\begin{equation}
 \delta_i=E_{{\rm cal},i}-\langle E_{{\rm map},i}\rangle.
 \label{eq:test_residual}
\end{equation}

Figure~\ref{fig:test} shows the residual distribution of the final test sample and compares how the residuals vary with the individual reddening error and the observed reddening. The median residual of all test stars is $+0.94$\,mmag. The center of the distribution is close to zero, but both sides have broad wings. The median absolute residual is 0.057\,mag, and the mean absolute error and root-mean-square error are 0.104 and 0.179\,mag, respectively.

When the stars are grouped by individual reddening error, the difference between the two groups is most evident in the wings of the residual distribution. Stars with $\sigma_E<0.15$\,mag cluster around zero residual, and only $0.96\%$ of them have $|\delta_i|>0.3$\,mag. For stars with $\sigma_E\geq0.15$\,mag, this fraction rises to $12.41\%$. The large residuals in the all-sky sample therefore come mainly from stars with large individual reddening errors.

When the stars are grouped by observed reddening, the residual distribution of the high-reddening group is broader and extends farther toward positive values, as shown in Fig.~\ref{fig:test}. For the $2\,747\,453$ stars with $E_{\rm cal}<0.8$\,mag, the median residual is about $-0.003$\,mag and the NMAD is about 0.076\,mag. For the $306\,376$ stars with $E_{\rm cal}\geq0.8$\,mag, the median residual is $+0.122$\,mag and the NMAD is about 0.217\,mag. The positive residuals of the high-reddening group may arise partly because the map underestimates the reddening of dense clouds. The inversion relies mainly on the reddening difference between stars in front of and behind a cloud to determine the reddening contributed by the cloud. On sightlines through a cloud core, dust dims the background stars, and some of them fall below the detection limit of Gaia. If the background stars with measurable reddenings lie mainly around the periphery of the core, the inversion may underestimate the reddening increment through the core, so that the observed reddenings of test stars behind the core exceed the map predictions. Dividing the sample by observed reddening also biases the residuals of the high-reddening group toward positive values, because the same measurement both assigns the star to a group and enters the residual. Suppose that the true reddening and the map prediction of a star are both 0.79\,mag. If the measured value is 0.83\,mag, the star enters the high-reddening group with a residual of $+0.04$\,mag. If the measured value is 0.75\,mag, a negative residual of the same size is counted in the low-reddening group. Therefore, even if the map prediction is accurate near the threshold, the high-reddening group preferentially includes stars whose measured values are too high.

\subsubsection{Uncertainties of the dust density and cumulative reddening}
\label{sec:map_uncertainties}

The residuals in the final test sample are affected by the reddening measurements, the stellar distances, and the map predictions. Here we fix the inversion training sample, the reddening calibration, and the density model, and estimate two conditional uncertainties of the map itself. One is the uncertainty $\sigma_{\rho}$ of the dust density $\rho$ in each voxel, and the other is the uncertainty $\sigma_{E,\rm map}$ of the cumulative reddening $E(B-V)$ integrated to a given distance in a given direction. \citet{Leike2022} draw posterior samples with a Fisher--Laplace approximation to estimate the uncertainty of their 3D extinction map. In a similar way, we adopt a local Gaussian approximation around the inversion solution to estimate the conditional uncertainties of our map \citep{MacKay2003}.

In the inversion, each star constrains the density field with a weight set by its distance posterior and reddening error. After the inversion, we combine these stellar constraints with the prior and describe the possible perturbations of the density coefficients around the solution with a multivariate Gaussian distribution, from which we draw 128 samples. We propagate each perturbation to first order to the density in each shell and compute the standard deviation of the 128 realizations in each voxel as the conditional uncertainty of the differential reddening in the shell,
\begin{equation}
 \sigma_{\rho,pj} =
 \left[\frac{1}{128}\sum_{k=1}^{128}
 \left(\Delta\rho_{pj}^{(k)}-\overline{\Delta\rho}_{pj}\right)^2\right]^{1/2},
 \label{eq:rho_cond_sd}
\end{equation}
where $\overline{\Delta\rho}_{pj}$ is the mean density perturbation of the voxel over the 128 draws, and $\sigma_{\rho,pj}$ and $\rho_{pj}$ are both in units of $\mk$. For the cumulative reddening, we first integrate the density perturbation of each draw along the sightline to distance $s$ following Eq.~\eqref{eq:rho}, which gives
\begin{equation}
 \Delta E_p^{(k)}(s)=\sum_j L_j(s)\,\Delta\rho_{pj}^{(k)},
 \qquad k=1,\ldots,128 .
 \label{eq:map_draw}
\end{equation}
The standard deviation of these 128 values of $\Delta E_p^{(k)}(s)$ is $\sigma_{E,\rm map}(p,s)$.

The right column of Fig.~\ref{fig:support} shows the all-sky distribution of $\sigma_{E,\rm map}$. At the four distances in the figure, from near to far, the all-sky medians are 3.60, 3.48, 3.51, and 4.34\,mmag. The differences between Galactic latitudes become more pronounced with increasing distance. From 0.5 to 5\,kpc, the median increases from 7.02 to 18.41\,mmag for $|b|<5^\circ$ and from 2.93 to 3.97\,mmag for $|b|>30^\circ$. High-latitude sightlines exit the main dust layer at small distances, whereas low-latitude sightlines may cross several cloud layers over several kiloparsecs.

\begin{figure*}
\centering
\includegraphics[width=.85\textwidth]{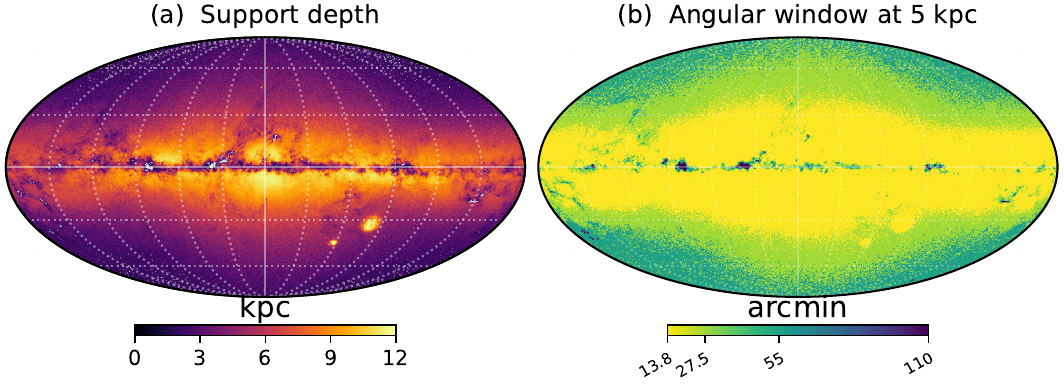}
\caption{Support depth and angular window supported by background stars. Panel (a) shows the outer radius of the most distant shell that passes the background-star test at $\ns=256$. Gray marks directions in which no shell tested at this scale reaches the threshold. Panel (b) shows the characteristic angular size of the smallest window that passes the background-star test at 5\,kpc, expressed in arcminutes. The all-sky maps are in Mollweide projection with the Galactic center in the middle.}
\label{fig:depthmap}
\end{figure*}

\begin{figure*}
\centering
\includegraphics[width=.98\textwidth]{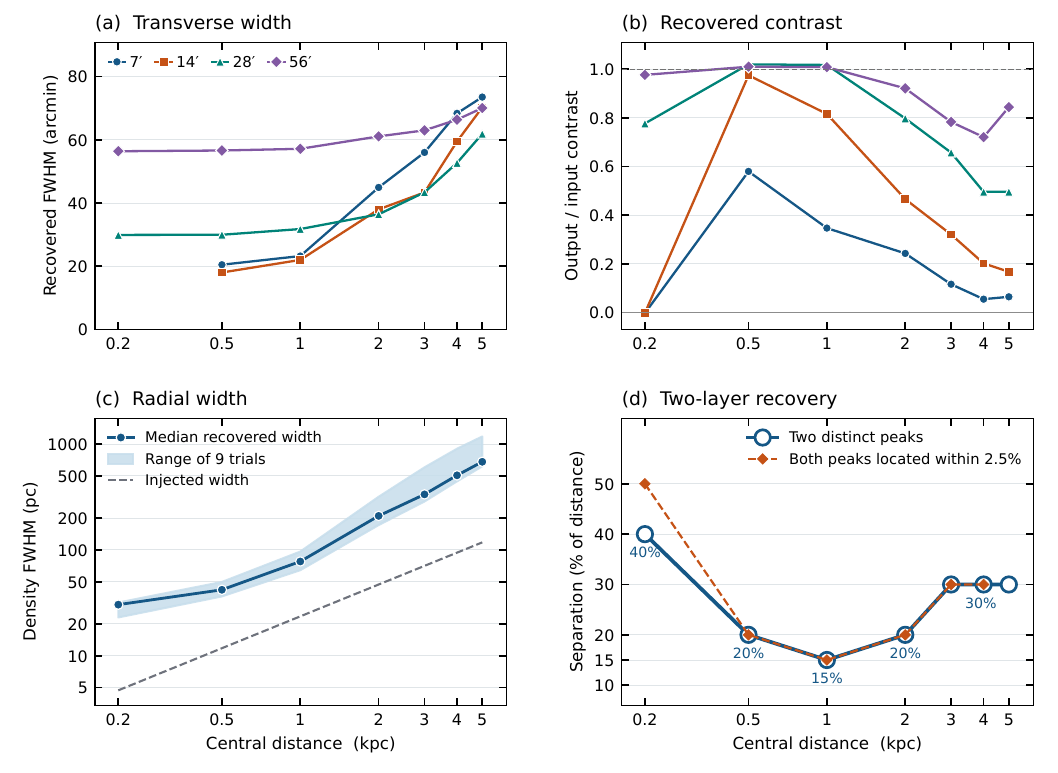}
\caption{Recovery of simulated filaments and cloud layers as a function of distance. (a) Median recovered transverse FWHM for each input filament width. Points with fewer than five valid fits in nine trials are omitted. (b) Median fraction of the input ridge-to-background reddening contrast recovered in all nine trials. Symbols are as in panel (a). (c) Radial FWHM of an isolated layer. The blue line and shading show the median and full range of nine trials. The dashed line gives the input FWHM of $0.0235d$. (d) Smallest tested separation, expressed as a percentage of the central distance $d$, at which at least five of nine trials distinguish two peaks (open circles) or locate both within $0.025d$ of their input distances (diamonds). Labels give the separation for two distinct peaks. Lines connect the first qualifying values at the sampled distances. At 5\,kpc, no tested separation meets the location criterion in a majority of trials.}
\label{fig:radial27}
\end{figure*}

\begin{table*}
\caption{Comparison of five 3D dust maps with the star-pair reddenings of \citet{Sun2026} on a common reddening scale.}
\label{tab:sun26compare}
\centering\small
\setlength{\tabcolsep}{3pt}
\begin{tabular*}{\textwidth}{@{\extracolsep{\fill}}lrrrcrr@{}}
\toprule
& & \multicolumn{2}{c}{Transformation} & \multicolumn{1}{c}{All valid matches} & \multicolumn{2}{c}{Stars in common}\\
\cmidrule(lr){3-4}\cmidrule(lr){5-5}\cmidrule(lr){6-7}
Dust map & $N$ & $\alpha$ & $\beta$ & \multicolumn{1}{c}{NMAD} & Median & NMAD\\
\midrule
This work & $7\,469\,662$ & 6.03 & 0.91865 & 26.10 & $+1.44$ & 24.04\\
\citet{Wang2025} & $7\,466\,124$ & 10.44 & 0.86323 & 28.69 & $-0.71$ & 26.37\\
\citet{Guo2021} & $7\,391\,312$ & 6.99 & 0.86946 & 33.94 & $+3.87$ & 31.08\\
\citet{Green2019} & $6\,388\,194$ & 5.98 & 0.81824 & 40.09 & $+6.46$ & 39.61\\
\citet{Edenhofer2024} & $3\,523\,776$ & 19.15 & 0.83080 & 31.22 & $+1.32$ & 30.97\\
\bottomrule
\end{tabular*}
\tablefoot{$N$ is the number of valid matches within 5\,kpc used both to fit the transformation and to compute the NMAD under All valid matches. Residuals are the converted map predictions minus the star-pair reddenings of \citet{Sun2026}. Medians and NMADs are in mmag. The zero point $\alpha$ is in mmag, except for \citet{Edenhofer2024}, whose map is on the dimensionless extinction scale of \citet{Zhang2023}; for that map, $\alpha$ is given in units of $10^{-3}$ of this scale. The slope $\beta$ is in the corresponding input units per magnitude of star-pair reddening.}
\end{table*}

\begin{figure*}
\centering
\includegraphics[width=.9\textwidth]{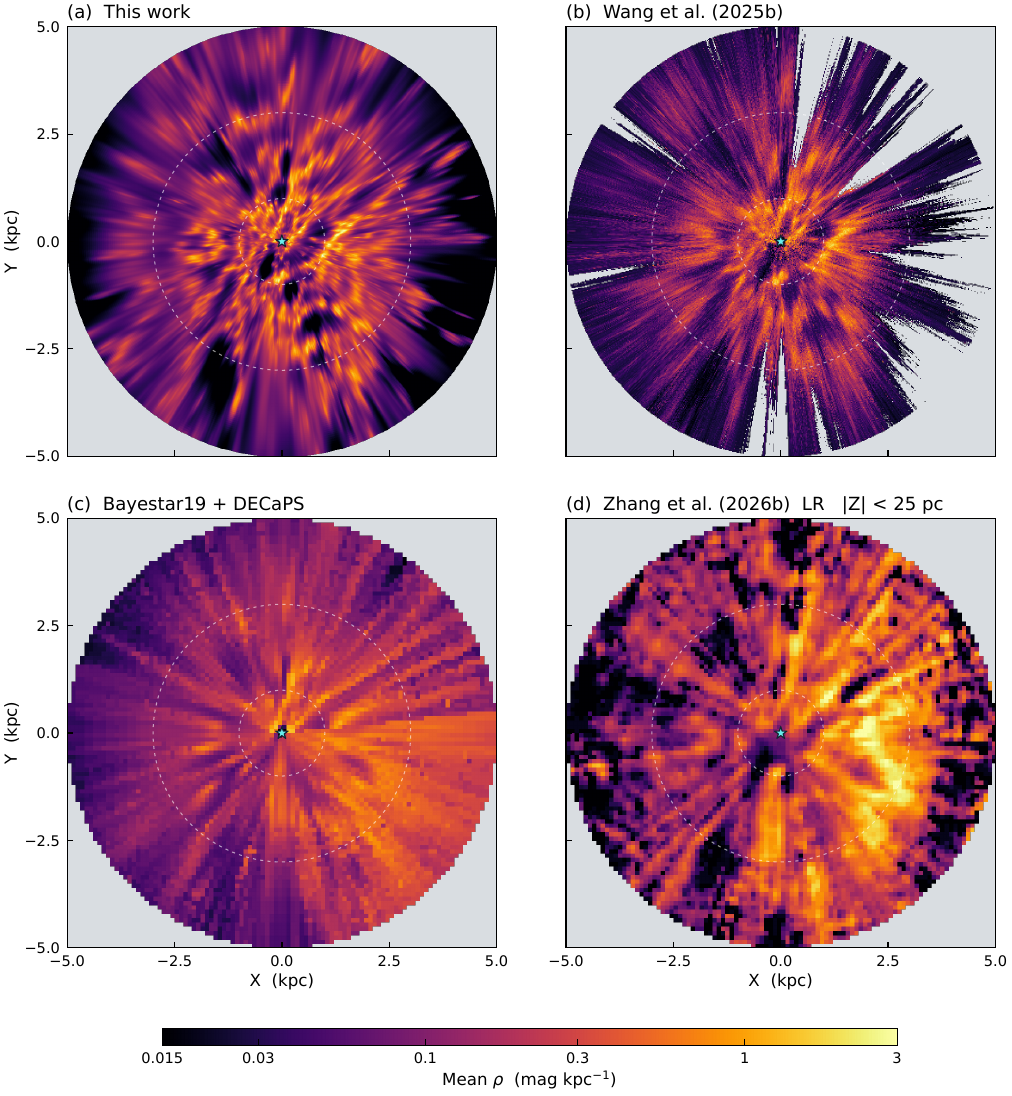}
\caption{Face-on views of the Galactic disk within 5\,kpc of the Sun. Panel (a) shows our density field averaged over height. Panel (b) shows the density of \citet{Wang2025}, restricted to the valid distance range of each sightline. Panel (c) shows the combined map of Bayestar19 and the DECaPS \citep{Green2019,Zucker2025}. The first three panels cover $|Z|<100$\,pc. Panel (d) shows the LR map of \citet{Zhang2026}, for which only the two-dimensional result within $|Z|<25$\,pc is available. The star symbol marks the Sun. The color scale shows the differential reddening $\rho$ averaged over height. The dashed circles have radii of 1 and 3\,kpc. Gray marks areas that have no valid data or are not shown.}
\label{fig:disk5}
\end{figure*}

\begin{figure*}
\centering
\includegraphics[width=.9\textwidth]{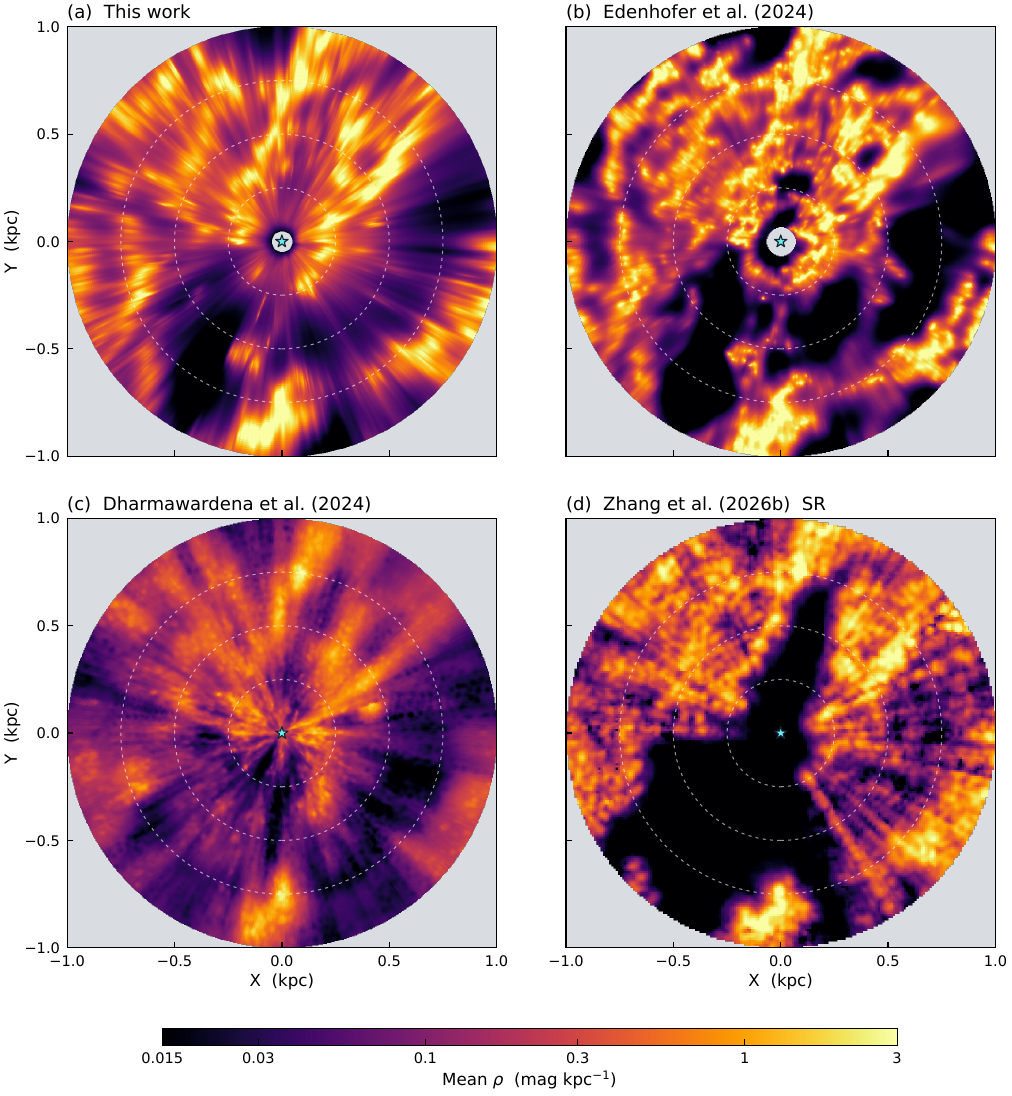}
\caption{Mean dust density within 1\,kpc of the Sun and $|Z|<25$\,pc. The panels show, in order, this work, \citet{Edenhofer2024}, \citet{Dharmawardena2024}, and the SR map of \citet{Zhang2026}. Panel (b) uses the same conversion to our scale as Fig.~\ref{fig:clouds}. The dashed circles have radii of 0.25, 0.5, and 0.75\,kpc. The coordinates and color scale are the same as in Fig.~\ref{fig:disk5}. }
\label{fig:disk1}
\end{figure*}

\begin{figure*}
\centering
\includegraphics[width=.98\textwidth]{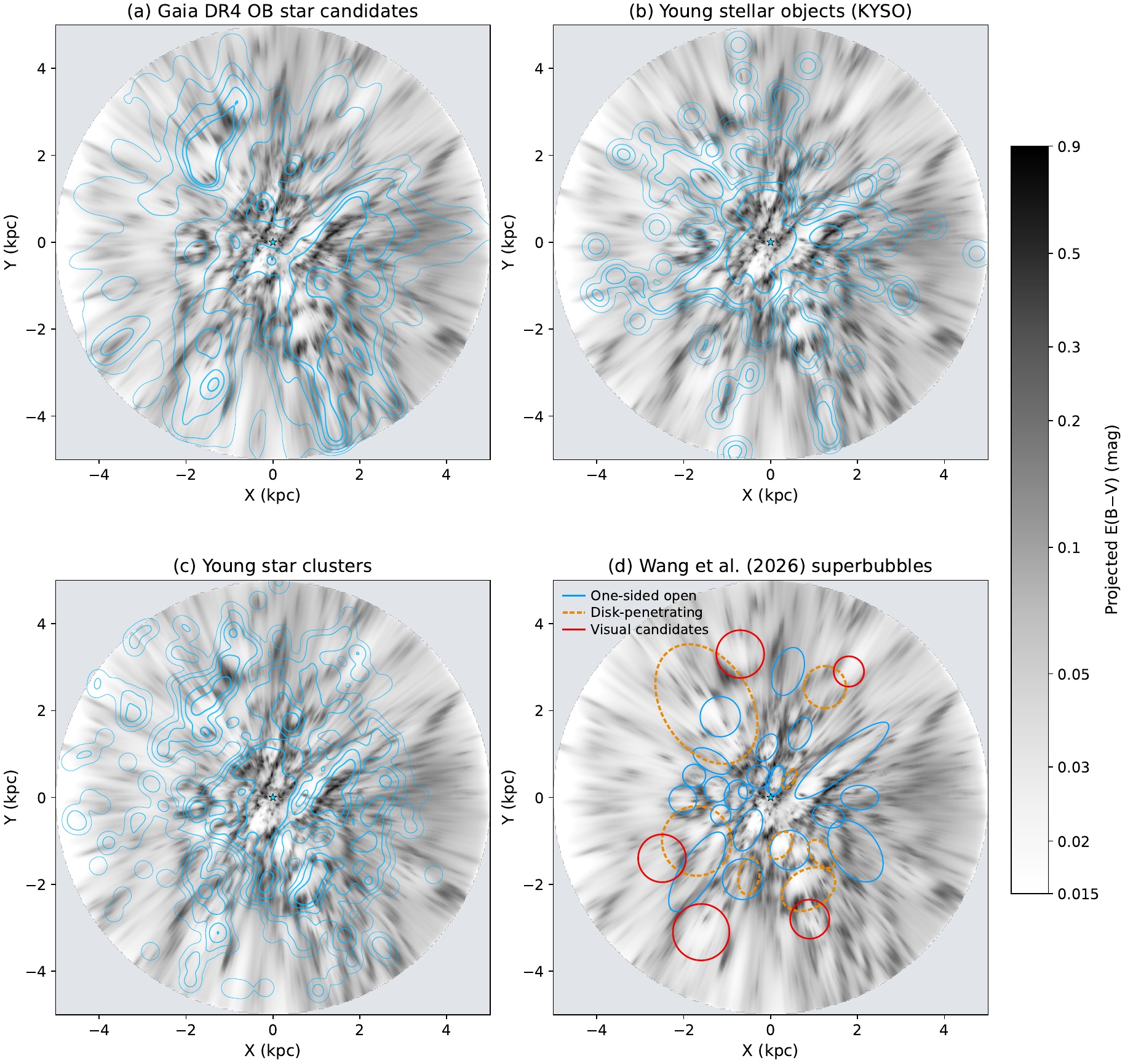}
\caption{Comparison of the projected reddening with tracers of star formation. The gray-scale background is the projection of the density field along $Z$, as in Fig.~\ref{fig:ortho_proj}a, and the star symbol marks the Sun. The cyan contours in the first three panels show the smoothed surface density of Gaia DR4 OB star candidates in panel (a), young stellar objects (YSOs) from the Konkoly Optical YSO (KYSO) catalog \citep{Marton2023} in panel (b), and young star clusters \citep{HuntReffert2024} in panel (c), at the 40th, 60th, 75th, 88th, and 95th percentiles of the nonzero smoothed densities. The contours are derived from counts on a 40\,pc grid smoothed with a Gaussian kernel with a standard deviation of 140\,pc. No cut in $|Z|$ is applied to these three samples, which are limited to $s\le5$\,kpc and contain 387\,446, 7\,450, and 1\,578 sources, respectively. In panel (d), solid blue ellipses show the 22 one-sided open superbubbles of \citet{Wang2026}, dashed orange ellipses show the eight disk-penetrating superbubbles, and red circles show five visually identified candidates farther out that are not in that catalog. }
\label{fig:tracers}
\end{figure*}

\section{Discussion}
\label{sec:discussion}

\subsection{Map depth and resolution}
\label{sec:width}

The interpretation of a dust lane depends on how far it can be traced and on how much of its apparent width reflects the structure of the dust itself. Our grid samples the sky at $3.44'$ and, beyond 50\,pc, the radial direction at intervals of about $1.1\%$ of the heliocentric distance. The effective depth and resolution are, however, set by the stellar sampling and the inversion rather than by the grid alone. The stellar sampling determines how far a structure can be followed at a given angular scale (Fig.~\ref{fig:depthmap}). To assess what can be resolved within that volume, we inject clouds of known size and measure both the broadening of a single structure by the inversion and the minimum separation at which two layers can be distinguished (Fig.~\ref{fig:radial27}).

\subsubsection{Map depth and angular sampling}
\label{sec:map_support}

A cloud can be traced in reddening only if stars are observed behind it. As the number of background stars decreases with distance, a larger solid angle is needed to include enough stars to constrain the dust column. We therefore examine both the distance to which dust can be traced within a fixed angular window (Fig.~\ref{fig:depthmap}a) and the window size required at a given distance (Fig.~\ref{fig:depthmap}b).

Both analyses use the same measure of stellar sampling. For a shell with outer radius $r_{j+1}$, we sum over the inversion training stars in the angular window to obtain the effective number of background stars,
\begin{equation}
N_{\rm bg}(j)=\sum_i P_i(s>r_{j+1})
\min\!\left[1,\frac{(0.05\,{\rm mag})^2}
{\sigma_{E,i}^2+(0.006\,{\rm mag})^2}\right].
\label{eq:rad27support}
\end{equation}
The first factor is the probability that star $i$ lies beyond the shell, evaluated from its distance posterior (Eq.~\eqref{eq:dist}). The second factor assigns lower weights to stars with larger reddening uncertainties, so that each star contributes at most one unit. We require $N_{\rm bg}\geq5$.

To determine how far dust can be traced at a given angular scale, we first fix the window at $\ns=256$, which corresponds to an angular size of about $13.8'$. Along each sightline, we define the support depth at this scale as the outer radius of the most distant shell that meets the threshold. The sampling test starts from a window with a transverse size of about 8\,pc at the shell center, subject to a resolution limit of $16\leq\ns\leq256$. This initial window reaches $\ns=256$ at about 1.43\,kpc, and only shells beyond this distance enter the depth estimate in Fig.~\ref{fig:depthmap}a.

The threshold is met in at least one such shell over $99.4\%$ of the sky. Across these directions, the median support depth is 4.8\,kpc, with 16th and 84th percentiles of 2.7 and 7.8\,kpc. The median reaches 6.9\,kpc in the Galactic plane ($|b|<5^\circ$), compared with 3.2\,kpc at high latitudes ($|b|>30^\circ$). The higher stellar surface density in the plane generally allows dust to be traced to larger distances, although obscuration by dense clouds locally reduces the number of detectable background stars.

The angular window is computed for every shell in the same way. Figure~\ref{fig:depthmap}b  shows the result for a representative distance of 5 kpc, using the shell containing 5 kpc as in Fig.~\ref{fig:support}. At this distance, the smallest tested window, $\ns=256$, spans about 20 pc. If a window contains fewer than five effective background stars, its angular width is doubled by halving $\ns$ until the threshold is met. The initial $13.8'$ window is sufficient over $47.1\%$ of the sky. A further $34.4\%$ requires a $27.5'$ window, and the remaining directions require $55'$ or $110'$. At 5\,kpc, the background-star threshold therefore corresponds to a transverse span of about 20\,pc over nearly half of the sky, but of at least 80\,pc over almost one fifth.

We record the selected $\ns$ for each shell in \texttt{window\_nside}, where a value of zero indicates that even the widest window ($\ns=4$) fails the test. The separate \texttt{suspect} flag identifies possible density underestimates, where the inferred density is low relative to the prior and the background stars are less reddened than those in the parent window. Neither diagnostic changes the density field at $\ns=1024$. The window size describes only the sampling by background stars. To determine how narrow a structure can be recovered from these stars, we next measure the broadening of simulated filaments.

\subsubsection{Transverse resolution of the dust map}

To determine how faithfully the map recovers the width and contrast of narrow structures on the sky, we inject simulated filaments at distances $d=0.2$, 0.5, 1, 2, 3, 4, and 5\,kpc. Each filament contributes 0.20\,mag of reddening along its axis and has a Gaussian transverse profile with a full width at half maximum (FWHM) of $7'$, $14'$, $28'$, or $56'$. Its density along the line of sight is also Gaussian, with an FWHM of $0.0235d$.

The simulations retain the sky positions, parallaxes, and measurement errors of the inversion training stars in three fields. Each field comprises the $\ns=32$ pixel containing $(\ell,b)=(80^\circ,0^\circ)$, $(210^\circ,-19^\circ)$, or $(172^\circ,-15^\circ)$, together with its neighboring pixels. We draw a mock distance for each star from its posterior, integrate the simulated density and a uniform background of $0.04\,\mk$ to this distance, and add Gaussian noise with standard deviation $q_i$ from Eq.~\eqref{eq:scale}. We then apply the same grid, prior, and likelihood as for the all-sky map. Three filament orientations per field, each with an independent noise realization, give nine trials per width and distance.

To isolate the filament, we subtract a reconstruction of the background alone, obtained with the same mock distances and noise deviates, and integrate the difference from $0.8d$ to $1.2d$. We measure the recovered width by fitting a Gaussian plus a constant to the transverse profile. The contrast is the mean reddening within half an input FWHM of the axis minus that in two strips located $60'$--$90'$ from the axis. We express it as a fraction of the input contrast.

The recovered filaments become broader and fainter with distance (Fig.~\ref{fig:radial27}a,b). For the $14'$ filament, the median recovered FWHM increases from $22'$ at 1\,kpc to $43'$ at 3\,kpc and $70'$ at 5\,kpc, corresponding to about 6, 38, and 102\,pc, respectively. The median fraction of the contrast retained decreases from $82\%$ to $32\%$ and then to $17\%$. At 5\,kpc, the $56'$ filament also appears about $70'$ wide but retains $84\%$ of its contrast. Filaments with very different intrinsic widths can therefore have similar apparent widths, and a ridge traced over several kiloparsecs may contain much narrower structures.

Narrow filaments are also difficult to recover nearby. At 200\,pc, the $7'$, $14'$, and $28'$ filaments yield valid widths in zero, three, and seven of the nine trials, respectively. Distant background stars constrain the total reddening, but placing a narrow ridge at the correct distance also requires stars immediately in front of and behind it. The angular windows in Fig.~\ref{fig:depthmap} therefore do not provide a direct measure of the narrowest detectable filament.

\subsubsection{Radial resolution of the dust map}

Along the line of sight, broadening can make a thin cloud appear extended or merge two clouds into a single feature. We test these two effects separately using the same fields, distances, and inversion procedure as for the filaments, with three noise realizations per field.

In the single-layer test, a reddening increment of 0.20\,mag is applied uniformly across each field with an input radial FWHM of $0.0235d$. We measure the recovered FWHM from the density profile averaged over the central $\ns=32$ pixel after subtracting the uniform background. In the two-layer test, two such layers are centered at $d-\Delta d/2$ and $d+\Delta d/2$, with separations of 10, 15, 20, 30, 40, and 50\% of $d$. We consider them resolved when exactly two peaks between $0.7d$ and $1.3d$ have a prominence of at least 10\% of the maximum density in that interval, with one peak on either side of $d$. We consider them accurately located when each peak also lies within $0.025d$ of its input position.

The median recovered width of a single layer increases from 30\,pc at 0.2\,kpc to 78\,pc at 1\,kpc and 680\,pc at 5\,kpc (Fig.~\ref{fig:radial27}c). Between 0.5 and 5\,kpc, it corresponds to $8\%$--$14\%$ of the distance. The widths vary among the fields. At 5\,kpc, the median reaches 1.16\,kpc in the Galactic plane, compared with 0.68 and 0.64\,kpc in the other two fields.

The smallest tested separations at which two layers are resolved in at least five of nine trials are 80, 100, 150, and 400\,pc at 0.2, 0.5, 1, and 2\,kpc, respectively, and $30\%$ of the distance at 3--5\,kpc (Fig.~\ref{fig:radial27}d). Resolved layers are not necessarily located accurately. At 5\,kpc, six of nine trials distinguish layers separated by 1.5\,kpc, but none places both peaks within 125\,pc of their true distances.

The recovered layer width differs from the distance uncertainty of a single star. For the inversion training stars, the median half-width of the 16th--84th percentile interval of the distance posterior (Eq.~\eqref{eq:dist}) increases from 2.7\,pc near 0.2\,kpc to 154\,pc near 1\,kpc and 1.29\,kpc near 5\,kpc. The spread among stars is large, with 16th and 84th percentiles of 27 and 968\,pc near 1\,kpc. Stars with precise distances on either side of a reddening jump can therefore help to localize a layer even when many other stars have broad posteriors.

Radial broadening can account for part of the apparent elongation of clouds along the line of sight in the face-on view (Fig.~\ref{fig:ortho_proj}), and a dust lane that appears continuous may contain distinct clouds blended in distance. Because the filament and layer tests probe different geometries, the ratio of their recovered widths cannot be used to correct the aspect ratios of individual clouds. The simulations also retain the full observed stellar sample after extinction is added. Where dense clouds obscure background stars, the actual ability to separate layers may be lower.

\subsection{External comparisons of the 3D dust map}
\label{sec:compare}
\label{sec:gain}

\subsubsection{Cumulative reddening along stellar sightlines}
\label{sec:sun26catalogs}

To assess the accuracy of our map relative to previous work, we compare the cumulative reddening predicted by five 3D dust maps with the spectroscopic star-pair reddenings of \citet{Sun2026}. These five maps are our map, the Bayestar19 map of \citet{Green2019}, and the maps of \citet{Guo2021}, \citet{Edenhofer2024}, and \citet{Wang2025}. We use the matched stars from Sect.~\ref{sec:outside} within 5\,kpc and evaluate each map at the inverse-parallax distance of each star. The comparison is made both for all stars within the valid domain of each map and for the $2\,804\,072$ stars common to all five maps, which probe identical sightlines and distances within 1.25\,kpc.

For each map, we interpolate the published reddening profile to the stellar distance and apply the recommended quality and distance limits. The values of Bayestar19 \citep{Green2019} are multiplied by 0.884 to convert them to $E(B-V)$. For \citet{Guo2021}, we use their all-sky map product\footnote{\url{https://github.com/helongguo/dustmaps_guo2021}}. For \citet{Edenhofer2024}, we add the integrated foreground to the mean differential profile and use only stars between 68.62 and 1248.10\,pc.

Because the maps adopt different reddening scales, we place them on the scale of \citet{Sun2026} before comparing their scatter. For each map, we fit a linear relation between the median map prediction and the median star-pair reddening in bins of the latter. Equal weights for all bins prevent the numerous low-reddening stars from dominating the slope $\beta$. With $\beta$ fixed, we choose the zero point $\alpha$ such that the median residual over all valid matches is zero. We then subtract $\alpha$ from each map prediction, divide by $\beta$, and define the residual as the converted value minus the star-pair reddening. The same coefficients are used for the common sample.

Table~\ref{tab:sun26compare} lists the transformation parameters, sample sizes, and residual statistics for the five maps, both for all valid matches and for the common sample. Our map has the smallest scatter in both samples. The NMAD of the residuals is 26.1\,mmag for all valid matches, compared with 28.7--40.1\,mmag for the other maps. For the common sample, it is 24.0\,mmag, compared with 26.4--39.6\,mmag, and our median residual is $+1.4$\,mmag. These values include the errors in the star-pair reddenings and therefore do not represent the intrinsic uncertainties of the maps.

Since 99.0\% of the stars in the common sample contributed to our density reconstruction, we repeat the comparison with stars excluded from it. We refit the transformations using only our inversion training stars and evaluate them on 7191 stars in the common sample that belong to our final test sample (Sect.~\ref{sec:errors}) and have no reference value from \citet{Wang2025}. The NMAD is 26.8\,mmag for our map, compared with 29.7\,mmag for \citet{Wang2025} and 33.7\,mmag for \citet{Edenhofer2024}. The lower scatter of our map is thus also found for stars not used in its construction, although these stars may have contributed to the other maps.

For the spatial comparisons in Figs.~\ref{fig:clouds} and \ref{fig:disk1}, we use the fitted relations to convert the map of \citet{Edenhofer2024} to our reddening scale. For reddening increments and densities, the zero-point offsets drop out and the conversion reduces to a factor of $\sim 1.1057$.

\subsubsection{Comparison of the face-on dust distribution in the disk}
\label{sec:disk}

To test whether the spatial structures recovered by different maps are consistent, we next compare our 3D dust map with existing results in the face-on view of the Galactic disk. Figures~\ref{fig:disk5} and \ref{fig:disk1} show the differential reddening $\rho$ averaged over height within 5\,kpc and 1\,kpc of the Sun, respectively. The former focuses on the large-scale distribution in the disk and the latter on fine structures near the Sun. We mainly compare the positions and morphologies of the structures.

For our map and the 3D maps of \citet{Wang2025}, \citet{Edenhofer2024}, and \citet{Dharmawardena2024}, we take the midpoints of 20 equal subintervals within the height range and compute the mean only when at least half of them are valid. For our map, we use only density values at $\ns=1024$ at heliocentric distances of 0.05--5\,kpc that pass the background-star support test. We multiply the differential extinction of \citet{Edenhofer2024} by 1.1057 to match our reddening scale (Sect.~\ref{sec:sun26catalogs}). The monochromatic extinction $A_0$ of \citet{Dharmawardena2024} and the $K_{\rm s}$-band extinction $A_{K_{\rm s}}$ of \citet{Zhang2026} are approximately converted to $E(B-V)$ as $A_0/3.1$ and $A_{K_{\rm s}}/0.34$, respectively. For Bayestar19 \citep{Green2019} and Dark Energy Camera Plane Survey (DECaPS) \citep{Zucker2025}, we difference the cumulative reddening along distance, with central differences for the former and differences between adjacent points for the latter, and take volume-weighted averages within $|b|<10^\circ$ and $|Z|<100$\,pc. We adopt DECaPS in directions with $\ell\geq239^\circ$ or $\ell\leq6^\circ$ and Bayestar19 elsewhere. The five posterior samples of Bayestar19 are averaged and then multiplied by 0.884. The combined map has a planar grid size of 100\,pc, and grid points without samples inside the coverage of each map are filled with the nearest valid grid point. Both the LR and SR maps of \citet{Zhang2026} cover only $|Z|<25$\,pc.

As shown in Fig.~\ref{fig:disk5}, the large-scale structure of our map is broadly consistent with that of the published maps. The results of \citet{Wang2025} are reliable out to 3--5\,kpc in the high-extinction area at $|b|<5^\circ$. Within their valid range, the overall distributions of the two maps are similar. In the face-on view, some cloud complexes are more compact along the line of sight in our map, whereas radial elongation is more evident in the map of \citet{Wang2025}. The combined map of Bayestar19 and DECaPS \citep{Green2019,Zucker2025} is smoother and shows less detail. The abrupt density change toward $\ell\approx6^\circ$ in this map coincides with the survey boundary of DECaPS and may result from the combination of the two maps. Because the maps differ in spatial sampling and smoothing, the apparent widths of structures in the figure can hardly be used to compare their radial resolutions directly. The LR map of \citet{Zhang2026} shows a high-density region with $\rho\gtrsim1$\,mag\,kpc$^{-1}$ at $X\approx2$--3\,kpc and $Y\approx-2$ to 0.5\,kpc, and the combined map of Bayestar19 and DECaPS also has high densities in the fourth quadrant. By contrast, our map and that of \citet{Wang2025} have lower densities in the corresponding region, which decrease further to near the lower limit of the color scale at $X\gtrsim3.5$\,kpc. This difference may arise partly from the different depths of the surveys. \citet{Zhang2026} use red clump stars that can be detected out to about 7\,kpc, whereas the stellar samples of this work and \citet{Wang2025} may become incomplete at smaller distances toward high-extinction directions. The low densities beyond about 3\,kpc toward the inner disk in our map should therefore not be interpreted as a true lack of dust.

Within 1\,kpc, the main high-density structures in the four maps of Fig.~\ref{fig:disk1} correspond well to each other. The most prominent are the dust complex toward Vela at $(X,Y)\approx(-0.05,-0.85)$\,kpc and the structure toward Cygnus at $(0.1,0.8)$\,kpc, whose positions are nearly the same in all four maps. Toward $\ell\approx35^\circ$--$40^\circ$, our map shows a high-density band that extends from about 0.3 to 0.9\,kpc and corresponds to the Split \citep{Lallement2019}. The other three maps also show counterparts at similar positions. The high-density region near $(0.65,-0.5)$\,kpc, which corresponds to the Sagittarius--Carina Spur, is evident in our map and in those of \citet{Edenhofer2024} and \citet{Zhang2026} but weaker in that of \citet{Dharmawardena2024}. The low-density regions also show some agreement. Both our map and that of \citet{Edenhofer2024} show a prominent cavity near $(-0.35,-0.6)$\,kpc, toward $\ell\approx240^\circ$, and low densities at $\ell\approx0^\circ$--$20^\circ$ and distances of 0.5--0.9\,kpc. The map of \citet{Dharmawardena2024} also has relatively low densities in these two areas, but the boundary of the cavity is less clear than in the other two maps.

In summary, our map recovers the main dust clouds and cavities seen in existing high-resolution maps within 1\,kpc and extends the dust distribution with clumpy detail to about 5\,kpc.

\subsection{Relation of the dust distribution to young stars and superbubbles}
\label{sec:tracers}

Young stars form in dense molecular clouds, and their radiation, stellar winds, and supernova explosions in turn disperse the surrounding gas and dust. Figure~\ref{fig:tracers} compares our projected reddening with Gaia DR4 OB star candidates \citep{Gaia2026,Creevey2026}, young stellar objects (YSOs) from the Konkoly Optical YSO (KYSO) catalog \citep{Marton2023}, young star clusters \citep{HuntReffert2024}, and superbubbles \citep{Wang2026}. The contours of the first three tracers are set by the percentiles of their own surface densities. 

\subsubsection{Tracers of young stars}

On large scales, the three types of tracers occupy similar regions to the dust, but their density peaks do not always coincide. Toward the Perseus Arm, both the OB star candidates and the young star clusters form a prominent grouping between $(X,Y)\approx(-2,1.5)$ and $(-0.8,3.3)$\,kpc. The reddening inside this area is generally low, while the dense dust clump near $(-1.0,2.9)$\,kpc lies close to the edge of the overdensity. A similar offset appears toward the inner disk. The OB star candidates and young star clusters are clustered along a low-reddening band from $(0.5,0)$ to $(2.0,1.1)$\,kpc, and a high-reddening ridge from $(1.2,0.2)$ to $(2.0,0.8)$\,kpc lies on the side toward the Galactic center. Toward Carina, one density peak of the young star clusters lies in a low-reddening region near $(0.8,-1.8)$\,kpc surrounded by several dust clumps. These morphologies are consistent with a picture in which young stars disperse their parent clouds and leave dust shells around them.

The KYSO sample is more strongly clustered toward the Sun, and its highest density contours lie mainly within about 1.3\,kpc. Farther away, the YSOs coincide with part of the high-reddening ridge near $(1.25,0.15)$\,kpc and form secondary overdensities at $(-1.5,1.35)$\,kpc and toward Carina. YSOs are younger than most OB stars and clusters and are expected to be more closely associated with their parent clouds. However, KYSO is compiled from YSOs identified at optical wavelengths, so objects deeply embedded in dust are easily missed, and the observational depth is not uniform across the sky.

The offsets between the tracers and the dust are also affected by selection effects. The OB star candidates and the clusters both rely on optical observations and are more easily detected along sightlines with low extinction, which by itself enhances their correspondence with low-reddening regions. \citet{HuntReffert2024} point out that, within 1.8\,kpc, their cluster catalog is complete only for clusters more massive than 230\,$M_\odot$, so the cluster distribution at larger distances allows only qualitative comparisons. In addition, distance errors elongate both stellar and dust structures along the line of sight. For example, the narrow overdensity of OB star candidates near $(1.4,-4)$\,kpc extends almost radially and should not be taken directly as its true physical shape.

\subsubsection{Superbubbles}

\citet{Wang2026} identify 30 superbubbles within about 3\,kpc of the Sun that break out of the Galactic disk, as shown in Fig.~\ref{fig:tracers}d. Of these, 22 are open on one side of the disk, either to the north or to the south. We show these one-sided open superbubbles with solid blue ellipses, while the eight disk-penetrating superbubbles are drawn with dashed orange ellipses. The disk-penetrating superbubbles have cavities that extend through both sides of the disk, and most of them stand out as low-reddening holes in our projected map. Some one-sided open superbubbles also coincide with low-reddening cavities, but the correspondence is not one-to-one. A few compact superbubbles, including disk-penetrating ones whose interiors retain dust, show no clear cavity. Three cases are particularly clear, i.e.,  the north-open superbubble at $(-0.5,-0.75)$\,kpc, whose shell has already broken through the disk and which corresponds to the low-density region toward $\ell\approx240^\circ$ in Fig.~\ref{fig:disk1}; the disk-penetrating superbubble toward Carina at $(0.9,-2.1)$\,kpc; and the south-open superbubble at $(1.65,0.85)$\,kpc, which appears as an elongated low-reddening band. The latter two also host groupings of young star clusters, consistent with the interpretation that stellar feedback creates the cavities. \citet{Wang2026} further find that about 89\% of high-mass star-forming regions adjoin bubble shells, higher than about 62\% in random control samples.

We visually identified five additional superbubble candidates in low-reddening regions. These candidates are absent from the catalog of \citet{Wang2026}. Their centers are about 2.9--3.5\,kpc from the Sun, and their radii are about 0.35--0.65\,kpc. The candidates at $(-0.7,3.3)$ and $(-1.6,-3.1)$\,kpc both contain density peaks of OB star candidates, and the latter also coincides with a local peak of young star clusters. These two regions therefore deserve priority in future tests.

Overall, young stars and dust are correlated on large scales but are often offset from each other on scales of several hundred parsecs, and several low-reddening regions correspond to known superbubble candidates. These results support the view that stellar feedback contributes to shaping the dust distribution near the Sun.

\section{Conclusions}
\label{sec:conclusions}

We use the parallaxes of about 504 million Gaia DR4 stars and their XP reddenings, calibrated against LAMOST star-pair reddenings, to infer the 3D dust density and cumulative reddening within 12\,kpc of the Sun with a multiscale spatial model, and we analyze the dust structure within 5\,kpc. We also provide conditional uncertainties, background-star support windows, quality flags, and query tools. The maps show that dense clouds are arranged along kiloparsec-scale dust lanes with low-density cavities between them, and that a low-reddening region of about 150--250\,pc around the Sun corresponds to the Local Bubble. In the same fields of Taurus, Ophiuchus, and Orion~A, our map recovers main ridge positions consistent with those of \citet{Edenhofer2024} and retains richer internal filamentary structures. The final test sample of $3\,053\,829$ stars gives a median residual (star minus map) of $+0.94$\,mmag and a mean absolute error of 0.104\,mag. On the $2\,804\,072$ stars within 1.25\,kpc covered by all five maps, our map has a residual NMAD of 24.0\,mmag after transformation to the scale of \citet{Sun2026}. Young stars and dust are correlated on large scales but are often offset on scales of several hundred parsecs, and several low-reddening regions correspond to superbubble candidates.

This work places cloud ridges, cavities, and dust lanes from the solar neighborhood to several kiloparsecs in a single 3D map. It provides data products and query tools for Galactic extinction correction, studies of dust lanes and spiral structure, and tests of stellar feedback. The current results are still limited by background-star sampling, extinction-driven selection, and distance errors. Along sightlines with sufficient background stars at the $13.8'$ scale ($\ns=256$), the median support depth is 4.8\,kpc. At 5\,kpc, $47.1\%$ of the sky meets this sampling criterion. In the injection tests at distances of 0.5--5\,kpc, the median recovered radial FWHM of an isolated thin cloud layer ranges from $8\%$ to $14\%$ of its distance, reaching 680\,pc at 5\,kpc. The smallest tested separation at which we resolve two layers increases from 80\,pc at 0.2\,kpc to 400\,pc at 2\,kpc and reaches $30\%$ of the cloud distance at 3--5\,kpc.

Deeper near-infrared and spectroscopic observations with higher angular resolution are needed to add background stars in high-extinction directions and at larger distances. Combined with more precise distances, these observations could extend the effective depth of our map, particularly along heavily obscured sightlines toward the inner Galaxy.

\section*{Data availability}

The all-sky 3D dust density and cumulative reddening maps,
together with their conditional uncertainties and quality
flags, are available at the National Astronomical Data
Center (NADC) via
\url{https://nadc.china-vo.org/res/r101967/}.
The data release also includes Python scripts for querying
the maps at individual positions and for large samples
of stars.

\begin{acknowledgements}
We acknowledge support from National Key Basic R\&D Program of China 2024YFA1611601 and 2024YFA1611901, the National
Natural Science Foundation of China through the project
NSFC 12322304 and 12222301, the Yunnan Province Natural Science Foundation 202301AV070002, and the Yunnan Xingdian Talent Support Program. 
This work has made use of data from the European Space Agency (ESA) mission Gaia, processed by the Gaia Data Processing and Analysis Consortium (DPAC). Funding for the DPAC has been provided by national institutions, in particular the institutions participating in the Gaia Multilateral Agreement. 
Guoshoujing Telescope (the Large Sky Area Multi-Object Fiber Spectroscopic Telescope LAMOST) is a National Major Scientific Project built by the Chinese Academy of Sciences. Funding for the project has been provided by the National Development and Reform Commission. LAMOST is operated and managed by the National Astronomical Observatories, Chinese Academy of Sciences.
\end{acknowledgements}

\bibliographystyle{aa}
\bibliography{references}

@ARTICLE{Marshall2025,
       author = {{Marshall}, D.~J. and {Montillaud}, J. and {Cambr{\'e}sy}, L. and {Cornu}, D.},
        title = "{A new dust map of the Milky Way: I. Principal features}",
      journal = {\aap},
         year = 2025,
        month = dec,
       volume = {704},
          eid = {A118},
        pages = {A118},
          doi = {10.1051/0004-6361/202554622},
       adsurl = {https://scixplorer.org/abs/2025A&A...704A.118M}
}

@article{Alves2020,
 adsurl = {https://scixplorer.org/abs/2020Natur.578..237A},
 archiveprefix = {arXiv},
 author = {{Alves}, Jo{\~a}o and {Zucker}, Catherine and {Goodman}, Alyssa A. and {Speagle}, Joshua S. and {Meingast}, Stefan and {Robitaille}, Thomas and {Finkbeiner}, Douglas P. and {Schlafly}, Edward F. and {Green}, Gregory M.},
 doi = {10.1038/s41586-019-1874-z},
 eprint = {2001.08748},
 journal = {\nat},
 month = {February},
 number = {7794},
 pages = {237-239},
 primaryclass = {astro-ph.GA},
 title = {{A Galactic-scale gas wave in the solar neighbourhood}},
 volume = {578},
 year = {2020}
}

@article{An2024,
 adsurl = {https://scixplorer.org/abs/2024ApJS..272...20A},
 archiveprefix = {arXiv},
 author = {{An}, Deokkeun and {Beers}, Timothy C. and {Chiti}, Anirudh},
 doi = {10.3847/1538-4365/ad3641},
 eid = {20},
 eprint = {2404.14626},
 journal = {\apjs},
 month = {May},
 number = {1},
 pages = {20},
 primaryclass = {astro-ph.GA},
 title = {{A Blueprint for the Milky Way's Stellar Populations. V. 3D Local Dust Extinction}},
 volume = {272},
 year = {2024}
}

@article{Andrae2023,
 adsurl = {https://scixplorer.org/abs/2023A&A...674A..27A},
 archiveprefix = {arXiv},
 author = {{Andrae}, R. and {Fouesneau}, M. and {Sordo}, R. and {Bailer-Jones}, C.~A.~L. and {Dharmawardena}, T.~E. and {Rybizki}, J. and {De Angeli}, F. and {Lindstr{\o}m}, H.~E.~P. and {Marshall}, D.~J. and {Drimmel}, R. and {Korn}, A.~J. and {Soubiran}, C. and {Brouillet}, N. and {Casamiquela}, L. and {Rix}, H.-W. and {Abreu Aramburu}, A. and {{\'A}lvarez}, M.~A. and {Bakker}, J. and {Bellas-Velidis}, I. and {Bijaoui}, A. and {Brugaletta}, E. and {Burlacu}, A. and {Carballo}, R. and {Chaoul}, L. and {Chiavassa}, A. and {Contursi}, G. and {Cooper}, W.~J. and {Creevey}, O.~L. and {Dafonte}, C. and {Dapergolas}, A. and {de Laverny}, P. and {Delchambre}, L. and {Demouchy}, C. and {Edvardsson}, B. and {Fr{\'e}mat}, Y. and {Garabato}, D. and {Garc{\'\i}a-Lario}, P. and {Garc{\'\i}a-Torres}, M. and {Gavel}, A. and {Gomez}, A. and {Gonz{\'a}lez-Santamar{\'\i}a}, I. and {Hatzidimitriou}, D. and {Heiter}, U. and {Jean-Antoine Piccolo}, A. and {Kontizas}, M. and {Kordopatis}, G. and {Lanzafame}, A.~C. and {Lebreton}, Y. and {Licata}, E.~L. and {Livanou}, E. and {Lobel}, A. and {Lorca}, A. and {Magdaleno Romeo}, A. and {Manteiga}, M. and {Marocco}, F. and {Mary}, N. and {Nicolas}, C. and {Ordenovic}, C. and {Pailler}, F. and {Palicio}, P.~A. and {Pallas-Quintela}, L. and {Panem}, C. and {Pichon}, B. and {Poggio}, E. and {Recio-Blanco}, A. and {Riclet}, F. and {Robin}, C. and {Santove{\~n}a}, R. and {Sarro}, L.~M. and {Schultheis}, M.~S. and {Segol}, M. and {Silvelo}, A. and {Slezak}, I. and {Smart}, R.~L. and {S{\"u}veges}, M. and {Th{\'e}venin}, F. and {Torralba Elipe}, G. and {Ulla}, A. and {Utrilla}, E. and {Vallenari}, A. and {van Dillen}, E. and {Zhao}, H. and {Zorec}, J.},
 doi = {10.1051/0004-6361/202243462},
 eid = {A27},
 eprint = {2206.06138},
 journal = {\aap},
 month = {June},
 pages = {A27},
 primaryclass = {astro-ph.SR},
 title = {{Gaia Data Release 3. Analysis of the Gaia BP/RP spectra using the General Stellar Parameterizer from Photometry}},
 volume = {674},
 year = {2023}
}

@article{Astraatmadja2016,
 adsurl = {https://scixplorer.org/abs/2016ApJ...833..119A},
 archiveprefix = {arXiv},
 author = {{Astraatmadja}, Tri L. and {Bailer-Jones}, Coryn A.~L.},
 doi = {10.3847/1538-4357/833/1/119},
 eid = {119},
 eprint = {1609.07369},
 journal = {\apj},
 month = {December},
 number = {1},
 pages = {119},
 primaryclass = {astro-ph.GA},
 title = {{Estimating Distances from Parallaxes. III. Distances of Two Million Stars in the Gaia DR1 Catalogue}},
 volume = {833},
 year = {2016}
}

@article{Babusiaux2020,
 adsurl = {https://scixplorer.org/abs/2020A&A...641A..78B},
 archiveprefix = {arXiv},
 author = {{Babusiaux}, C. and {Fourtune-Ravard}, C. and {Hottier}, C. and {Arenou}, F. and {G{\'o}mez}, A.},
 doi = {10.1051/0004-6361/202037466},
 eid = {A78},
 eprint = {2007.04455},
 journal = {\aap},
 month = {September},
 pages = {A78},
 primaryclass = {astro-ph.GA},
 title = {{FEDReD. I. 3D extinction and stellar maps by Bayesian deconvolution}},
 volume = {641},
 year = {2020}
}

@article{BailerJones2015,
 adsurl = {https://scixplorer.org/abs/2015PASP..127..994B},
 archiveprefix = {arXiv},
 author = {{Bailer-Jones}, Coryn A.~L.},
 doi = {10.1086/683116},
 eprint = {1507.02105},
 journal = {\pasp},
 month = {October},
 number = {956},
 pages = {994},
 primaryclass = {astro-ph.IM},
 title = {{Estimating Distances from Parallaxes}},
 volume = {127},
 year = {2015}
}

@article{Barbillon2026,
 adsurl = {https://scixplorer.org/abs/2026A&A...714A.485B},
 archiveprefix = {arXiv},
 author = {{Barbillon}, M. and {Recio-Blanco}, A. and {de Laverny}, P. and {Palicio}, P.~A.},
 doi = {10.1051/0004-6361/202558118},
 eid = {A485},
 eprint = {2511.12156},
 journal = {\aap},
 month = {October},
 pages = {A485},
 primaryclass = {astro-ph.GA},
 title = {{3D extinction maps of the Milky Way disc from Gaia GSP-Spec parameters}},
 volume = {714},
 year = {2026}
}

@article{Bialy2021,
 adsurl = {https://scixplorer.org/abs/2021ApJ...919L...5B},
 archiveprefix = {arXiv},
 author = {{Bialy}, Shmuel and {Zucker}, Catherine and {Goodman}, Alyssa and {Foley}, Michael M. and {Alves}, Jo{\~a}o and {Semenov}, Vadim A. and {Benjamin}, Robert and {Leike}, Reimar and {En{\ss}lin}, Torsten},
 doi = {10.3847/2041-8213/ac1f95},
 eid = {L5},
 eprint = {2109.09763},
 journal = {\apjl},
 month = {September},
 number = {1},
 pages = {L5},
 primaryclass = {astro-ph.GA},
 title = {{The Per-Tau Shell: A Giant Star-forming Spherical Shell Revealed by 3D Dust Observations}},
 volume = {919},
 year = {2021}
}

@article{Bressan2012,
 adsurl = {https://scixplorer.org/abs/2012MNRAS.427..127B},
 archiveprefix = {arXiv},
 author = {{Bressan}, Alessandro and {Marigo}, Paola and {Girardi}, L{\'e}o. and {Salasnich}, Bernardo and {Dal Cero}, Claudia and {Rubele}, Stefano and {Nanni}, Ambra},
 doi = {10.1111/j.1365-2966.2012.21948.x},
 eprint = {1208.4498},
 journal = {\mnras},
 month = {November},
 number = {1},
 pages = {127-145},
 primaryclass = {astro-ph.SR},
 title = {{PARSEC: stellar tracks and isochrones with the PAdova and TRieste Stellar Evolution Code}},
 volume = {427},
 year = {2012}
}

@article{Buder2025,
 adsurl = {https://scixplorer.org/abs/2025PASA...42...51B},
 archiveprefix = {arXiv},
 author = {{Buder}, Sven and {Kos}, Janez and {Wang}, Xi Ella and {McKenzie}, Madeleine and {Howell}, Madeleine and {Martell}, Sarah and {Hayden}, Michael R. and {Zucker}, Daniel B. and {Nordlander}, Thomas and {Montet}, Benjamin and {Traven}, Gregor and {Bland-Hawthorn}, Joss and {de Silva}, Gayandhi M. and {Freeman}, Kenneth and {Lewis}, Geraint and {Lind}, Karin and {Sharma}, Sanjib and {Simpson}, Jeffrey D. and {Stello}, Dennis and {Zwitter}, Tomaz and {Amarsi}, Anish M. and {Armstrong}, Joseph J. and {Banks}, Kirsten and {Beavis}, Mark and {Beeson}, Kevin-Luke and {Chen}, Boquan and {Ciuc{\u{a}}}, Ioana and {da Costa}, Gary S. and {de Grijs}, Richard and {Martin}, Bailey and {Nataf}, David Moise and {Ness}, Melissa and {Rains}, Adam D. and {Scarr}, Tim and {Vogrin{\v{c}}i{\v{c}}}, Rok and {Wang}, Zixian Purmortal and {Wittenmyer}, Rob A. and {Xie}, Yi Anne and {The Galah Collaboration}},
 doi = {10.1017/pasa.2025.26},
 eid = {e051},
 eprint = {2409.19858},
 journal = {\pasa},
 month = {May},
 pages = {e051},
 primaryclass = {astro-ph.GA},
 title = {{The GALAH survey: Data release 4}},
 volume = {42},
 year = {2025}
}

@article{Chen2014,
 adsurl = {https://scixplorer.org/abs/2014MNRAS.443.1192C},
 archiveprefix = {arXiv},
 author = {{Chen}, B.-Q. and {Liu}, X.-W. and {Yuan}, H.-B. and {Zhang}, H.-H. and {Schultheis}, M. and {Jiang}, B.-W. and {Huang}, Y. and {Xiang}, M.-S. and {Zhao}, H.-B. and {Yao}, J.-S. and {Lu}, H.},
 doi = {10.1093/mnras/stu1192},
 eprint = {1406.3996},
 journal = {\mnras},
 month = {September},
 number = {2},
 pages = {1192-1210},
 primaryclass = {astro-ph.SR},
 title = {{A three-dimensional extinction map of the Galactic anticentre from multiband photometry}},
 volume = {443},
 year = {2014}
}

@article{Chen2019,
 adsurl = {https://scixplorer.org/abs/2019MNRAS.483.4277C},
 archiveprefix = {arXiv},
 author = {{Chen}, B.-Q. and {Huang}, Y. and {Yuan}, H.-B. and {Wang}, C. and {Fan}, D.-W. and {Xiang}, M.-S. and {Zhang}, H.-W. and {Tian}, Z.-J. and {Liu}, X.-W.},
 doi = {10.1093/mnras/sty3341},
 eprint = {1807.02241},
 journal = {\mnras},
 month = {March},
 number = {4},
 pages = {4277-4289},
 primaryclass = {astro-ph.GA},
 title = {{Three-dimensional interstellar dust reddening maps of the Galactic plane}},
 volume = {483},
 year = {2019}
}

@article{Chen2020,
 adsurl = {https://scixplorer.org/abs/2020MNRAS.493..351C},
 archiveprefix = {arXiv},
 author = {{Chen}, B.-Q. and {Li}, G.-X. and {Yuan}, H.-B. and {Huang}, Y. and {Tian}, Z.-J. and {Wang}, H.-F. and {Zhang}, H.-W. and {Wang}, C. and {Liu}, X.-W.},
 doi = {10.1093/mnras/staa235},
 eprint = {2001.11682},
 journal = {\mnras},
 month = {March},
 number = {1},
 pages = {351-361},
 primaryclass = {astro-ph.GA},
 title = {{A large catalogue of molecular clouds with accurate distances within 4 kpc of the Galactic disc}},
 volume = {493},
 year = {2020}
}

@article{Chen2024,
 adsurl = {https://scixplorer.org/abs/2024MNRAS.528.7600C},
 archiveprefix = {arXiv},
 author = {{Chen}, Bing-Qiu and {Qin}, Fei and {Li}, Guang-Xing},
 doi = {10.1093/mnras/stae523},
 eprint = {2402.11270},
 journal = {\mnras},
 month = {March},
 number = {4},
 pages = {7600-7614},
 primaryclass = {astro-ph.GA},
 title = {{Constructing the three-dimensional extinction density maps using V-net}},
 volume = {528},
 year = {2024}
}

@article{Chen2025,
 adsurl = {https://scixplorer.org/abs/2025NatCo..1610558C},
 archiveprefix = {arXiv},
 author = {{Chen}, Bingqiu and {Li}, Guangxing and {Yuan}, Haibo and {Xiang}, Maosheng and {Zhou}, Jixuan and {Chen}, Pinjian and {Krause}, Martin and {Coombs}, Ashley},
 doi = {10.1038/s41467-025-65591-5},
 eid = {10558},
 eprint = {2512.21927},
 journal = {Nature Communications},
 month = {November},
 number = {1},
 pages = {10558},
 primaryclass = {astro-ph.GA},
 title = {{A large, long-lived, slowly-expanding superbubble across the Perseus arm}},
 volume = {16},
 year = {2025}
}

@article{Creevey2026,
 adsurl = {https://scixplorer.org/abs/2026arXiv261204802C},
 archiveprefix = {arXiv},
 author = {{Creevey}, O.~L. and {Andrae}, R. and {Baudeau}, N. and {Bellas-Velidis}, I. and {Delchambre}, L. and {Drimmel}, R. and {Fouesneau}, M. and {Fr{\'e}mat}, Y. and {Garabato}, D. and {Hatzidimitriou}, D. and {Heiter}, U. and {Jamal}, S. and {Lanzafame}, A.~C. and {Licata}, E. and {Ordenovic}, C. and {Oreshina-Slezak}, I. and {Pailler}, F. and {Palicio}, P.~A. and {Pallas-Quintela}, L. and {Recio-Blanco}, A. and {Robin}, C. and {Sarro}, L.~M. and {Sordo}, R. and {Zhao}, H. and {Abreu Aramburu}, A. and {{\'A}lvarez}, M.~A. and {Baig}, S. and {Bailer-Jones}, C.~A.~L. and {Bakker}, J. and {Barbier}, A. and {and-Hawthorn}, J. Bl and {Bratsolis}, E. and {Brouillet}, N. and {Carballo}, R. and {Casamiquela}, L. and {Chiavassa}, A. and {Cooper}, W.~J. and {Cristi-Cambiaso}, N. and {Dafonte}, C. and {de Laverny}, P. and {Denis}, E. and {Dharmawardena}, T.~E. and {Di Giacomo}, F. and {Dirk}, M. and {Garc{\'\i}a-Lario}, P. and {Gomez}, A. and {Kordopatis}, G. and {Korn}, A.~J. and {Lebreton}, Y. and {Livanou}, E. and {Lobel}, A. and {Lorca}, A. and {Manteiga}, M. and {Marcellino}, C.~P. and {Marshall}, D.~J. and {M{\'e}sz{\'a}ros}, Sz. and {Nardetto}, N. and {Navarrete}, C. and {P{\'e}rez-Couto}, X. and {Pichon}, B. and {Poggio}, E. and {Santove{\~n}a}, R. and {Schultheis}, M. and {Silvelo}, A. and {Smart}, R.~L. and {Soubiran}, C. and {Spitoni}, E. and {Tepper-Garc{\'\i}a}, T. and {Th{\'e}venin}, F. and {Torralba Elipe}, G. and {Trentin}, E. and {Ulla}, A. and {Utrilla}, E. and {Vallenari}, A. and {Zorec}, J.},
 doi = {10.48550/arXiv.2612.04802},
 eid = {arXiv:2612.04802},
 eprint = {2612.04802},
 journal = {arXiv e-prints},
 month = {December},
 pages = {arXiv:2612.04802},
 primaryclass = {astro-ph.GA},
 title = {{Gaia Data Release 4: The astrophysical parameters}},
 year = {2026}
}

@article{DeAngeli2026,
 adsurl = {https://scixplorer.org/abs/2026arXiv261218888D},
 archiveprefix = {arXiv},
 author = {{De Angeli}, F. and {Montegriffo}, P. and {Andrae}, R. and {Burgess}, P.~W. and {Riello}, M. and {Evans}, D.~W. and {Carrasco}, J.~M. and {Bellazzini}, M. and {Busso}, G. and {Delchambre}, L. and {Fouesneau}, M. and {Capilla-Guilarte}, D. and {Kostrzewa-Rutkowska}, Z. and {Ruz-Mieres}, D. and {Cacciari}, C. and {Davidson}, M. and {Harrison}, D.~L. and {Hodgkin}, S.~T. and {Osborne}, P.~J. and {Pancino}, E. and {Fremat}, Y. and {Hambly}, N.~C. and {Sarro}, L.~M. and {Sordo}, R. and {Ahmed}, S. and {Altavilla}, G. and {Barstow}, M.~A. and {Bailer-Jones}, C.~A.~L. and {Brown}, A.~G.~A. and {Castellani}, M. and {Cowell}, S. and {De Luise}, F. and {Diener}, C. and {Gilmore}, G. and {Giuffrida}, G. and {Holland}, G. and {van Leeuwen}, F. and {Lobel}, A. and {Marinoni}, S. and {Pagani}, C. and {Palaversa}, L. and {Piersimoni}, A.~M. and {Pulone}, L. and {Rainer}, M. and {Ripepi}, V. and {Rixon}, G.~T. and {Rowell}, N. and {Sanna}, N. and {Walton}, N.~A. and {Yoldas}, A.},
 doi = {10.48550/arXiv.2612.18888},
 eid = {arXiv:2612.18888},
 eprint = {2612.18888},
 journal = {arXiv e-prints},
 month = {December},
 pages = {arXiv:2612.18888},
 primaryclass = {astro-ph.IM},
 title = {{Gaia Data Release 4: BP/RP spectra calibration and catalogue}},
 year = {2026}
}

@article{Deforet2026,
 adsurl = {https://scixplorer.org/abs/2026A&A...710A.344D},
 author = {{D{\'e}for{\^e}t}, B. and {Montillaud}, J. and {Robin}, A.~C. and {Marshall}, D.~J.},
 doi = {10.1051/0004-6361/202558433},
 eid = {A344},
 journal = {\aap},
 month = {June},
 pages = {A344},
 title = {{A cross-match-free method for large-scale 3D extinction mapping with Gaia and 2MASS}},
 volume = {710},
 year = {2026}
}

@article{Dharmawardena2022,
 adsurl = {https://scixplorer.org/abs/2022A&A...658A.166D},
 archiveprefix = {arXiv},
 author = {{Dharmawardena}, T.~E. and {Bailer-Jones}, C.~A.~L. and {Fouesneau}, M. and {Foreman-Mackey}, D.},
 doi = {10.1051/0004-6361/202141298},
 eid = {A166},
 eprint = {2111.06672},
 journal = {\aap},
 month = {February},
 pages = {A166},
 primaryclass = {astro-ph.GA},
 title = {{Three-dimensional dust density structure of the Orion, Cygnus X, Taurus, and Perseus star-forming regions}},
 volume = {658},
 year = {2022}
}

@article{Dharmawardena2024,
 adsurl = {https://scixplorer.org/abs/2024MNRAS.532.3480D},
 archiveprefix = {arXiv},
 author = {{Dharmawardena}, T.~E. and {Bailer-Jones}, C.~A.~L. and {Fouesneau}, M. and {Foreman-Mackey}, D. and {Coronica}, P. and {Colnaghi}, T. and {M{\"u}ller}, T. and {Wilson}, A.~G.},
 doi = {10.1093/mnras/stae1474},
 eprint = {2406.06740},
 journal = {\mnras},
 month = {August},
 number = {3},
 pages = {3480-3498},
 primaryclass = {astro-ph.GA},
 title = {{All-sky three-dimensional dust density and extinction Maps of the Milky Way out to 2.8 kpc}},
 volume = {532},
 year = {2024}
}

@article{Draine2003,
 adsurl = {https://scixplorer.org/abs/2003ARA&A..41..241D},
 archiveprefix = {arXiv},
 author = {{Draine}, B.~T.},
 doi = {10.1146/annurev.astro.41.011802.094840},
 eprint = {astro-ph/0304489},
 journal = {\araa},
 month = {January},
 pages = {241-289},
 primaryclass = {astro-ph},
 title = {{Interstellar Dust Grains}},
 volume = {41},
 year = {2003}
}

@article{Edenhofer2024,
 adsurl = {https://scixplorer.org/abs/2024A&A...685A..82E},
 archiveprefix = {arXiv},
 author = {{Edenhofer}, Gordian and {Zucker}, Catherine and {Frank}, Philipp and {Saydjari}, Andrew K. and {Speagle}, Joshua S. and {Finkbeiner}, Douglas and {En{\ss}lin}, Torsten A.},
 doi = {10.1051/0004-6361/202347628},
 eid = {A82},
 eprint = {2308.01295},
 journal = {\aap},
 month = {May},
 pages = {A82},
 primaryclass = {astro-ph.GA},
 title = {{A parsec-scale Galactic 3D dust map out to 1.25 kpc from the Sun}},
 volume = {685},
 year = {2024}
}

@article{Gaia2018,
 adsurl = {https://scixplorer.org/abs/2018A&A...616A...1G},
 archiveprefix = {arXiv},
 author = {{Gaia Collaboration} and {Brown}, A.~G.~A. and {Vallenari}, A. and {Prusti}, T. and {de Bruijne}, J.~H.~J. and {Babusiaux}, C. and {Bailer-Jones}, C.~A.~L. and {Biermann}, M. and {Evans}, D.~W. and {Eyer}, L. and {Jansen}, F. and {Jordi}, C. and {Klioner}, S.~A. and {Lammers}, U. and {Lindegren}, L. and {Luri}, X. and {Mignard}, F. and {Panem}, C. and {Pourbaix}, D. and {Randich}, S. and {Sartoretti}, P. and {Siddiqui}, H.~I. and {Soubiran}, C. and {van Leeuwen}, F. and {Walton}, N.~A. and {Arenou}, F. and {Bastian}, U. and {Cropper}, M. and {Drimmel}, R. and {Katz}, D. and {Lattanzi}, M.~G. and {Bakker}, J. and {Cacciari}, C. and {Casta{\~n}eda}, J. and {Chaoul}, L. and {Cheek}, N. and {De Angeli}, F. and {Fabricius}, C. and {Guerra}, R. and {Holl}, B. and {Masana}, E. and {Messineo}, R. and {Mowlavi}, N. and {Nienartowicz}, K. and {Panuzzo}, P. and {Portell}, J. and {Riello}, M. and {Seabroke}, G.~M. and {Tanga}, P. and {Th{\'e}venin}, F. and {Gracia-Abril}, G. and {Comoretto}, G. and {Garcia-Reinaldos}, M. and {Teyssier}, D. and {Altmann}, M. and {Andrae}, R. and {Audard}, M. and {Bellas-Velidis}, I. and {Benson}, K. and {Berthier}, J. and {Blomme}, R. and {Burgess}, P. and {Busso}, G. and {Carry}, B. and {Cellino}, A. and {Clementini}, G. and {Clotet}, M. and {Creevey}, O. and {Davidson}, M. and {De Ridder}, J. and {Delchambre}, L. and {Dell'Oro}, A. and {Ducourant}, C. and {Fern{\'a}ndez-Hern{\'a}ndez}, J. and {Fouesneau}, M. and {Fr{\'e}mat}, Y. and {Galluccio}, L. and {Garc{\'\i}a-Torres}, M. and {Gonz{\'a}lez-N{\'u}{\~n}ez}, J. and {Gonz{\'a}lez-Vidal}, J.~J. and {Gosset}, E. and {Guy}, L.~P. and {Halbwachs}, J.-L. and {Hambly}, N.~C. and {Harrison}, D.~L. and {Hern{\'a}ndez}, J. and {Hestroffer}, D. and {Hodgkin}, S.~T. and {Hutton}, A. and {Jasniewicz}, G. and {Jean-Antoine-Piccolo}, A. and {Jordan}, S. and {Korn}, A.~J. and {Krone-Martins}, A. and {Lanzafame}, A.~C. and {Lebzelter}, T. and {L{\"o}ffler}, W. and {Manteiga}, M. and {Marrese}, P.~M. and {Mart{\'\i}n-Fleitas}, J.~M. and {Moitinho}, A. and {Mora}, A. and {Muinonen}, K. and {Osinde}, J. and {Pancino}, E. and {Pauwels}, T. and {Petit}, J.-M. and {Recio-Blanco}, A. and {Richards}, P.~J. and {Rimoldini}, L. and {Robin}, A.~C. and {Sarro}, L.~M. and {Siopis}, C. and {Smith}, M. and {Sozzetti}, A. and {S{\"u}veges}, M. and {Torra}, J. and {van Reeven}, W. and {Abbas}, U. and {Abreu Aramburu}, A. and {Accart}, S. and {Aerts}, C. and {Altavilla}, G. and {{\'A}lvarez}, M.~A. and {Alvarez}, R. and {Alves}, J. and {Anderson}, R.~I. and {Andrei}, A.~H. and {Anglada Varela}, E. and {Antiche}, E. and {Antoja}, T. and {Arcay}, B. and {Astraatmadja}, T.~L. and {Bach}, N. and {Baker}, S.~G. and {Balaguer-N{\'u}{\~n}ez}, L. and {Balm}, P. and {Barache}, C. and {Barata}, C. and {Barbato}, D. and {Barblan}, F. and {Barklem}, P.~S. and {Barrado}, D. and {Barros}, M. and {Barstow}, M.~A. and {Bartholom{\'e} Mu{\~n}oz}, S. and {Bassilana}, J.-L. and {Becciani}, U. and {Bellazzini}, M. and {Berihuete}, A. and {Bertone}, S. and {Bianchi}, L. and {Bienaym{\'e}}, O. and {Blanco-Cuaresma}, S. and {Boch}, T. and {Boeche}, C. and {Bombrun}, A. and {Borrachero}, R. and {Bossini}, D. and {Bouquillon}, S. and {Bourda}, G. and {Bragaglia}, A. and {Bramante}, L. and {Breddels}, M.~A. and {Bressan}, A. and {Brouillet}, N. and {Br{\"u}semeister}, T. and {Brugaletta}, E. and {Bucciarelli}, B. and {Burlacu}, A. and {Busonero}, D. and {Butkevich}, A.~G. and {Buzzi}, R. and {Caffau}, E. and {Cancelliere}, R. and {Cannizzaro}, G. and {Cantat-Gaudin}, T. and {Carballo}, R. and {Carlucci}, T. and {Carrasco}, J.~M. and {Casamiquela}, L. and {Castellani}, M. and {Castro-Ginard}, A. and {Charlot}, P. and {Chemin}, L. and {Chiavassa}, A. and {Cocozza}, G. and {Costigan}, G. and {Cowell}, S. and {Crifo}, F. and {Crosta}, M. and {Crowley}, C. and {Cuypers}, J. and {Dafonte}, C. and {Damerdji}, Y. and {Dapergolas}, A. and {David}, P. and {David}, M. and {de Laverny}, P. and {De Luise}, F.},
 doi = {10.1051/0004-6361/201833051},
 eid = {A1},
 eprint = {1804.09365},
 journal = {\aap},
 month = {August},
 pages = {A1},
 primaryclass = {astro-ph.GA},
 title = {{Gaia Data Release 2. Summary of the contents and survey properties}},
 volume = {616},
 year = {2018}
}

@article{Gaia2021,
 adsurl = {https://scixplorer.org/abs/2021A&A...649A...1G},
 archiveprefix = {arXiv},
 author = {{Gaia Collaboration} and {Brown}, A.~G.~A. and {Vallenari}, A. and {Prusti}, T. and {de Bruijne}, J.~H.~J. and {Babusiaux}, C. and {Biermann}, M. and {Creevey}, O.~L. and {Evans}, D.~W. and {Eyer}, L. and {Hutton}, A. and {Jansen}, F. and {Jordi}, C. and {Klioner}, S.~A. and {Lammers}, U. and {Lindegren}, L. and {Luri}, X. and {Mignard}, F. and {Panem}, C. and {Pourbaix}, D. and {Randich}, S. and {Sartoretti}, P. and {Soubiran}, C. and {Walton}, N.~A. and {Arenou}, F. and {Bailer-Jones}, C.~A.~L. and {Bastian}, U. and {Cropper}, M. and {Drimmel}, R. and {Katz}, D. and {Lattanzi}, M.~G. and {van Leeuwen}, F. and {Bakker}, J. and {Cacciari}, C. and {Casta{\~n}eda}, J. and {De Angeli}, F. and {Ducourant}, C. and {Fabricius}, C. and {Fouesneau}, M. and {Fr{\'e}mat}, Y. and {Guerra}, R. and {Guerrier}, A. and {Guiraud}, J. and {Jean-Antoine Piccolo}, A. and {Masana}, E. and {Messineo}, R. and {Mowlavi}, N. and {Nicolas}, C. and {Nienartowicz}, K. and {Pailler}, F. and {Panuzzo}, P. and {Riclet}, F. and {Roux}, W. and {Seabroke}, G.~M. and {Sordo}, R. and {Tanga}, P. and {Th{\'e}venin}, F. and {Gracia-Abril}, G. and {Portell}, J. and {Teyssier}, D. and {Altmann}, M. and {Andrae}, R. and {Bellas-Velidis}, I. and {Benson}, K. and {Berthier}, J. and {Blomme}, R. and {Brugaletta}, E. and {Burgess}, P.~W. and {Busso}, G. and {Carry}, B. and {Cellino}, A. and {Cheek}, N. and {Clementini}, G. and {Damerdji}, Y. and {Davidson}, M. and {Delchambre}, L. and {Dell'Oro}, A. and {Fern{\'a}ndez-Hern{\'a}ndez}, J. and {Galluccio}, L. and {Garc{\'\i}a-Lario}, P. and {Garcia-Reinaldos}, M. and {Gonz{\'a}lez-N{\'u}{\~n}ez}, J. and {Gosset}, E. and {Haigron}, R. and {Halbwachs}, J.-L. and {Hambly}, N.~C. and {Harrison}, D.~L. and {Hatzidimitriou}, D. and {Heiter}, U. and {Hern{\'a}ndez}, J. and {Hestroffer}, D. and {Hodgkin}, S.~T. and {Holl}, B. and {Jan{\ss}en}, K. and {Jevardat de Fombelle}, G. and {Jordan}, S. and {Krone-Martins}, A. and {Lanzafame}, A.~C. and {L{\"o}ffler}, W. and {Lorca}, A. and {Manteiga}, M. and {Marchal}, O. and {Marrese}, P.~M. and {Moitinho}, A. and {Mora}, A. and {Muinonen}, K. and {Osborne}, P. and {Pancino}, E. and {Pauwels}, T. and {Petit}, J.-M. and {Recio-Blanco}, A. and {Richards}, P.~J. and {Riello}, M. and {Rimoldini}, L. and {Robin}, A.~C. and {Roegiers}, T. and {Rybizki}, J. and {Sarro}, L.~M. and {Siopis}, C. and {Smith}, M. and {Sozzetti}, A. and {Ulla}, A. and {Utrilla}, E. and {van Leeuwen}, M. and {van Reeven}, W. and {Abbas}, U. and {Abreu Aramburu}, A. and {Accart}, S. and {Aerts}, C. and {Aguado}, J.~J. and {Ajaj}, M. and {Altavilla}, G. and {{\'A}lvarez}, M.~A. and {{\'A}lvarez Cid-Fuentes}, J. and {Alves}, J. and {Anderson}, R.~I. and {Anglada Varela}, E. and {Antoja}, T. and {Audard}, M. and {Baines}, D. and {Baker}, S.~G. and {Balaguer-N{\'u}{\~n}ez}, L. and {Balbinot}, E. and {Balog}, Z. and {Barache}, C. and {Barbato}, D. and {Barros}, M. and {Barstow}, M.~A. and {Bartolom{\'e}}, S. and {Bassilana}, J.-L. and {Bauchet}, N. and {Baudesson-Stella}, A. and {Becciani}, U. and {Bellazzini}, M. and {Bernet}, M. and {Bertone}, S. and {Bianchi}, L. and {Blanco-Cuaresma}, S. and {Boch}, T. and {Bombrun}, A. and {Bossini}, D. and {Bouquillon}, S. and {Bragaglia}, A. and {Bramante}, L. and {Breedt}, E. and {Bressan}, A. and {Brouillet}, N. and {Bucciarelli}, B. and {Burlacu}, A. and {Busonero}, D. and {Butkevich}, A.~G. and {Buzzi}, R. and {Caffau}, E. and {Cancelliere}, R. and {C{\'a}novas}, H. and {Cantat-Gaudin}, T. and {Carballo}, R. and {Carlucci}, T. and {Carnerero}, M.~I. and {Carrasco}, J.~M. and {Casamiquela}, L. and {Castellani}, M. and {Castro-Ginard}, A. and {Castro Sampol}, P. and {Chaoul}, L. and {Charlot}, P. and {Chemin}, L. and {Chiavassa}, A. and {Cioni}, M.-R.~L. and {Comoretto}, G. and {Cooper}, W.~J. and {Cornez}, T. and {Cowell}, S. and {Crifo}, F. and {Crosta}, M. and {Crowley}, C. and {Dafonte}, C. and {Dapergolas}, A. and {David}, M. and {David}, P.},
 doi = {10.1051/0004-6361/202039657},
 eid = {A1},
 eprint = {2012.01533},
 journal = {\aap},
 month = {May},
 pages = {A1},
 primaryclass = {astro-ph.GA},
 title = {{Gaia Early Data Release 3. Summary of the contents and survey properties}},
 volume = {649},
 year = {2021}
}

@article{Gaia2026,
 adsurl = {https://scixplorer.org/abs/2026arXiv261206191G},
 archiveprefix = {arXiv},
 author = {{Gaia Collaboration} and {Brown}, A.~G.~A. and {Vallenari}, A. and {Sahlmann}, J. and {de Bruijne}, J.~H.~J. and {Prusti}, T. and {Arenou}, F. and {Babusiaux}, C. and {Bakker}, J. and {Barbier}, A. and {Biermann}, M. and {Creevey}, O.~L. and {Ducourant}, C. and {Evans}, D.~W. and {Eyer}, L. and {Jordi}, C. and {Klioner}, S.~A. and {Lammers}, U. and {Lindegren}, L. and {Luri}, X. and {Mignard}, F. and {Randich}, S. and {Sartoretti}, P. and {Smiljanic}, R. and {Tanga}, P. and {Teyssier}, D. and {Walton}, N.~A. and {Aerts}, C. and {Bailer-Jones}, C.~A.~L. and {Bastian}, U. and {Cropper}, M. and {Drimmel}, R. and {Hutton}, A. and {Jansen}, F. and {Katz}, D. and {Lattanzi}, M.~G. and {Nicolas}, C. and {Soubiran}, C. and {Th{\'e}venin}, F. and {van Leeuwen}, F. and {Andrae}, R. and {Audard}, M. and {Blomme}, R. and {Casta{\~n}eda}, J. and {De Angeli}, F. and {Fabricius}, C. and {Fouesneau}, M. and {Fr{\'e}mat}, Y. and {Galluccio}, L. and {Guerrier}, A. and {Heiter}, U. and {Masana}, E. and {Messineo}, R. and {Nienartowicz}, K. and {Pailler}, F. and {Panuzzo}, P. and {Roux}, W. and {Seabroke}, G.~M. and {Sordo}, R. and {Gracia-Abril}, G. and {Mora}, A. and {Portell}, J. and {Altmann}, M. and {Benson}, K. and {Berthier}, J. and {Burgess}, P.~W. and {Busonero}, D. and {Busso}, G. and {Cacciari}, C. and {C{\'a}novas}, H. and {Carrasco}, J.~M. and {Carry}, B. and {Cellino}, A. and {Cheek}, N. and {Clementini}, G. and {Damerdji}, Y. and {Davidson}, M. and {de Teodoro}, P. and {Delchambre}, L. and {Dell'Oro}, A. and {Fraile Garcia}, E. and {Garabato}, D. and {Garc{\'\i}a-Lario}, P. and {Garralda Torres}, N. and {Gavras}, P. and {Haigron}, R. and {Hambly}, N.~C. and {Harrison}, D.~L. and {Hatzidimitriou}, D. and {Hern{\'a}ndez}, J. and {Hestroffer}, D. and {Hodgkin}, S.~T. and {Holl}, B. and {Jamal}, S. and {Jevardat de Fombelle}, G. and {Jordan}, S. and {Krone-Martins}, A. and {Lanzafame}, A.~C. and {Lobel}, A. and {L{\"o}ffler}, W. and {Lorca}, A. and {Marchal}, O. and {Marrese}, P.~M. and {Moitinho}, A. and {Montegriffo}, P. and {Muinonen}, K. and {Nu{\~n}ez Campos}, M. and {Oreshina-Slezak}, I. and {Osborne}, P. and {Pancino}, E. and {Pauwels}, T. and {Recio-Blanco}, A. and {Riello}, M. and {Robin}, A.~C. and {Roegiers}, T. and {Sarro}, L.~M. and {Siopis}, C. and {Smith}, M. and {Sozzetti}, A. and {Utrilla}, E. and {Weingrill}, K. and {Zhao}, H. and {Abbas}, U. and {{\'A}brah{\'a}m}, P. and {Abreu Aramburu}, A. and {Ahmed}, S. and {Akhmetov}, V.~S. and {Alessi}, B. and {Almeida}, D. and {Altavilla}, G. and {{\'A}lvarez}, M.~A. and {Anders}, F. and {Anderson}, R.~I. and {Anglada Varela}, E. and {Antoja}, T. and {Baig}, S. and {Baines}, D. and {Bakaev}, N. and {Baker}, S.~G. and {Balaguer-N{\'u}{\~n}ez}, L. and {Balog}, Z. and {Barache}, C. and {Barbieri}, A. and {Barstow}, M.~A. and {Bartolom{\'e}}, S. and {Bashi}, D. and {Bassilana}, J.-L. and {Baudeau}, N. and {Becciani}, U. and {Bellas-Velidis}, I. and {Bellazzini}, M. and {Beordo}, W. and {Bernet}, M. and {Bertolotto}, C. and {Bertone}, S. and {Bianchi}, L. and {Binnenfeld}, A. and {Bland-Hawthorn}, J. and {Boch}, T. and {Boeche}, C. and {Boix Duran}, F. and {Bombrun}, A. and {Bossini}, D. and {Bouquillon}, S. and {Bragaglia}, A. and {Braine}, J. and {Bramante}, L. and {Breedt}, E. and {Brouillet}, N. and {Bucciarelli}, B. and {Butkevich}, A.~G. and {Buzzi}, R. and {Caballero}, I. and {Cabezas}, D. and {Caffau}, E. and {Cancelliere}, R. and {Cantat-Gaudin}, T. and {Cantero Mitjans}, C. and {Capilla Guilarte}, D. and {Carballo}, R. and {Carlucci}, T. and {Carnerero}, M.~I. and {Casamiquela}, L. and {Casey}, A.~R. and {Cassam-Chena{\"\i}}, G. and {Castellani}, M. and {Castro-Ginard}, A. and {Cesare}, V. and {Chamarthi}, S. and {Charlot}, P. and {Chaudet}, C. and {Chemin}, L. and {Chiavassa}, A. and {Chornay}, N. and {Chosson}, D. and {Chritin}, M. and {Cooper}, W.~J. and {Cornez}, T. and {Couanon}, A. and {Cowell}, S.},
 doi = {10.48550/arXiv.2612.06191},
 eid = {arXiv:2612.06191},
 eprint = {2612.06191},
 journal = {arXiv e-prints},
 month = {December},
 pages = {arXiv:2612.06191},
 primaryclass = {astro-ph.IM},
 title = {{Gaia Data Release 4. Content and Properties}},
 year = {2026}
}

@article{Galliano2018,
 adsurl = {https://scixplorer.org/abs/2018ARA&A..56..673G},
 archiveprefix = {arXiv},
 author = {{Galliano}, Fr{\'e}d{\'e}ric and {Galametz}, Maud and {Jones}, Anthony P.},
 doi = {10.1146/annurev-astro-081817-051900},
 eprint = {1711.07434},
 journal = {\araa},
 month = {September},
 pages = {673-713},
 primaryclass = {astro-ph.GA},
 title = {{The Interstellar Dust Properties of Nearby Galaxies}},
 volume = {56},
 year = {2018}
}

@article{Gontcharov2025,
 adsurl = {https://scixplorer.org/abs/2025RAA....25l5016G},
 archiveprefix = {arXiv},
 author = {{Gontcharov}, G.~A. and {Marchuk}, A.~A. and {Savchenko}, S.~S. and {Mosenkov}, A.~V. and {Il'in}, V.~B. and {Poliakov}, D.~M. and {Smirnov}, A.~A. and {Krayani}, H.},
 doi = {10.1088/1674-4527/ae12a6},
 eid = {125016},
 eprint = {2510.02600},
 journal = {Research in Astronomy and Astrophysics},
 month = {December},
 number = {12},
 pages = {125016},
 primaryclass = {astro-ph.GA},
 title = {{Foreground Extinction to Extended Celestial Objects. I. New Extinction Maps}},
 volume = {25},
 year = {2025}
}

@article{Gordon2023,
 adsurl = {https://scixplorer.org/abs/2023ApJ...950...86G},
 archiveprefix = {arXiv},
 author = {{Gordon}, Karl D. and {Clayton}, Geoffrey C. and {Decleir}, Marjorie and {Fitzpatrick}, E.~L. and {Massa}, Derck and {Misselt}, Karl A. and {Tollerud}, Erik J.},
 doi = {10.3847/1538-4357/accb59},
 eid = {86},
 eprint = {2304.01991},
 journal = {\apj},
 month = {June},
 number = {2},
 pages = {86},
 primaryclass = {astro-ph.GA},
 title = {{One Relation for All Wavelengths: The Far-ultraviolet to Mid-infrared Milky Way Spectroscopic R(V)-dependent Dust Extinction Relationship}},
 volume = {950},
 year = {2023}
}

@article{Gorski2005,
 adsurl = {https://scixplorer.org/abs/2005ApJ...622..759G},
 archiveprefix = {arXiv},
 author = {{G{\'o}rski}, K.~M. and {Hivon}, E. and {Banday}, A.~J. and {Wandelt}, B.~D. and {Hansen}, F.~K. and {Reinecke}, M. and {Bartelmann}, M.},
 doi = {10.1086/427976},
 eprint = {astro-ph/0409513},
 journal = {\apj},
 month = {April},
 number = {2},
 pages = {759-771},
 primaryclass = {astro-ph},
 title = {{HEALPix: A Framework for High-Resolution Discretization and Fast Analysis of Data Distributed on the Sphere}},
 volume = {622},
 year = {2005}
}

@article{Green2014,
 adsurl = {https://scixplorer.org/abs/2014ApJ...783..114G},
 archiveprefix = {arXiv},
 author = {{Green}, Gregory Maurice and {Schlafly}, Edward F. and {Finkbeiner}, Douglas P. and {Juri{\'c}}, Mario and {Rix}, Hans-Walter and {Burgett}, Will and {Chambers}, Kenneth C. and {Draper}, Peter W. and {Flewelling}, Heather and {Kudritzki}, Rolf Peter and {Magnier}, Eugene and {Martin}, Nicolas and {Metcalfe}, Nigel and {Tonry}, John and {Wainscoat}, Richard and {Waters}, Christopher},
 doi = {10.1088/0004-637X/783/2/114},
 eid = {114},
 eprint = {1401.1508},
 journal = {\apj},
 month = {March},
 number = {2},
 pages = {114},
 primaryclass = {astro-ph.GA},
 title = {{Measuring Distances and Reddenings for a Billion Stars: Toward a 3D Dust Map from Pan-STARRS 1}},
 volume = {783},
 year = {2014}
}

@article{Green2015,
 adsurl = {https://scixplorer.org/abs/2015ApJ...810...25G},
 archiveprefix = {arXiv},
 author = {{Green}, Gregory M. and {Schlafly}, Edward F. and {Finkbeiner}, Douglas P. and {Rix}, Hans-Walter and {Martin}, Nicolas and {Burgett}, William and {Draper}, Peter W. and {Flewelling}, Heather and {Hodapp}, Klaus and {Kaiser}, Nicholas and {Kudritzki}, Rolf Peter and {Magnier}, Eugene and {Metcalfe}, Nigel and {Price}, Paul and {Tonry}, John and {Wainscoat}, Richard},
 doi = {10.1088/0004-637X/810/1/25},
 eid = {25},
 eprint = {1507.01005},
 journal = {\apj},
 month = {September},
 number = {1},
 pages = {25},
 primaryclass = {astro-ph.GA},
 title = {{A Three-dimensional Map of Milky Way Dust}},
 volume = {810},
 year = {2015}
}

@article{Green2019,
 adsurl = {https://scixplorer.org/abs/2019ApJ...887...93G},
 archiveprefix = {arXiv},
 author = {{Green}, Gregory M. and {Schlafly}, Edward and {Zucker}, Catherine and {Speagle}, Joshua S. and {Finkbeiner}, Douglas},
 doi = {10.3847/1538-4357/ab5362},
 eid = {93},
 eprint = {1905.02734},
 journal = {\apj},
 month = {December},
 number = {1},
 pages = {93},
 primaryclass = {astro-ph.GA},
 title = {{A 3D Dust Map Based on Gaia, Pan-STARRS 1, and 2MASS}},
 volume = {887},
 year = {2019}
}

@article{GSED2026,
 adsurl = {https://scixplorer.org/abs/2026arXiv260631374Z},
 archiveprefix = {arXiv},
 author = {{Zhang}, Baisong and {Chen}, Bingqiu and {Fan}, Dongwei and {Yuan}, Haibo and {Cui}, Jian and {Chen}, Pinjian and {Guo}, Helong and {Zhang}, Lin and {Sun}, Baokun and {Zou}, Xingzhu and {Zhang}, Lunwei and {Cao}, Yanan and {Ding}, Longfei},
 doi = {10.48550/arXiv.2606.31374},
 eid = {arXiv:2606.31374},
 eprint = {2606.31374},
 journal = {arXiv e-prints},
 month = {June},
 pages = {arXiv:2606.31374},
 primaryclass = {astro-ph.GA},
 title = {{GSED: The Galactic Stellar Extinction Database}},
 year = {2026}
}

@article{Guo2021,
 adsurl = {https://scixplorer.org/abs/2021ApJ...906...47G},
 archiveprefix = {arXiv},
 author = {{Guo}, H.-L. and {Chen}, B.-Q. and {Yuan}, H.-B. and {Huang}, Y. and {Liu}, D.-Z. and {Yang}, Y. and {Li}, X.-Y. and {Sun}, W.-X. and {Liu}, X.-W.},
 doi = {10.3847/1538-4357/abc68a},
 eid = {47},
 eprint = {2010.14092},
 journal = {\apj},
 month = {January},
 number = {1},
 pages = {47},
 primaryclass = {astro-ph.GA},
 title = {{Three-dimensional Distribution of the Interstellar Dust in the Milky Way}},
 volume = {906},
 year = {2021}
}

@article{Guo2025,
 adsurl = {https://scixplorer.org/abs/2025MNRAS.543.1574G},
 archiveprefix = {arXiv},
 author = {{Guo}, H.-L. and {Chen}, B.-Q. and {Yuan}, H.-B. and {Liu}, X.-W.},
 doi = {10.1093/mnras/staf1585},
 eprint = {2509.14669},
 journal = {\mnras},
 month = {October},
 number = {2},
 pages = {1574-1583},
 primaryclass = {astro-ph.GA},
 title = {{Vertical structure of interstellar dust in the Milky Way}},
 volume = {543},
 year = {2025}
}

@article{Heiter2026,
 adsurl = {https://scixplorer.org/abs/2026arXiv261204247H},
 archiveprefix = {arXiv},
 author = {{Heiter}, U. and {Lobel}, A. and {Carballo}, R. and {Soubiran}, C. and {Kordopatis}, G. and {Brouillet}, N. and {Fouesneau}, M. and {Korn}, A.~J. and {Marcellino}, C.~P. and {Marshall}, D.~J. and {Vallenari}, A. and {Zorec}, J. and {Andrae}, R. and {Bellas-Velidis}, I. and {Creevey}, O.~L. and {Delchambre}, L. and {Drimmel1}, R. and {Fr{\'e}mat}, Y. and {Garabato}, D. and {Hatzidimitriou}, D. and {Jama}, S. and {Lanzafame}, A.~C. and {Lorca}, A. and {Navarrete}, C. and {Oreshina-Slezak}, I. and {Palicio}, P.~A. and {Pallas-Quintela}, L. and {Recio-Blanco}, A. and {Sarro}, L.~M. and {Zhao}, H. and {Abreu Aramburu}, A. and {{\'A}lvarez}, M.~A. and {Baig}, S. and {Bailer-Jones}, C.~A.~L. and {Bakker}, J. and {Barbier}, A. and {Baudeau}, N. and {Bland-Hawthorn}, J. and {Casamiquela}, L. and {Chiavassa}, A. and {Cooper}, W.~J. and {Cristi-Cambiaso}, N. and {Dafonte}, C. and {de Laverny}, P. and {Denis}, E. and {Di Giacomo}, F. and {Dirk}, M. and {Gomez}, A. and {Lebreton}, Y. and {Licata}, E. and {Manteiga}, M. and {M{\'e}sz{\'a}ros}, Sz. and {Nardetto}, N. and {Ordenovic}, C. and {Pailler}, F. and {P{\'e}rez-Couto}, X. and {Poggio}, E. and {Robin}, C. and {Schultheis}, M. and {Silvelo}, A. and {Smart}, R.~L. and {Sordo}, R. and {Spitoni}, E. and {Tepper-Garc{\'\i}a}, T. and {Th{\'e}venin}, F. and {Torralba Elipe}, G. and {Trentin}, E. and {Ulla}, A. and {Utrilla}, E.},
 doi = {10.48550/arXiv.2612.04247},
 eid = {arXiv:2612.04247},
 eprint = {2612.04247},
 journal = {arXiv e-prints},
 month = {December},
 pages = {arXiv:2612.04247},
 primaryclass = {astro-ph.SR},
 title = {{Gaia Data Release 4: Scientific validation of the astrophysical parameters}},
 year = {2026}
}

@article{Hernandez2026,
 adsurl = {https://scixplorer.org/abs/2026arXiv261203167H},
 archiveprefix = {arXiv},
 author = {{Hern{\'a}ndez}, J. and {Lindegren}, L. and {Klioner}, S. and {Bastian}, U. and {Bombrun}, A. and {Crowley}, C. and {Gerlach}, E. and {Ramos-Lerate}, M. and {Steidelm{\"u}ller}, H. and {Casta{\~n}eda}, J. and {Davidson}, M. and {Rowell}, N. and {de Torres}, A. and {Delgado}, A. and {Sahlmann}, J. and {Teyssier}, D. and {Hobbs}, D. and {Dolgakov}, I. and {Geyer}, R. and {Meichsner}, J. and {Torra}, F. and {Biermann}, M. and {Lammers}, U. and {Ortiz de Landaluce}, I. and {Gaillard}, N. and {Fabricius}, C. and {Portell}, J. and {Gracia-Abril}, G. and {Abbas}, U. and {Abreu Aramburu}, A. and {Akhmetov}, V.~S. and {Altmann}, M. and {Balaguer-N{\'u}{\~n}ez}, L. and {Balog}, Z. and {Barache}, C. and {Becciani}, U. and {Bernet}, M. and {Bertolotto}, C. and {Bertone}, S. and {Bianchi}, L. and {Bouquillon}, S. and {Brown}, A.~G.~A. and {Bucciarelli}, B. and {Busonero}, D. and {Butkevich}, A.~G. and {Buzzi}, R. and {Cabezas}, D. and {Cancelliere}, R. and {C{\'a}novas}, H. and {Carlucci}, T. and {Cesare}, V. and {Charlot}, P. and {Crosta}, M. and {Drimmel}, R. and {Esquej}, P. and {Fernandez Centeno}, A. and {Fern{\'a}ndez-Hern{\'a}ndez}, J. and {Fienga}, A. and {Filipello}, L. and {Fraile Garcia}, E. and {Gai}, M. and {Garralda Torres}, N. and {Guerra}, R. and {Guti{\'e}rrez-S{\'a}nchez}, R. and {Hambly}, N.~C. and {Hilger}, T. and {Hurtado Moreno}, J. and {Jordan}, S. and {Jorissen}, A. and {Lattanzi}, M.~G. and {Liao}, S. and {Licata}, E. and {Lister}, T.~A. and {L{\"o}ffler}, W. and {L{\'o}pez-Miralles}, J. and {Manche}, H. and {Marchant}, J.~M. and {Mar{\'\i}n Pina}, D. and {Mart{\'\i}n-Fleitas}, J.~M. and {Masip}, A. and {McMillan}, P.~J. and {Mignard}, F. and {Mints}, A. and {Molina}, D. and {Montero}, A. and {Mora}, A. and {Morbidelli}, R. and {Mudimadugula}, R. and {Nu{\~n}ez Campos}, M. and {Pagani}, C. and {Panuzzo}, P. and {del Peloso}, E.~F. and {Perina}, S. and {Poggio}, E. and {Prusti}, T. and {Re Fiorentin}, P. and {Riva}, A. and {Sagrist{\`a} Sell{\'e}s}, A. and {Sanchez Gimenez}, V. and {Sarasso}, M. and {Sciacca}, E. and {Serpell}, E. and {Smart}, R.~L. and {Souami}, D. and {Spagna}, A. and {Steele}, I.~A. and {Stuhlinger}, M. and {Taris}, F. and {Utrilla}, E. and {Vecchiato}, A. and {Villar}, E. and {Weingrill}, K.},
 doi = {10.48550/arXiv.2612.03167},
 eid = {arXiv:2612.03167},
 eprint = {2612.03167},
 journal = {arXiv e-prints},
 month = {December},
 pages = {arXiv:2612.03167},
 primaryclass = {astro-ph.GA},
 title = {{Gaia Data Release 4: The astrometric solution}},
 year = {2026}
}

@article{Heyer2015,
 adsurl = {https://scixplorer.org/abs/2015ARA&A..53..583H},
 author = {{Heyer}, Mark and {Dame}, T.~M.},
 doi = {10.1146/annurev-astro-082214-122324},
 journal = {\araa},
 month = {August},
 pages = {583-629},
 title = {{Molecular Clouds in the Milky Way}},
 volume = {53},
 year = {2015}
}

@article{Hottier2020,
 adsurl = {https://scixplorer.org/abs/2020A&A...641A..79H},
 archiveprefix = {arXiv},
 author = {{Hottier}, C. and {Babusiaux}, C. and {Arenou}, F.},
 doi = {10.1051/0004-6361/202037573},
 eid = {A79},
 eprint = {2007.03734},
 journal = {\aap},
 month = {September},
 pages = {A79},
 primaryclass = {astro-ph.GA},
 title = {{FEDReD. II. 3D extinction map with 2MASS and Gaia DR2 data}},
 volume = {641},
 year = {2020}
}

@article{Huber1964,
 author = {Huber, Peter J.},
 doi = {10.1214/aoms/1177703732},
 journal = {The Annals of Mathematical Statistics},
 pages = {73--101},
 title = {Robust Estimation of a Location Parameter},
 volume = {35},
 year = {1964}
}

@article{HuntReffert2024,
 adsurl = {https://scixplorer.org/abs/2024A&A...686A..42H},
 archiveprefix = {arXiv},
 author = {{Hunt}, Emily L. and {Reffert}, Sabine},
 doi = {10.1051/0004-6361/202348662},
 eid = {A42},
 eprint = {2403.05143},
 journal = {\aap},
 month = {June},
 pages = {A42},
 primaryclass = {astro-ph.GA},
 title = {{Improving the open cluster census. III. Using cluster masses, radii, and dynamics to create a cleaned open cluster catalogue}},
 volume = {686},
 year = {2024}
}

@article{Kingma2014,
 adsurl = {https://scixplorer.org/abs/2014arXiv1412.6980K},
 archiveprefix = {arXiv},
 author = {{Kingma}, Diederik P. and {Ba}, Jimmy},
 doi = {10.48550/arXiv.1412.6980},
 eid = {arXiv:1412.6980},
 eprint = {1412.6980},
 journal = {arXiv e-prints},
 month = {December},
 pages = {arXiv:1412.6980},
 primaryclass = {cs.LG},
 title = {{Adam: A Method for Stochastic Optimization}},
 year = {2014}
}

@article{Korn2026,
 adsurl = {https://scixplorer.org/abs/2026arXiv261239971K},
 archiveprefix = {arXiv},
 author = {{Korn}, A.~J. and {Sordo}, R. and {Andrae}, R. and {Blomme}, R. and {Brott}, I. and {Bouret}, J.-C. and {Chiavassa}, A. and {de Laverny}, P. and {Drimmel}, R. and {Edvardsson}, B. and {Fouesneau}, M. and {Fr{\'e}mat}, Y. and {Hamann}, W.-R. and {Hauschildt}, P. and {Homeier}, D. and {Josselin}, E. and {Kochukhov}, O. and {Lanzafame}, A. and {Lobel}, A. and {Palicio}, P.~A. and {Plez}, B. and {Sarro}, L. and {Th{\'e}venin}, F. and {Vallenari}, A. and {Zorec}, J. and {Bailer-Jones}, C.~A.~L. and {Creevey}, O. and {De Angeli}, F. and {Montegriffo}, P. and {Seabroke}, G. and {Smith}, M.},
 eid = {arXiv:2612.39971},
 eprint = {2612.39971},
 journal = {arXiv e-prints},
 month = {December},
 pages = {arXiv:2612.39971},
 primaryclass = {astro-ph.SR},
 title = {{Synthetic stellar libraries and simulations for astrophysical parametrization in the Gaia space mission}},
 year = {2026}
}

@article{Lallement2018,
 adsurl = {https://scixplorer.org/abs/2018A&A...616A.132L},
 archiveprefix = {arXiv},
 author = {{Lallement}, R. and {Capitanio}, L. and {Ruiz-Dern}, L. and {Danielski}, C. and {Babusiaux}, C. and {Vergely}, L. and {Elyajouri}, M. and {Arenou}, F. and {Leclerc}, N.},
 doi = {10.1051/0004-6361/201832832},
 eid = {A132},
 eprint = {1804.06060},
 journal = {\aap},
 month = {August},
 pages = {A132},
 primaryclass = {astro-ph.GA},
 title = {{Three-dimensional maps of interstellar dust in the Local Arm: using Gaia, 2MASS, and APOGEE-DR14}},
 volume = {616},
 year = {2018}
}

@article{Lallement2019,
 adsurl = {https://scixplorer.org/abs/2019A&A...625A.135L},
 archiveprefix = {arXiv},
 author = {{Lallement}, R. and {Babusiaux}, C. and {Vergely}, J.~L. and {Katz}, D. and {Arenou}, F. and {Valette}, B. and {Hottier}, C. and {Capitanio}, L.},
 doi = {10.1051/0004-6361/201834695},
 eid = {A135},
 eprint = {1902.04116},
 journal = {\aap},
 month = {May},
 pages = {A135},
 primaryclass = {astro-ph.GA},
 title = {{Gaia-2MASS 3D maps of Galactic interstellar dust within 3 kpc}},
 volume = {625},
 year = {2019}
}

@article{Lallement2022,
 adsurl = {https://scixplorer.org/abs/2022A&A...661A.147L},
 archiveprefix = {arXiv},
 author = {{Lallement}, R. and {Vergely}, J.~L. and {Babusiaux}, C. and {Cox}, N.~L.~J.},
 doi = {10.1051/0004-6361/202142846},
 eid = {A147},
 eprint = {2203.01627},
 journal = {\aap},
 month = {May},
 pages = {A147},
 primaryclass = {astro-ph.GA},
 title = {{Updated Gaia-2MASS 3D maps of Galactic interstellar dust}},
 volume = {661},
 year = {2022}
}

@article{Leike2019,
 adsurl = {https://scixplorer.org/abs/2019A&A...631A..32L},
 archiveprefix = {arXiv},
 author = {{Leike}, R.~H. and {En{\ss}lin}, T.~A.},
 doi = {10.1051/0004-6361/201935093},
 eid = {A32},
 eprint = {1901.05971},
 journal = {\aap},
 month = {November},
 pages = {A32},
 primaryclass = {astro-ph.GA},
 title = {{Charting nearby dust clouds using Gaia data only}},
 volume = {631},
 year = {2019}
}

@article{Leike2020,
 adsurl = {https://scixplorer.org/abs/2020A&A...639A.138L},
 archiveprefix = {arXiv},
 author = {{Leike}, R.~H. and {Glatzle}, M. and {En{\ss}lin}, T.~A.},
 doi = {10.1051/0004-6361/202038169},
 eid = {A138},
 eprint = {2004.06732},
 journal = {\aap},
 month = {July},
 pages = {A138},
 primaryclass = {astro-ph.GA},
 title = {{Resolving nearby dust clouds}},
 volume = {639},
 year = {2020}
}

@article{Leike2022,
 adsurl = {https://scixplorer.org/abs/2022arXiv220411715L},
 archiveprefix = {arXiv},
 author = {{Leike}, R.~H. and {Edenhofer}, G. and {Knollm{\"u}ller}, J. and {Alig}, C. and {Frank}, P. and {En{\ss}lin}, T.~A.},
 doi = {10.48550/arXiv.2204.11715},
 eid = {arXiv:2204.11715},
 eprint = {2204.11715},
 journal = {arXiv e-prints},
 month = {April},
 pages = {arXiv:2204.11715},
 primaryclass = {astro-ph.GA},
 title = {{The Galactic 3D large-scale dust distribution via Gaussian process regression on spherical coordinates}},
 year = {2022}
}

@article{LiChen2022,
 adsurl = {https://scixplorer.org/abs/2022MNRAS.517L.102L},
 archiveprefix = {arXiv},
 author = {{Li}, Guang-Xing and {Chen}, Bing-Qiu},
 doi = {10.1093/mnrasl/slac050},
 eprint = {2205.03218},
 journal = {\mnras},
 month = {November},
 number = {1},
 pages = {L102-L107},
 primaryclass = {astro-ph.GA},
 title = {{Discovery of a coherent, wave-like velocity pattern for the Radcliffe wave}},
 volume = {517},
 year = {2022}
}

@article{Lindegren2026,
 author = {Lindegren, L. and Torra, F. and Ramos-Lerate, M. and Hernández, J. and Hobbs, D. and Klioner, S. and Bastian, U. and Biermann, M. and Crowley, C. and de Torres, A. and Delgado, A. and Dolgov, I. and Gerlach, E. and Geyer, R. and Lammers, U. and Meichsner, J. and Ortiz de Landaluce, I. and Sahlmann, J. and Serpell, E. and Steidelmüller, H. and Teyssier, D.},
 doi = {10.1051/0004-6361/202661211},
 journal = {A\&A},
 title = {{Gaia} Data Release 4. A tentative recipe for the parallax bias versus magnitude, colour, and position},
 year = {2026}
}

@book{MacKay2003,
 address = {Cambridge},
 author = {MacKay, David J. C.},
 publisher = {Cambridge University Press},
 title = {Information Theory, Inference and Learning Algorithms},
 year = {2003}
}

@article{Marshall2006,
 adsurl = {https://scixplorer.org/abs/2006A&A...453..635M},
 archiveprefix = {arXiv},
 author = {{Marshall}, D.~J. and {Robin}, A.~C. and {Reyl{\'e}}, C. and {Schultheis}, M. and {Picaud}, S.},
 doi = {10.1051/0004-6361:20053842},
 eprint = {astro-ph/0604427},
 journal = {\aap},
 month = {July},
 number = {2},
 pages = {635-651},
 primaryclass = {astro-ph},
 title = {{Modelling the Galactic interstellar extinction distribution in three dimensions}},
 volume = {453},
 year = {2006}
}

@article{Martin2025,
 adsurl = {https://scixplorer.org/abs/2025RASTI...4...35M},
 archiveprefix = {arXiv},
 author = {{Martin}, William and {Mortlock}, Daniel},
 doi = {10.1093/rasti/rzaf035},
 eid = {rzaf035},
 eprint = {2411.02380},
 journal = {RAS Techniques and Instruments},
 month = {January},
 pages = {rzaf035},
 primaryclass = {astro-ph.IM},
 title = {{An approach to robust Bayesian regression in astronomy}},
 volume = {4},
 year = {2025}
}

@article{Marton2023,
 adsurl = {https://scixplorer.org/abs/2023A&A...674A..21M},
 archiveprefix = {arXiv},
 author = {{Marton}, G{\'a}bor and {{\'A}brah{\'a}m}, P{\'e}ter and {Rimoldini}, Lorenzo and {Audard}, Marc and {Kun}, M{\'a}ria and {Nagy}, Zs{\'o}fia and {K{\'o}sp{\'a}l}, {\'A}gnes and {Szabados}, L{\'a}szl{\'o} and {Holl}, Berry and {Gavras}, Panagiotis and {Mowlavi}, Nami and {Nienartowicz}, Krzysztof and {de Fombelle}, Gr{\'e}gory Jevardat and {Lecoeur-Ta{\"\i}bi}, Isabelle and {Karbevska}, Lea and {Lario}, Pedro Garcia and {Eyer}, Laurent},
 doi = {10.1051/0004-6361/202244101},
 eid = {A21},
 eprint = {2206.05796},
 journal = {\aap},
 month = {June},
 pages = {A21},
 primaryclass = {astro-ph.SR},
 title = {{Gaia Data Release 3. Validating the classification of variable young stellar object candidates}},
 volume = {674},
 year = {2023}
}

@article{Meszaros2025,
 adsurl = {https://scixplorer.org/abs/2025AJ....170...96M},
 archiveprefix = {arXiv},
 author = {{M{\'e}sz{\'a}ros}, Szabolcs and {Jofr{\'e}}, Paula and {Johnson}, Jennifer A. and {Bird}, Jonathan C. and {Bovy}, Jo and {Casey}, Andrew R. and {Chanam{\'e}}, Julio and {Cunha}, Katia and {De Lee}, Nathan and {Frinchaboy}, Peter and {Guiglion}, Guillaume and {Heged{\H{u}}s}, Viola and {Ji}, Alex P. and {Kollmeier}, Juna A. and {Ness}, Melissa K. and {Otto}, Jonah and {Pinsonneault}, Marc H. and {Roman-Lopes}, Alexandre and {Saydjari}, Andrew and {Sinha}, Amaya and {Song}, Ying-Yi and {Stringfellow}, Guy S. and {Stassun}, Keivan G. and {Tayar}, Jamie and {Tkachenko}, Andrew and {Valentini}, Marica and {Way}, Zachary and {Weingrill}, J{\"o}rg},
 doi = {10.3847/1538-3881/ade4b9},
 eid = {96},
 eprint = {2506.07845},
 journal = {\aj},
 month = {August},
 number = {2},
 pages = {96},
 primaryclass = {astro-ph.SR},
 title = {{SDSS-V Milky Way Mapper (MWM): ASPCAP Stellar Parameters and Abundances in SDSS-V Data Release 19}},
 volume = {170},
 year = {2025}
}

@article{ONeill2024,
 adsurl = {https://scixplorer.org/abs/2024ApJ...973..136O},
 archiveprefix = {arXiv},
 author = {{O'Neill}, Theo J. and {Zucker}, Catherine and {Goodman}, Alyssa A. and {Edenhofer}, Gordian},
 doi = {10.3847/1538-4357/ad61de},
 eid = {136},
 eprint = {2403.04961},
 journal = {\apj},
 month = {October},
 number = {2},
 pages = {136},
 primaryclass = {astro-ph.GA},
 title = {{The Local Bubble Is a Local Chimney: A New Model from 3D Dust Mapping}},
 volume = {973},
 year = {2024}
}

@article{Sun2026,
 adsurl = {https://scixplorer.org/abs/2026arXiv261127773S},
 archiveprefix = {arXiv},
 author = {Sun, Bao-Kun and Yan, Qiu-Ling and Guo, Qing and Yang, Jin-Hua and Chen, Yanhui and Yu, Zheng and Zhang, Baisong},
 doi = {10.1088/1674-4527/aec8bf},
 eprint = {2611.27773},
 journal = {Research in Astronomy and Astrophysics},
 month = {November},
 note = {accepted in RAA},
 pages = {arXiv:2611.27773},
 primaryclass = {astro-ph.GA},
 title = {{Precise Interstellar Extinction Estimates for Nearly Ten Million Stars Based on Multiple Spectroscopic Surveys}},
 year = {2026}
}

@article{Vergely2022,
 adsurl = {https://scixplorer.org/abs/2022A&A...664A.174V},
 archiveprefix = {arXiv},
 author = {{Vergely}, J.~L. and {Lallement}, R. and {Cox}, N.~L.~J.},
 doi = {10.1051/0004-6361/202243319},
 eid = {A174},
 eprint = {2205.09087},
 journal = {\aap},
 month = {August},
 pages = {A174},
 primaryclass = {astro-ph.GA},
 title = {{Three-dimensional extinction maps: Inverting inter-calibrated extinction catalogues}},
 volume = {664},
 year = {2022}
}

@article{Wang2025,
 adsurl = {https://scixplorer.org/abs/2025ApJS..280...15W},
 archiveprefix = {arXiv},
 author = {{Wang}, Tao and {Yuan}, Haibo and {Chen}, Bingqiu and {Xiang}, Maosheng and {Zhang}, Ruoyi and {Huang}, Bowen and {Gu}, Hongrui and {Wang}, Shuaicong and {Li}, Jiawei},
 doi = {10.3847/1538-4365/adea39},
 eid = {15},
 eprint = {2509.07640},
 journal = {\apjs},
 month = {September},
 number = {1},
 pages = {15},
 primaryclass = {astro-ph.GA},
 title = {{An All-sky 3D Dust Map Based on Gaia and LAMOST}},
 volume = {280},
 year = {2025}
}

@article{Wang2026,
 adsurl = {https://scixplorer.org/abs/2026Natur.660..362W},
 archiveprefix = {arXiv},
 author = {{Wang}, Tao and {Yuan}, Haibo and {Chen}, Bingqiu and {Huang}, Bowen and {Liu}, Jifeng and {Tsai}, Chao-Wei and {Wang}, Shuaicong and {Zhang}, Ruoyi and {Xiao}, Kai and {Gu}, Hongrui},
 doi = {10.1038/s41586-026-11364-z},
 eprint = {2612.23162},
 journal = {\nat},
 month = {December},
 number = {8144},
 pages = {362-367},
 primaryclass = {astro-ph.GA},
 title = {{Superbubble breakout shapes the Milky Way and the Radcliffe Wave}},
 volume = {660},
 year = {2026}
}

@article{WangClouds2025,
 adsurl = {https://scixplorer.org/abs/2025ApJS..280...16W},
 archiveprefix = {arXiv},
 author = {{Wang}, Tao and {Yuan}, Haibo and {Chen}, Bingqiu and {Li}, Guangxing and {Huang}, Bowen and {Guo}, Helong and {Zhang}, Ruoyi},
 doi = {10.3847/1538-4365/aded89},
 eid = {16},
 eprint = {2509.07670},
 journal = {\apjs},
 month = {September},
 number = {1},
 pages = {16},
 primaryclass = {astro-ph.GA},
 title = {{A Comprehensive All-sky Catalog of 3345 Molecular Clouds from Three-dimensional Dust Extinction}},
 volume = {280},
 year = {2025}
}

@article{Yuan2013,
 adsurl = {https://scixplorer.org/abs/2013MNRAS.430.2188Y},
 archiveprefix = {arXiv},
 author = {{Yuan}, H.~B. and {Liu}, X.~W. and {Xiang}, M.~S.},
 doi = {10.1093/mnras/stt039},
 eprint = {1301.1427},
 journal = {\mnras},
 month = {April},
 number = {3},
 pages = {2188-2199},
 primaryclass = {astro-ph.SR},
 title = {{Empirical extinction coefficients for the GALEX, SDSS, 2MASS and WISE passbands}},
 volume = {430},
 year = {2013}
}

@article{Zhang2023,
 adsurl = {https://scixplorer.org/abs/2023MNRAS.524.1855Z},
 archiveprefix = {arXiv},
 author = {{Zhang}, Xiangyu and {Green}, Gregory M. and {Rix}, Hans-Walter},
 doi = {10.1093/mnras/stad1941},
 eprint = {2303.03420},
 journal = {\mnras},
 month = {September},
 number = {2},
 pages = {1855-1884},
 primaryclass = {astro-ph.SR},
 title = {{Parameters of 220 million stars from Gaia BP/RP spectra}},
 volume = {524},
 year = {2023}
}

@article{Zhang2026,
 adsurl = {https://scixplorer.org/abs/2026AJ....172..177Z},
 archiveprefix = {arXiv},
 author = {{Zhang}, Lin and {Chen}, Bingqiu and {Qin}, Fei and {Li}, Guangxing and {Yuan}, Haibo and {Ren}, Yi},
 doi = {10.3847/1538-3881/ae8774},
 eid = {177},
 eprint = {2607.06016},
 journal = {\aj},
 month = {September},
 number = {3},
 pages = {177},
 primaryclass = {astro-ph.GA},
 title = {{A Face-on View of Interstellar Dust in the Galactic Plane}},
 volume = {172},
 year = {2026}
}

@article{ZhangGreen2025,
 adsurl = {https://scixplorer.org/abs/2025Sci...387.1209Z},
 archiveprefix = {arXiv},
 author = {{Zhang}, Xiangyu and {Green}, Gregory M.},
 doi = {10.1126/science.ado9787},
 eprint = {2407.14594},
 journal = {Science},
 month = {March},
 number = {6739},
 pages = {1209-1214},
 primaryclass = {astro-ph.GA},
 title = {{Three-dimensional maps of the interstellar dust extinction curve within the Milky Way galaxy}},
 volume = {387},
 year = {2025}
}

@article{Zucker2019,
 adsurl = {https://scixplorer.org/abs/2019ApJ...879..125Z},
 archiveprefix = {arXiv},
 author = {{Zucker}, Catherine and {Speagle}, Joshua S. and {Schlafly}, Edward F. and {Green}, Gregory M. and {Finkbeiner}, Douglas P. and {Goodman}, Alyssa A. and {Alves}, Jo{\~a}o},
 doi = {10.3847/1538-4357/ab2388},
 eid = {125},
 eprint = {1902.01425},
 journal = {\apj},
 month = {July},
 number = {2},
 pages = {125},
 primaryclass = {astro-ph.GA},
 title = {{A Large Catalog of Accurate Distances to Local Molecular Clouds: The Gaia DR2 Edition}},
 volume = {879},
 year = {2019}
}

@article{Zucker2020,
 adsurl = {https://scixplorer.org/abs/2020A&A...633A..51Z},
 archiveprefix = {arXiv},
 author = {{Zucker}, Catherine and {Speagle}, Joshua S. and {Schlafly}, Edward F. and {Green}, Gregory M. and {Finkbeiner}, Douglas P. and {Goodman}, Alyssa and {Alves}, Jo{\~a}o},
 doi = {10.1051/0004-6361/201936145},
 eid = {A51},
 eprint = {2001.00591},
 journal = {\aap},
 month = {January},
 pages = {A51},
 primaryclass = {astro-ph.GA},
 title = {{A compendium of distances to molecular clouds in the Star Formation Handbook}},
 volume = {633},
 year = {2020}
}

@article{Zucker2022,
 adsurl = {https://scixplorer.org/abs/2022Natur.601..334Z},
 archiveprefix = {arXiv},
 author = {{Zucker}, Catherine and {Goodman}, Alyssa A. and {Alves}, Jo{\~a}o and {Bialy}, Shmuel and {Foley}, Michael and {Speagle}, Joshua S. and {Gro{\^I}{\texttwosuperior}schedl}, Josefa and {Finkbeiner}, Douglas P. and {Burkert}, Andreas and {Khimey}, Diana and {Swiggum}, Cameren},
 doi = {10.1038/s41586-021-04286-5},
 eprint = {2201.05124},
 journal = {\nat},
 month = {January},
 number = {7893},
 pages = {334-337},
 primaryclass = {astro-ph.GA},
 title = {{Star formation near the Sun is driven by expansion of the Local Bubble}},
 volume = {601},
 year = {2022}
}

@article{Zucker2025,
 adsurl = {https://scixplorer.org/abs/2025ApJ...992...39Z},
 archiveprefix = {arXiv},
 author = {{Zucker}, Catherine and {Saydjari}, Andrew K. and {Speagle}, Joshua S. and {Schlafly}, Edward F. and {Green}, Gregory M. and {Benjamin}, Robert and {Peek}, Joshua and {Edenhofer}, Gordian and {Goodman}, Alyssa and {Kuhn}, Michael A. and {Finkbeiner}, Douglas P.},
 doi = {10.3847/1538-4357/adfbe6},
 eid = {39},
 eprint = {2503.02657},
 journal = {\apj},
 month = {October},
 number = {1},
 pages = {39},
 primaryclass = {astro-ph.GA},
 title = {{A Deep, High-angular-resolution 3D Dust Map of the Southern Galactic Plane}},
 volume = {992},
 year = {2025}
}

\makeatletter
\NAT@swatrue\let\bibcite\NAT@testdef
\makeatother
\end{document}